\documentclass{aa}  

\usepackage{xcolor}
\usepackage{graphicx}

\usepackage{lipsum}
\usepackage{subcaption}         
\usepackage{lscape}             
\usepackage{placeins}           
                                
\usepackage{natbib}
\usepackage{graphicx}
\usepackage{setspace}
\usepackage{natbib}
\usepackage{longtable}
\usepackage{amssymb}
\usepackage[varg]{txfonts}
\usepackage{pdflscape}
\usepackage{longtable}
\usepackage{longtable,lscape}
\usepackage{rotating}
\usepackage[breaklinks=true]{hyperref} 
\usepackage{graphicx}
\usepackage{txfonts}
\begin{document}
\newcommand{\FeII}{[\ion{Fe}{ii}]}
\newcommand{\TiII}{[\ion{Ti}{ii}]}
\newcommand{\SII}{[\ion{S}{ii}]}
\newcommand{\OI}{[\ion{O}{i}]}
\newcommand{\OIp}{\ion{O}{i}}
\newcommand{\PII}{[\ion{P}{ii}]}
\newcommand{\NI}{[\ion{N}{i}]}
\newcommand{\NII}{[\ion{N}{ii}]}
\newcommand{\NIp}{\ion{N}{i}}
\newcommand{\NiII}{[\ion{Ni}{ii}]}
\newcommand{\CaIIp}{\ion{Ca}{ii}}
\newcommand{\PI}{[\ion{P}{i}]}
\newcommand{\CIp}{\ion{C}{i}}
\newcommand{\HeI}{\ion{He}{i}}
\newcommand{\MgIp}{\ion{Mg}{i}}
\newcommand{\MgIIp}{\ion{Mg}{ii}}
\newcommand{\NaI}{\ion{Na}{i}}
\newcommand{\HI}{\ion{H}{i}}
\newcommand{\brg}{Br$\gamma$}
\newcommand{\pab}{Pa$\beta$}

\newcommand{\macc}{$\dot{M}_\mathrm{acc}$}
\newcommand{\lacc}{L$_\mathrm{acc}$}
\newcommand{\lbol}{L$_\mathrm{bol}$}
\newcommand{\mjet}{$\dot{M}_{jet}$}
\newcommand{\mh}{$\dot{M}_{H_2}$}
\newcommand{\Ne}{n$_e$}
\newcommand{\h}{H$_2$}
\newcommand{\kms}{km\,s$^{-1}$}
\newcommand{\um}{$\mu$m}
\newcommand{\lam}{$\lambda$}
\newcommand{\msyr}{M$_{\sun}$\,yr$^{-1}$}
\newcommand{\Av}{$A_\mathrm{V}$}
\newcommand{\msun}{M$_{\sun}$}
\newcommand{\lsun}{L$_{\sun}$}
\newcommand{\rsun}{R$_{\sun}$}
\newcommand{\cm}{cm$^{-3}$}
\newcommand{\ergscm}{erg\,s$^{-1}$\,cm$^{-2}$}
\hyphenation{a-na-ly-sis mo-le-cu-lar pre-vious e-vi-den-ce dif-fe-rent pa-ra-me-ters ex-ten-ding a-vai-la-ble ca-li-bra-tion va-ri-a-bi-li-ty con-ti-nu-um ma-xi-mum fi-gu-re}

   \title{From the flash to the wind}

   \subtitle{Following up the environmental response to the S255IR NIRS\,3 accretion burst
   \thanks{Based on observations collected at the European Southern Observatory
 Paranal, Chile, 296.C.-5037(A), 098.C-0228(A), 0100.C-0643(A)}
 }

%
%
%

   \author{
A. Caratti o Garatti\inst{1}\corrauth{alessio.caratti@inaf.it}
          \and
          B. Stecklum\inst{2}\email{stecklum@tls-tautenburg.de}
\and
          R. Fedriani
          \inst{3}\email{fedriani@iaa.es}
          \and
          R. Cesaroni
          \inst{4}\email{riccardo.cesaroni@inaf.it}
\and
          A. Sanna
          \inst{5}\email{alberto.sanna@inaf.it}
\and
          L. Moscadelli
          \inst{4}\email{luca.moscadelli@inaf.it}
\and
          T. Giannini
          \inst{6}\email{teresa.giannini@inaf.it}
\and
          V. Wolf
          \inst{2}\email{verena@tls-tautenburg.de}
\and
          J. Eisl\"offel
           \inst{2}\email{jochen@tls-tautenburg.de}
\and
          M. Koutoulaki
           \inst{7}\email{M.K.Koutoulaki@leeds.ac.uk}
\and
           R. Garcia Lopez\inst{8}\email{rebeca.garcialopez@ucd.ie}    }

   \institute{INAF -- Osservatorio Astronomico di Capodimonte, Salita Moiariello 16, 80131 Napoli, Italy
\and
Th\"uringer Landessternwarte, Sternwarte 5, 07778 Tautenburg, Germany
\and
Instituto de Astrofísica de Andaluc\'ia, CSIC, Glorieta de la Astronomía s/n, 18008 Granada, Spain
\and
INAF -- Osservatorio Astrofisico di Arcetri, Largo E. Fermi 5, 50125 Firenze, Italy
\and
INAF -- Osservatorio Astronomico di Cagliari, via della Scienza 5, 09047 Selargius, Italy
\and
INAF -- Osservatorio Astronomico di Roma, Via di Frascati 33, 00078 Monte Porzio Catone, Italy
\and
School of Physics \& Astronomy, University of Leeds, Woodhouse Lane, LS2 9JT, Leeds, UK
\and
University College Dublin, School of Physics, Belfield, Dublin 4, Ireland}

   \date{Received September XX, 20XX}

 
  \abstract
   {Episodic accretion is increasingly recognised as a fundamental process in the formation of stars across all mass regimes.   }
   {We investigate the evolution of the first detected accretion burst in the massive young stellar object (MYSO) S255 NIRS\,3, mapping the propagation of the outburst through the circumstellar environment and characterising the physical changes triggered by this event.}
   {We employed multi-epoch medium-resolution near-infrared (NIR) integral-field-unit (IFU) data from SINFONI (VLT) and NIFS (Gemini North) covering the $J$, $H$, and $K$ bands. By comparing on-source spectra (disc view nearly edge-on) with spectra from the redshifted outflow cavity (disc viewed nearly face-on in scattered light; $i\sim$20$\degr$), we were able to probe the temporal response of different circumstellar regions using both lines and the continuum.}
   {On-source Br$\gamma$ and $K$-band continuum emission act as nearly instantaneous tracers of the accretion engine, roughly following an exponential decay. Conversely, the on-source H$_2$ emission, tracing the wind, increases by an order of magnitude with respect to the pre-burst stage and peaks between 12 and 15 months after the burst maximum. The on-source CO absorption lines come from gas in the outer disc at a temperature of 200--300\,K and trace the expanding heat-wave. In addition, the redshifted cavity spectra reveal significant hierarchical time lags: the Br$\gamma$ (tracing both accretion and ejection) peaks 100--200 days after the burst maximum, whereas the H$_2$ emission peaks between 10 and 22 months after the accretion burst peak. We find evidence of initial flux quenching of CO and Br$\gamma$ in the cavity, likely due to the inner gaseous disc becoming hot and optically thick during the burst maximum. The outbursting jet is predominantly neutral, with a low ionisation fraction ($\chi_e\sim$0.15--0.35) and the \ion{H}{i} emission is optically thick ($\tau\sim$1.4). A late-stage increase in the visual extinction ($A_\mathrm{V}$) of $\sim$4\,mag towards the cavity suggests that the molecular wind is actively launching dust from the disc. 
   The burst parameters and evolution are best modelled by the accretion of a compact body onto the MYSO,
   with a total mass of $\sim$2.3\,M$_\mathrm{Jup}$.
   }
   {The observed time lags between the different tracers provide a consistent physical picture of how a massive accretion event is reprocessed and partitioned into radiative and mechanical energy as it expands through the circumstellar environment.}

\titlerunning{NIR follow up of the S255IR\,NIRS\,3 outburst}
\authorrunning{A. Caratti o Garatti et al.}
   \maketitle
   \nolinenumbers
\section{Introduction}
\label{intro:sec}

Young stellar objects (YSOs) accrete matter through their discs until the reservoir is dissipated and accretion ends~\citep{shu}. 
This accretion is not steady, but episodic, with up to 30--40\% of the final stellar mass gathered during outbursts~\citep[see e.g.][and references therein]{dunham,audard,fischer}. 
The origin of such bursts is widely debated and the most viable hypotheses include disc instabilities and/or perturbations caused by external bodies~\citep{audard,fischer}. During bursts, the mass accretion rate ($\dot{M}_\mathrm{acc}$) and, thus, the accretion ($L_\mathrm{acc}$) and bolometric ($L_\mathrm{bol}$) luminosities increase by several orders of magnitude~\citep[up to $\dot{M}_\mathrm{acc}\sim$10$^{-4}$\,M$_\odot$\,yr$^{-1}$ and $L_\mathrm{bol}\sim$10$^3$\,L$_\odot$ in low-mass YSOs; see e.g.][]{audard,fischer}. 

In low-mass YSOs, accretion burst intensity and duration vary widely, with EXors and FUors representing two extremes of the more variegated phenomenon of episodic accretion.  
Magnetospherically driven EXors are characterised by short (from a few months to a few years), relatively weak (brightening of 2--4\,mag), and recurrent bursts. Boundary-layer FUors, where the stellar magnetosphere is crushed onto the stellar surface, are extremely powerful (amplitude of 4--6\,mag) lasting decades or even centuries (e.g. FU\,Ori). 
Bursts in low-mass YSOs occur over the whole star formation process, from the protostellar~\citep[e.g.][]{caratti11,safron,jes15,cieza16,contreras} to the pre-main sequence phase~\citep[e.g.][]{audard,contreras25}. 

The discovery of disc-mediated accretion outbursts in four massive young stellar objects~\citep[MYSOs; $M_*\geq$8\,M$_\odot$ on the zero-age main sequence - ZAMS; namely, S255\,IR NIRS\,3, NGC\,6334\,I MM1, G358.93-0.03 MM1, and G323.46-0.08; see][respectively]{caratti17,hunter17,stecklum2021,wolf} provides key evidence of episodic accretion in MYSOs. These detections were signaled by 6.7\,GHz CH$_3$OH maser flares~\citep[i.e.][respectively]{fuji,gordon18,sugiyama19,proven}, radiatively pumped by infrared (IR) emitting dust (at $\sim$20--30\,$\mu$m) heated by the accretion burst.
Additionally, two more MYSOs, V723~Car~\citep{tapia} and M17\,MIR~\citep{chen}, were recognised as massive outbursters~\citep[see][]{contreras25}, although 
they did not show any CH$_3$OH maser flare.

The outbursting MYSOs have masses from $\sim$5 to 23\,M$_\odot$, while their evolutionary stages range from early (i.e. 10$^3$--10$^4$\,yr; NGC\,6334\,I-MM1, G358.93-0.03 MM1, and M17\,MIR) to more evolved MYSOs~\citep[several 10$^4$\,yr; S255\,IR NIRS\,3, G323.46-0.08, and V723~Car; see][and references therein]{contreras25}. The former group of objects (dubbed NIR-dark) are extremely embedded ($A_V\geq$60\,mag) and not detected at NIR wavelengths. On the other hand, sources from the latter group have been photometrically and spectroscopically observed in the NIR. 
S255\,IR NIRS\,3 is the only source which has pre- and burst $K$-band spectroscopy~\citep{caratti17}, whereas V723\,Car~\citep{tapia} and G323.46-0.08~\citep{wolf} exhibit $K_s$ spectra during the burst. Spectra in all targets have Br$\gamma$ and H$_2$ lines in emission, whereas S255\,IR NIRS3 and V723 Car also show \ion{Na}{i} doublet and CO band heads in emission, similarly to low-mass EXors.

These findings link low- and high-mass star-formation mechanisms to the common ground of disc-mediated accretion. Detecting and studying such bursts is thus crucial to confirm that massive protostars form similarly to their low-mass siblings. Moreover, these works clearly show that episodic accretion is a fundamental and common phenomenon across mass and time in star formation.

Here, we investigate the accretion burst of \object{[TGJ91] S255 NIRS~3}~\citep[aka \object{[WBB2011] S255IR-SMA1}; RA: $\rm 06^h 12^m 54.^s006$, $\rm {DEC:} 17\degr 59\arcmin 22\farcs958$, J2000;][hereafter NIRS\,3]{burns16}, which is the first MYSO where a disc-mediated accretion burst has been detected~\citep{stecklum16,caratti17}. 
NIRS\,3 is a well-known MYSO of $\sim$20\,M$_\sun$ with a pre-outburst bolometric luminosity of $L_\mathrm{bol}\sim$2.4$\times$10$^4$\,L$_\sun$~\citep{zinchenko15}, which turned $\sim$1.6$\times$10$^5$\,L$_\sun$ during the burst~\citep{caratti17}.
Located in the S255IR massive star-forming region, its distance of 1.78$\pm^{0.12}_{0.11}$\,kpc is well constrained by H$_2$O maser parallaxes~\citep{burns16}. At 2$\farcs$49 WWN of NIRS\,3, another MYSO, NIRS\,1~\citep[aka SMA2; $M_{*}$$ \sim$8\,M$_{\sun}$, see][]{wang} is also detected at NIR wavelengths. NIRS\,3 has a massive, nearly edge-on disc~\citep[i$\sim$70$\degr$--80$\degr$; see][]{boley,zinchenko15} and a precessing molecular outflow (blueshifted lobe  towards SW, redshifted lobe towards NE).

The discovery of the burst in the NIR was triggered by a 6.7\,GHz Class II methanol maser flare close to NIRS\,3~\citep{fuji} in November 2015. Our observations showed the brightening of the central source ($\Delta H \sim$ 3.5\,mag and $\Delta K \sim$ 2.9\,mag) and its outflow cavities compared to archival UKIDSS images from December 2009~\citep[][]{stecklum16,caratti17}. Follow-up spectroscopic observations in the $K$ band revealed the appearance of bright emission lines (\ion{H}{i}, \ion{He}{i}, \ion{Na}{i}, CO band heads, H$_2$), typical of low-mass EXor accretion bursts, but several orders of magnitude more luminous~\citep{caratti17}. Multi-wavelength photometry (from NIR to mm) allowed us to measure an increase in the accretion luminosity ($\Delta L_\mathrm{acc}$) of (1.3$\pm ^{0.4}_{0.3}$)$\times$10$^5$\,L$_\odot$, corresponding to a $\Delta\dot{M}_\mathrm{acc}$ of (5$\pm$2$)\times$10$^{-3}$\,M$_\odot$\,yr$^{-1}$. According to the NIR photometric follow-up, the burst peaked around December 12, 2015, and lasted more than two years~\citep{uchiyama}, and reached its $K$-band minimum around February 2022~\citep{fedriani23}. The CH$_3$OH maser flare and the NIR light-echo traced the burst onset around mid-June 2015~\citep{fuji,caratti17}.

The burst dramatically altered the MYSO environment, destroying nearby 6.7\,GHz methanol maser clusters and exciting new ones farther out~\citep[500--1000\,au;][]{moscadelli17}. Thirteen months later, the burst triggered a radio jet in July 2016~\citep{cesa18}. This delay matches the time needed for ejected matter to reach the region of the radio jet formation~\citep[$\sim$50\,au; see][]{cesa18,cesa23,cesa24}.
Two new radio knots appeared along the flow (one per lobe) with the redshifted jet partially matching a new NIR knot~\citep{fedriani23}. High-resolution ALMA continuum maps~\citep{zinchenko24} resolved the knots into two pairs of free-free emission blobs.

NIRS\,3 is the first and only MYSO to be extensively studied from pre- to post-burst in the near-IR, offering unique insights into burst triggers and impact on the circumstellar environment, including disc physics, chemistry, and ejection processes 
~\citep[]{cesa18,cesa23,fedriani23,cesa24,zinchenko24}.

By combining previous NIR integral-field-unit (IFU) observations from our discovery paper~\citep{caratti17} with subsequent multi-epoch IFU data, here, we present the spectral-imaging follow-up of the NIRS\,3 accretion burst. In Sect.~\ref{obs:sec}, we introduce our NIR IFU observations. Sect~\ref{results:sec} describes our results, focussing on the spectral variability of the different accretion and ejection tracers. In Sect.~\ref{discussion:sec}, we discuss the evolution of the circumstellar environment and that of the MYSO's main physical parameters as the burst proceeds. Finally, Sect~\ref{conclusion:sec} presents our conclusions.

\section{Observations and data reduction}
\label{obs:sec}

Table~\ref{tab:observations} presents our observations, including the date, instrument, and its setup, total integration time, spectral resolution, and observed regions of the target.
Our multi-epoch IFU observations of NIRS\,3 span from March 2016 to December 2017.

Datasets were taken with SINFONI~\citep{sinfoni} on the ESO/VLT in the $J$ (1.1--1.4\,$\mu$m), $H$ (1.45--1.85\,$\mu$m) and $K$ band (1.95--2.5\,$\mu$m) ($\mathcal{R}\sim$2000, 3000, 4000, respectively) for all but the first epoch (March 2016, $K$-band only) and with NIFS~\citep{mcgregor} on the Gemini North telescope in the $K$-band (1.99--2.4\,$\mu$m) with $\mathcal{R}\sim$5300. 
SINFONI data have a 250 milliarcseconds (mas) pixel scale and a field of view (FoV) of $8\arcsec\times8\arcsec$. They map an area of $16\arcsec\times16\arcsec$ around NIRS\,3 with two pointings, one centred on the redshifted cavity NE of the source ($J$, $H$, and $K$ bands) and the second one covering NIRS\,3 and its blueshifted cavity towards SW ($K$ band only; see Fig.~\ref{tricolor:fig}). To avoid variability and enable multi-band analysis, observations were typically executed the same night or the night after, except for February ($J$ and $H$ bands) and March ($K$) 2017 IFUs. The NIFS data (100\,mas pixel scale, $3\arcsec\times3\arcsec$ FoV) map the redshifted outflow cavity covering an area of $8\arcsec\times8\arcsec$.

All runs used adaptive optics, yielding a point spread function (PSF) with full width at half maximum (FWHM) between 0$\farcs$4 and 0$\farcs$5.
March 2016 SINFONI data and NIFS data were already presented in \citet{caratti17}.
To compare pre- and outburst physical properties of the NIRS\,3 system, we also make use of $H+K$ SINFONI grism data ($\mathcal{R}\sim$1500) acquired in February 2007 and published by \citet{wang,caratti17}.

SINFONI data were reduced with the pipeline in GASGANO~\citep{modigliani}, which includes dark and bad pixel removal, flat-field, and optical distortion correction, wavelength calibration with arc lamps, and image combination to obtain the final data cubes. NIFS data reduction was accomplished in a similar fashion using the Gemini package in IRAF.
A further wavelength calibration (typically of the order of a few \AA) was required for most of the SINFONI data and was done using several telluric features visible over the whole $J$, $H$, and $K$ bands of the science spectra.
The resulting wavelength calibration uncertainties range from $\sim$0.1 to 0.3\,\AA.

All data were corrected for atmospheric transmission and telluric features and flux calibrated by means of standard stars observed before or after the science target.
Continuum-subtracted data cubes were created using an ad-hoc script that employs the IRAF ``background'' routine and fits pixel-by-pixel user-identified spectral regions void of emission lines. The continuum is interpolated and then removed from the original data cube. 
Additional astrometry was needed to align multi-epoch and multi-band data cubes.
Science spectra were  velocity-calibrated by correcting for observer motion (IRAF RVcorrect) and adopting a local standard of rest
(LSR) velocity of 5\,km\,s$^{-1}$~\citep{zinchenko15}.

\section{Results}
\label{results:sec}

Our multi-epoch data cubes of the NIRS\,3 region show  strong continuum and line features from the two brightest sources in the field, NIRS\,3 and NIRS\,1, and their outflow cavities (see Fig.~\ref{tricolor:fig}). 
In particular, the strongest emitting features detected are molecular (H$_2$ ro-vibrational lines, CO band heads), atomic ({\ion{H}{i}} from the Paschen and Brackett series, {\ion{He}{i}}, {\ion{Na}{i}}), and forbidden ({[\ion{Fe}{ii}]}) lines.
The features detected towards NIRS\,3 and its outflow cavities are reported in the next sections.

\subsection{Morphology of the NIRS~3 region and spectral extraction}
\label{morphology:sec}

\begin{figure}
 \centering
   \includegraphics [width=9 cm]{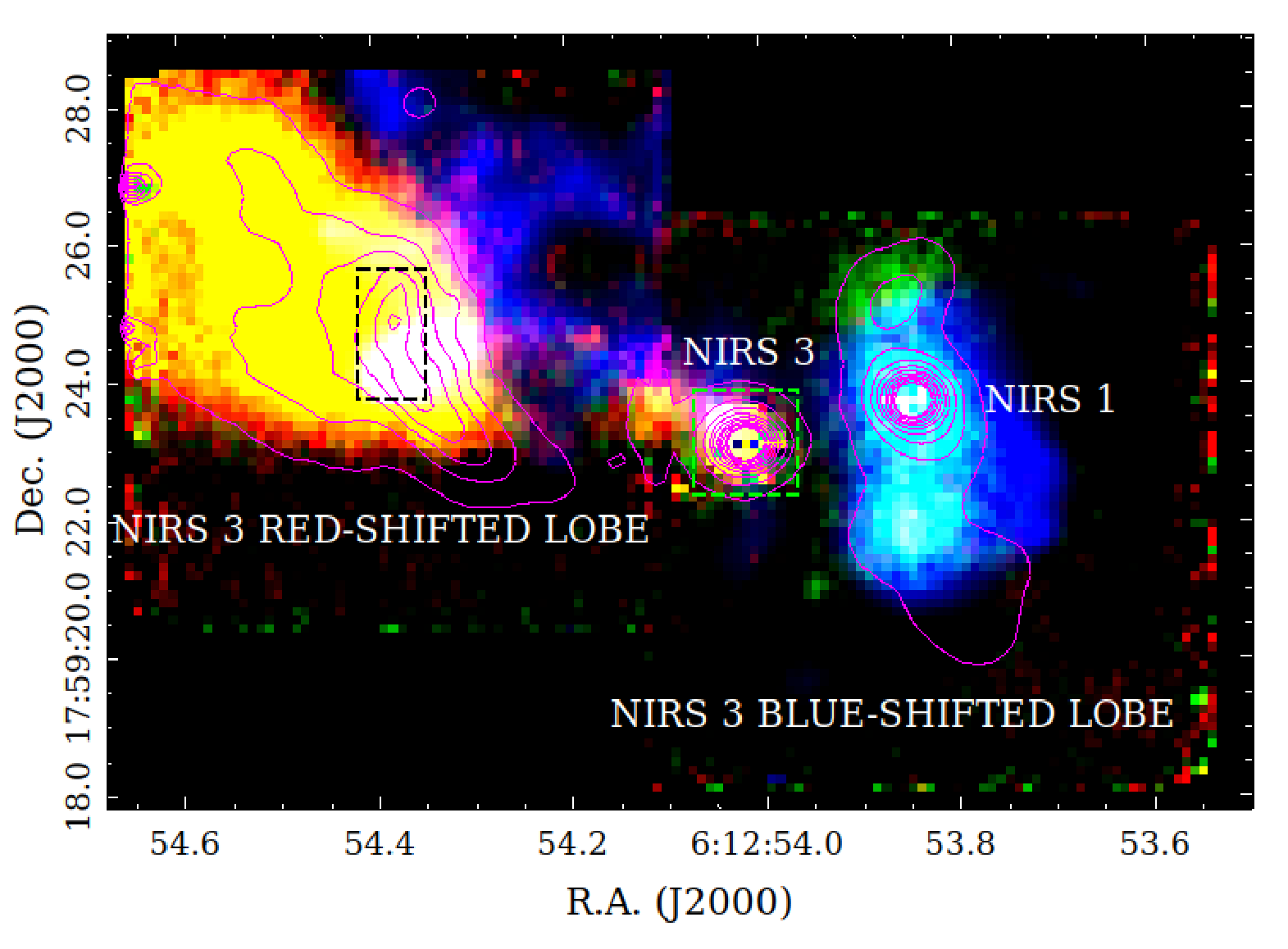}
   \caption{Tri-colour image (December 2016) of continuum-subtracted emission lines in the NIRS\,3 region: CO $\mathrm{v}=2-0$ band head (at 2.3\,$\mu$m; in red), Br$\gamma$ line (at 2.166\,$\mu$m; in green), and  H$_2$ 1-0\,S(1) line (at 2.12\,$\mu$m; in blue). The strong yellow emission towards NE is produced by the combination of strong Br$\gamma$ and CO emission, whereas the cyan emission towards SW comes from a combination of H$_2$ and Br$\gamma$ emission. Continuum contours at 2.2\,$\mu$m from 5 to 50\,$\sigma$ (5, 10, 20, 30, 40, 50\,$\sigma$; 1\,$\sigma$= 10$^{-15}$\,erg\,s$^{-1}$\,cm$^{-2}$\,$\mu$m) are displayed in magenta. NIRS\,3 and NIRS\,1 positions as well as NIRS\,3 red- and blueshifted outflow cavities are also labelled. The two boxes show the regions where the spectra were extracted.
\label{tricolor:fig}}
\end{figure}

Figure~\ref{tricolor:fig} shows the morphology around NIRS\,3, with a tri-colour image from December 2016 data of continuum-subtracted emission lines: CO $\mathrm{v}=2-0$ band head (2.3\,$\mu$m, red), Br$\gamma$ (2.166\,$\mu$m, green), and  H$_2$ 1-0\,S(1) (2.12\,$\mu$m, blue). The continuum emission
at 2.2\,$\mu$m appears as magenta contours (5–50\,$\sigma$). Emission is mainly detected at NIRS\,3 and NIRS\,1, as well as in the NIRS\,3 redshifted outflow cavity (northeast), the redshifted cavity north of NIRS\,1, and south
of NIRS\,1. Its blueshifted outflow cavity overlaps NIRS\,3’s blueshifted cavity. The weaker brightening of the NIRS 3 blueshifted cavity during the burst, compared to the redshifted one, and the morphology suggest that NIRS\,1 and its outflow cavities lie in front of NIRS\,3. This is
supported by NIR polarimetric measurements~\citep{simpson}, although ALMA did not detect any outflow from NIRS\,1~\citep{zinchenko20}. Unlike Br$\gamma$ and CO, the H$_2$ emission extends beyond the sources and outflow cavities, likely due to diffuse, UV-excited H$_2$ from nearby massive stars outside the FoV.

To compare pre- and outburst multi-epoch data, spectra were extracted from our data cubes from two regions of interest (black and green boxes in Fig.~\ref{tricolor:fig}): the brightest portion of the redshifted lobe (which became extremely bright during the burst) with a selected region of 1$\arcsec\times$1$\farcs$875 centred on the brightest part of the outflow cavity (RA: $\rm 06^h 12^m 54.\!^s38{}$, $\rm {DEC\!:~} 17\degr 59'' 24\farcs7$, J2000) and NIRS\,3 (1$\farcs5\times$1$\farcs$5 in size). Size and position of the extracted regions are as in \cite{caratti17}.

Originally, a third region, matching the blueshifted lobe ($\sim$2$\arcsec$ south of NIRS\,1), was selected for the analysis. The extracted $K$-band spectra show the same features as those seen in the redshifted one, but their integrated fluxes are two orders of magnitude fainter than those in the redshifted lobe and show strong contamination from the NIRS\,1 outflow. Therefore, no spectra at this position are further analysed or discussed here.

\subsection{Visual extinction and H$_2$ excitation maps towards the NIRS~3 region}
\label{maps:sec}

To evaluate the visual extinction towards the NIRS\,3 region, we use the integrated line flux ratios of the H$_2$ lines \mbox{1\,$-$\,0\,S(1)} (at 2.122\,$\mu$m) and \mbox{1\,$-$\,0\,Q(3)} (at 2.412\,$\mu$m) (see Appendix~\ref{Avmap:Sec}).

Figure~\ref{Av:fig} shows the resulting $A_\mathrm{V}$ map of the NIRS\,3 region along with the 2.2\,$\mu$m continuum contours from the December 2016 data cubes.
The highest $A_\mathrm{V}$ values are detected towards NIRS\,3 ($A_\mathrm{V}$$\sim$45\,mag) and towards its redshifted outflow cavity (15$\leq$$A_\mathrm{V}$$\leq$30\,mag), whereas NIRS\,1 ($A_\mathrm{V}$$\sim$20\,mag) and its outflow cavities ($A_\mathrm{V}$$\sim$10\,mag) are less reddened. This result further supports the idea that NIRS\,1 is located in front of NIRS\,3.

Due to the poor atmospheric transmission towards the \mbox{1\,$-$\,0\,Q(3)} line, an average uncertainty of at least 5\,mag (see H$_2$ ro-vibrational analysis in Sect.~\ref{H2RV_NIRS3:sec} and ~\ref{H2RV_cavity:sec}) should be added to the values reported in Fig.~\ref{Av:fig}. Such values are consistent with those derived from the H$_2$ ro-vibrational diagrams (see Sects.~\ref{H2RV_NIRS3:sec} and \ref{H2RV_cavity:sec}) or from other species (see Sect.~\ref{scattering:sec}).

To determine whether the observed H$_2$ emission originates from shock or fluorescence, we use the integrated line flux ratios of the H$_2$ lines \mbox{1\,$-$\,0\,S(1)} and \mbox{2\,$-$\,1\,S(1)} (at 2.245\,$\mu$m). The line maps were de-reddened using the $A_\mathrm{V}$ map of Fig.~\ref{Av:fig}. Figure~\ref{UVshock:fig} shows the H$_2$ excitation map. Typically, ratios equal to or greater than three indicate shocked emission~\citep[see e.g.][]{wolfchase}. Our map shows that almost all the H$_2$ emission in the region originates from shocks, although NIRS\,3 and its surrounding area (in red or dark red) have average values close to three, hinting that both shocked and UV emission might be present.  

\begin{figure}
 \centering
  \includegraphics [width=9 cm]{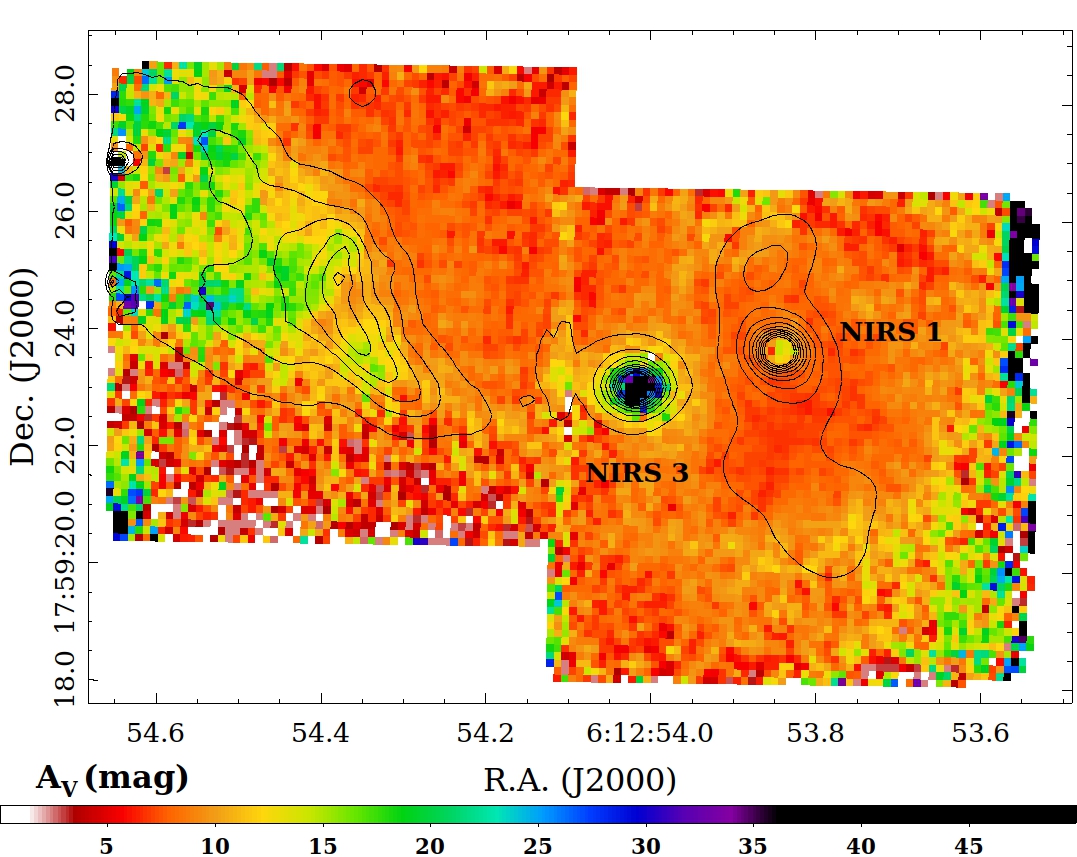}
   \caption{Visual extinction map of the region around NIRS\,3 as inferred from the de-reddened ratio of the 1-0\,S(1)/1-0\,Q(3) H$_2$ lines (December 2016). Different colours represents different extinction values. Black contours delineate the 2.2\,$\mu$m continuum from 5 to 50\,$\sigma$ as in Fig.~\ref{tricolor:fig}. White indicates pixels at low $S/N$ where no value was retrieved.
\label{Av:fig}}
\end{figure}

\begin{figure}
 \centering
   \includegraphics [width=9 cm]{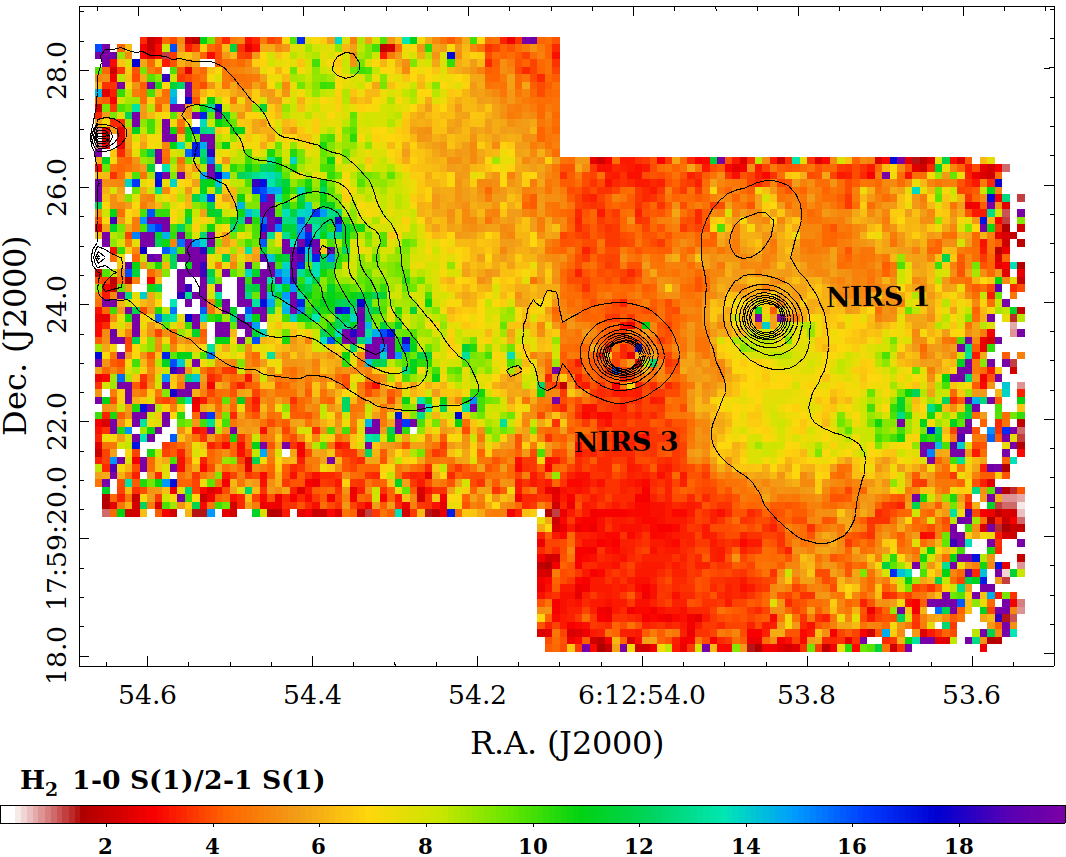}
   \caption{H$_2$ excitation map obtained from the 1-0\,S(1)/2-1\,S(1) de-reddened line ratio (December 2016).
   Ratios $\leq$3 (in white or red) typically indicate UV excited regions, whereas larger values imply H$_2$ shocked regions. Black contours delineate the 2.2\,$\mu$m continuum from 5 to 50\,$\sigma$ as in Fig.~\ref{tricolor:fig}. White indicates pixels at low $S/N$ where no value was retrieved.
\label{UVshock:fig}}
\end{figure}

\subsection{NIRS~3 K-band multi-epoch spectra}
\label{NIRS3spectra:sec}

\begin{figure}
 \centering
   \includegraphics [width=9 cm]{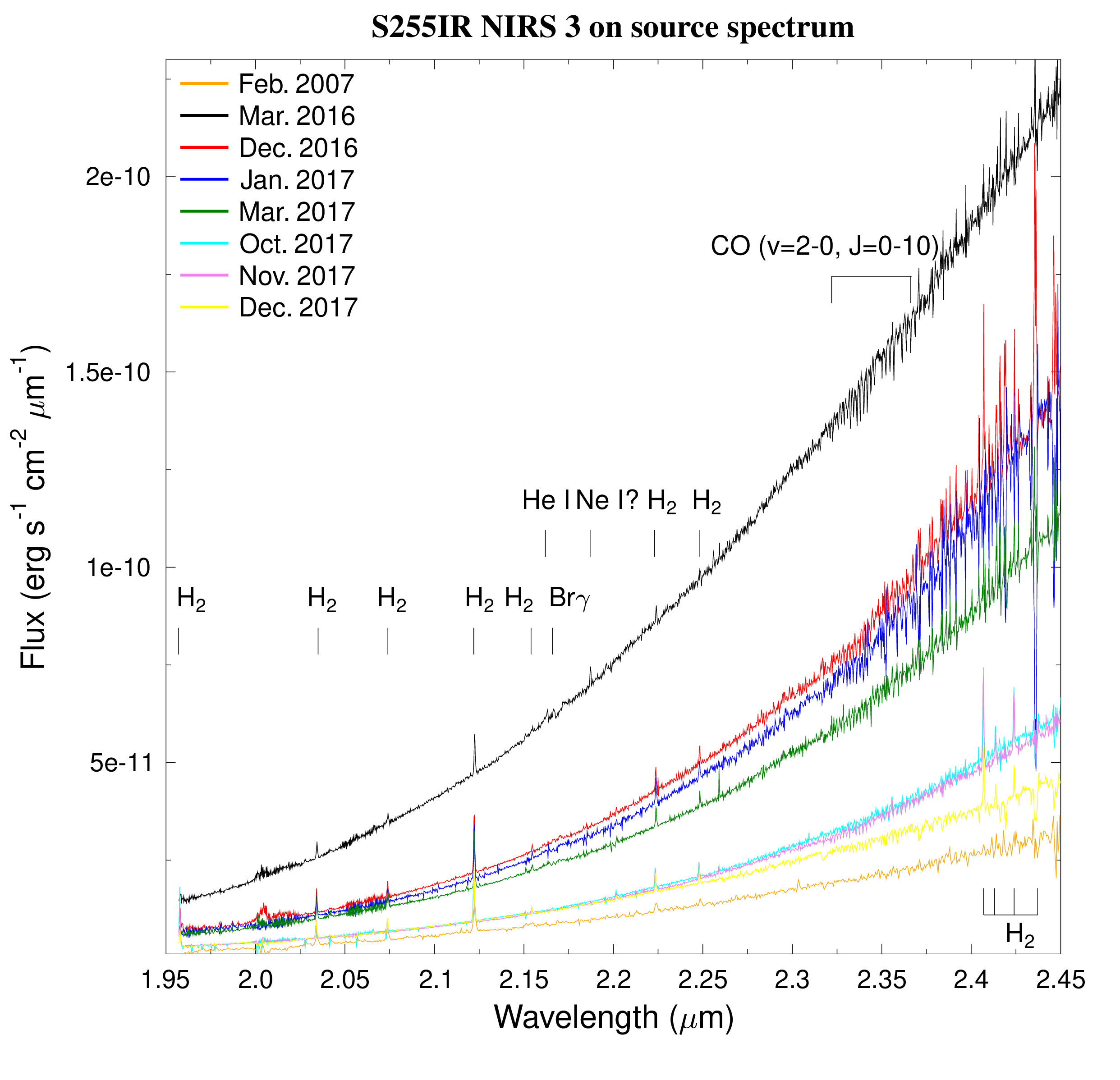}
   \caption{S255IR\,NIRS3 $K$-band multi-epoch spectra.
\label{NIRS3_spec:fig}}
\end{figure}

Figure~\ref{NIRS3_spec:fig} shows our multi-epoch $K$-band spectroscopy of NIRS\,3 from February 2007 (pre-outburst spectrum, in orange) to December 2017 (in yellow). The brightest spectrum from March 2016 (in black) was taken about three months after the $K$-band burst maximum~\citep[around December 12, 2015; MJD=57368][]{uchiyama}.

The spectra exhibit a steeply rising continuum, with Br$\gamma$ and H$_2$ lines in emission, and the low-J components ($R$ and $P$ branches up to J=14) of the CO $\mathrm{v}=2-0$ band head in absorption. No other absorption is detected. Additional emission features, only present close to maximum (i.e. in the March 2016 spectrum), are tentatively identified as {\ion{He}{i}} (at 2.162\,$\mu$m) and {\ion{Ne}{i}} (at 2.187\,$\mu$m). February 2007 pre-burst spectrum (orange spectrum) shows only faint ($\leq$10$^{-15}$\,erg\,s$^{-1}$\,cm$^{-2}$) H$_2$ lines in emission. Multi-epoch emission line fluxes are reported in Table~\ref{spec_NIRS3:tab}, whereas equivalent widths of the CO $\mathrm{v}=2-0$ low-J components in absorption are listed in Table~\ref{spec_NIRS3_CO:tab}.

The strong rising continuum and lack of prominent emission lines result from strong veiling, high $A_\mathrm{V}$ (due to the system inclination), and a thick disc and envelope around the MYSO~\citep{caratti17}. The continuum becomes less red and decreases in flux from March 2016 to December 2017 (see Fig.~\ref{NIRS3_spec:fig}, black and yellow spectra, respectively), but it still remains above pre-burst levels.

\begin{figure}
 \centering
   \includegraphics [width=9.2 cm]{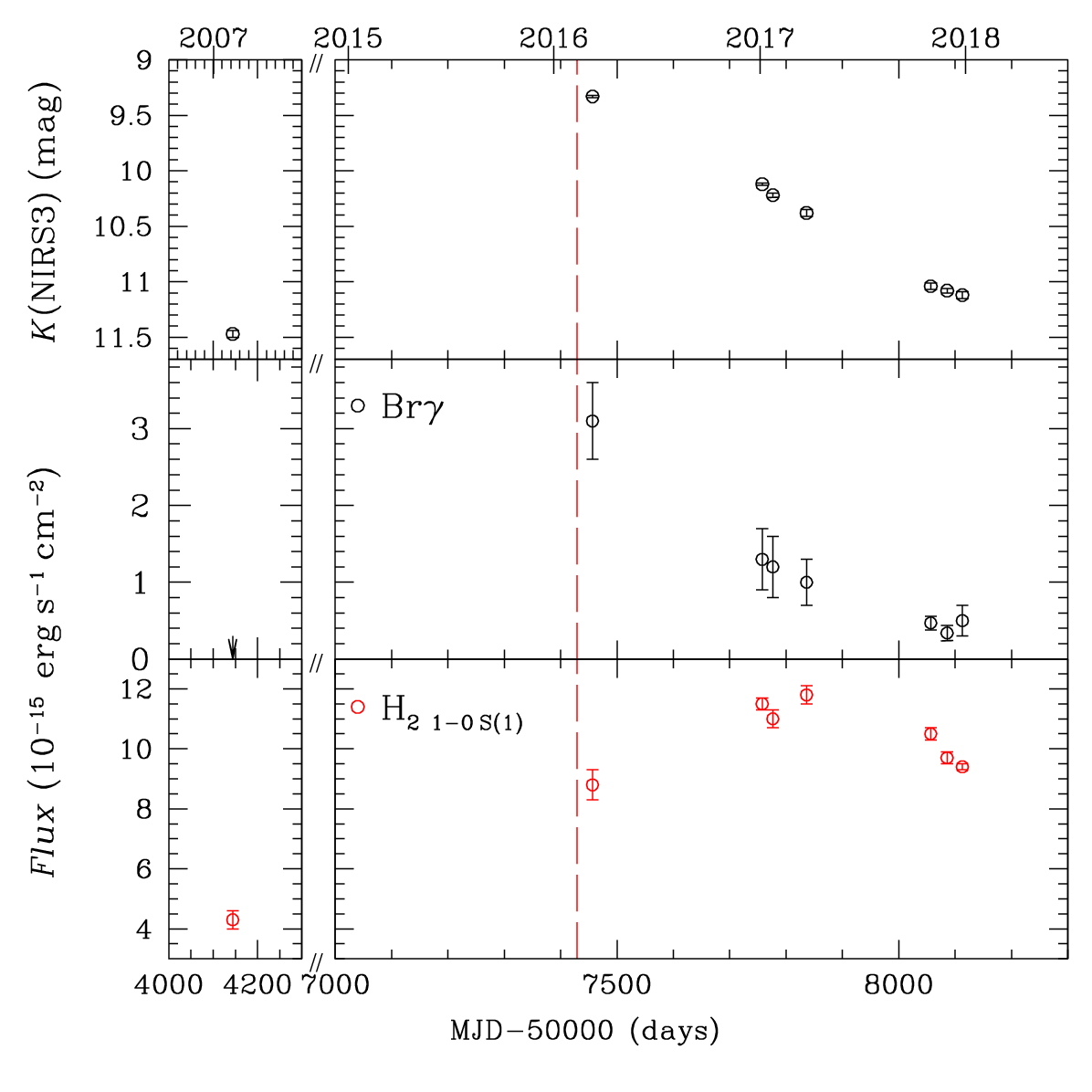}
   \caption{{\it Top}: S255IR\,NIRS3 $K$-band light curve from our multi-epoch spectra. 
   {\it Middle and bottom}: Br$\gamma$ and H$_2$ line-flux variability of the multi-epoch spectra towards NIRS\,3. The dashed red line indicates the presumed epoch of the burst maximum.
\label{NIRS3_lightcurve:fig}}
\end{figure}

Figure~\ref{NIRS3_lightcurve:fig} (top panel) shows the $K$-band light curve of S255IR\,NIRS3 (Table~\ref{NIRS3_phot:tab}) from our multi-epoch spectra. The light curve shows a fast decline after the burst peak (dashed red line) of $\sim$0.00268(4)\,mag\,day$^{-1}$ from March 2016 to March 2017, and then a shallower slope of $\sim$0.0014(8)\,mag\,day$^{-1}$ from October to December 2017. The last photometric point ($K$=11.12$\pm$0.03\,mag) is still above the photometric value measured during quiescence in 2007~\citep[$K$=12.56$\pm$0.03\,mag;][]{wang} indicating that the burst was fading but still active. \citet{fedriani23} showed that the light curve likely reached its minimum ($K$=13.48$\pm$0.06\,mag) in February 2022, consistent with our final decline rate. 
Our photometric values (taken with an aperture of 0\farcs3) are slightly dimmer than those of \cite{uchiyama}, likely due to less contamination from surrounding nebulosity~\citep[see also discussion in][]{fedriani23}.

Regarding the line-flux temporal variability, the Br$\gamma$ line flux on-source (black circles; middle panel of Fig.~\ref{NIRS3_lightcurve:fig}) roughly follows the $K$-band continuum trend. The line flux displays its maximum value (3.1$\pm$0.5$\times$10$^{-15}$\,erg\,s$^{-1}$\,cm$^{-2}$) in the first epoch spectrum (March 2016), becoming fainter at subsequent epochs (5$\pm$2$\times$10$^{-16}$\,erg\,s$^{-1}$\,cm$^{-2}$ in Dec. 2017). Its pre-burst flux upper-limit is $\sim$3$\times$10$^{-16}$\,erg\,s$^{-1}$\,cm$^{-2}$. Conversely, the H$_2$\,\mbox{1\,$-$\,0\,S(1)} line flux increases from the pre-burst epoch ($\sim$4.3$\times$10$^{-15}$\,erg\,s$^{-1}$\,cm$^{-2}$), reaching maxima around December 2016 and March 2017 ($\sim$1.15$\times$10$^{-14}$ and $\sim$1.18$\times$10$^{-14}$\,erg\,s$^{-1}$\,cm$^{-2}$, respectively), namely twelve and fifteen months after the burst maximum (red circles; Fig.~\ref{NIRS3_lightcurve:fig}, bottom panel).
By December 2017, the line flux ($\sim$9.4$\times$10$^{-15}$\,erg\,s$^{-1}$\,cm$^{-2}$) is still well above its pre-burst value.

Multi-epoch radial velocities ($\rm{v_r}$) of the H$_2$\,\mbox{1\,$-$\,0\,S(1)} and Br$\gamma$ lines show values around zero within the uncertainties ($\sim$10 and $\sim$30--60\,km\,s$^{-1}$, for the \mbox{1\,$-$\,0\,S(1)} and Br$\gamma$ line, respectively). 
Within the uncertainties ($\sim$40\,km\,s$^{-1}$), the FWHM and full width at zero intensity (FWZI) of the Br$\gamma$ line remain constant within the epochs ($\sim$130--150\,km\,s$^{-1}$ and $\sim$300\,km\,s$^{-1}$, respectively).

\subsubsection{H$_2$ ro-vibrational diagrams}
\label{H2RV_NIRS3:sec}

To monitor if and how the physical conditions of the H$_2$ gas on-source change from pre-burst to burst phase, we construct H$_2$ ro-vibrational diagrams (i.e. Boltzmann plots) for each epoch. This analysis allows us to derive the column density ($N_\mathrm{H_2}$), visual extinction, and temperature ($T_\mathrm{H_2}$) of the H$_2$ gas for the different epochs. We apply the same technique as explained in detail in \cite{caratti06}. 

\begin{figure*}
 \centering
 \includegraphics [width= 0.245\textwidth]{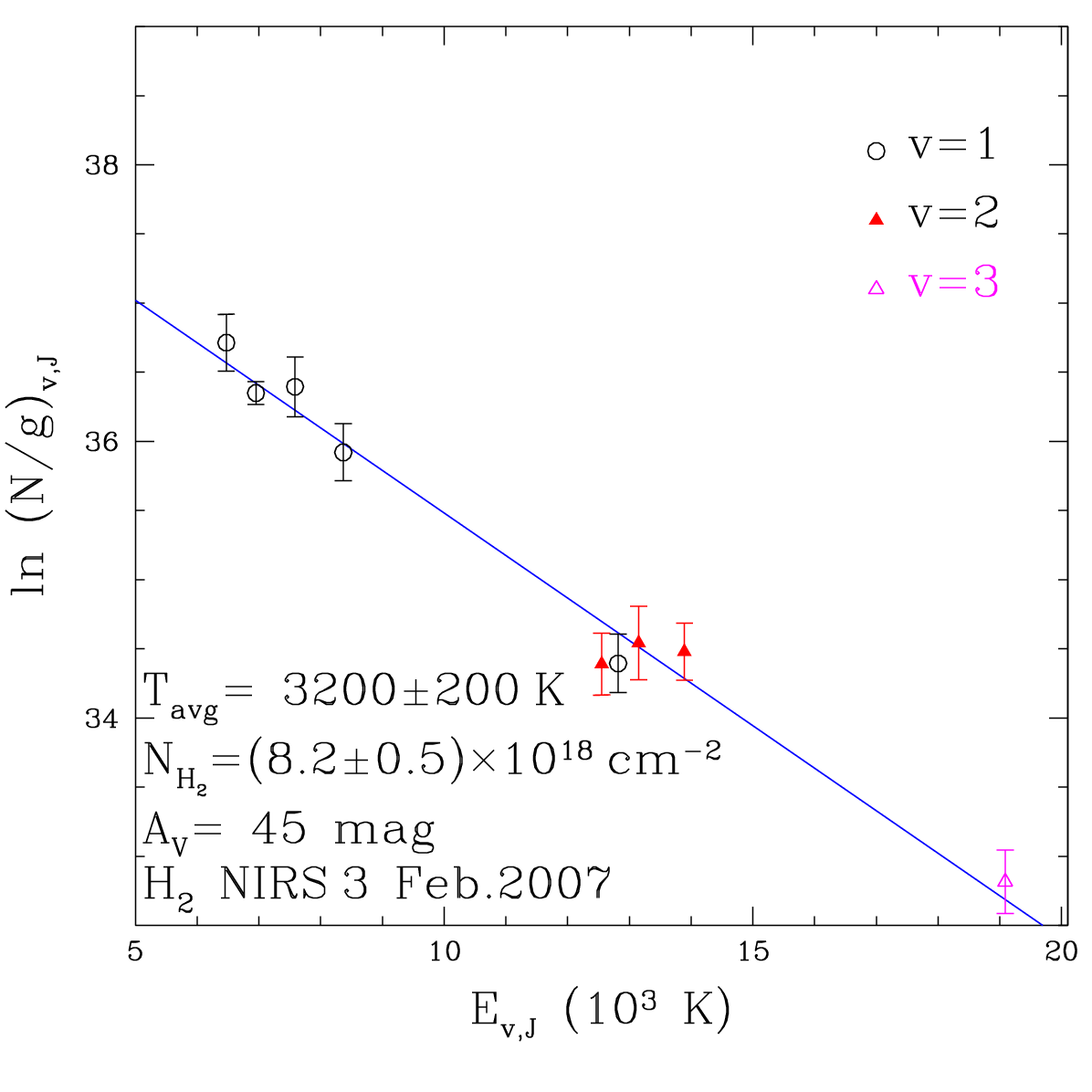}
   \includegraphics [width= 0.245\textwidth]{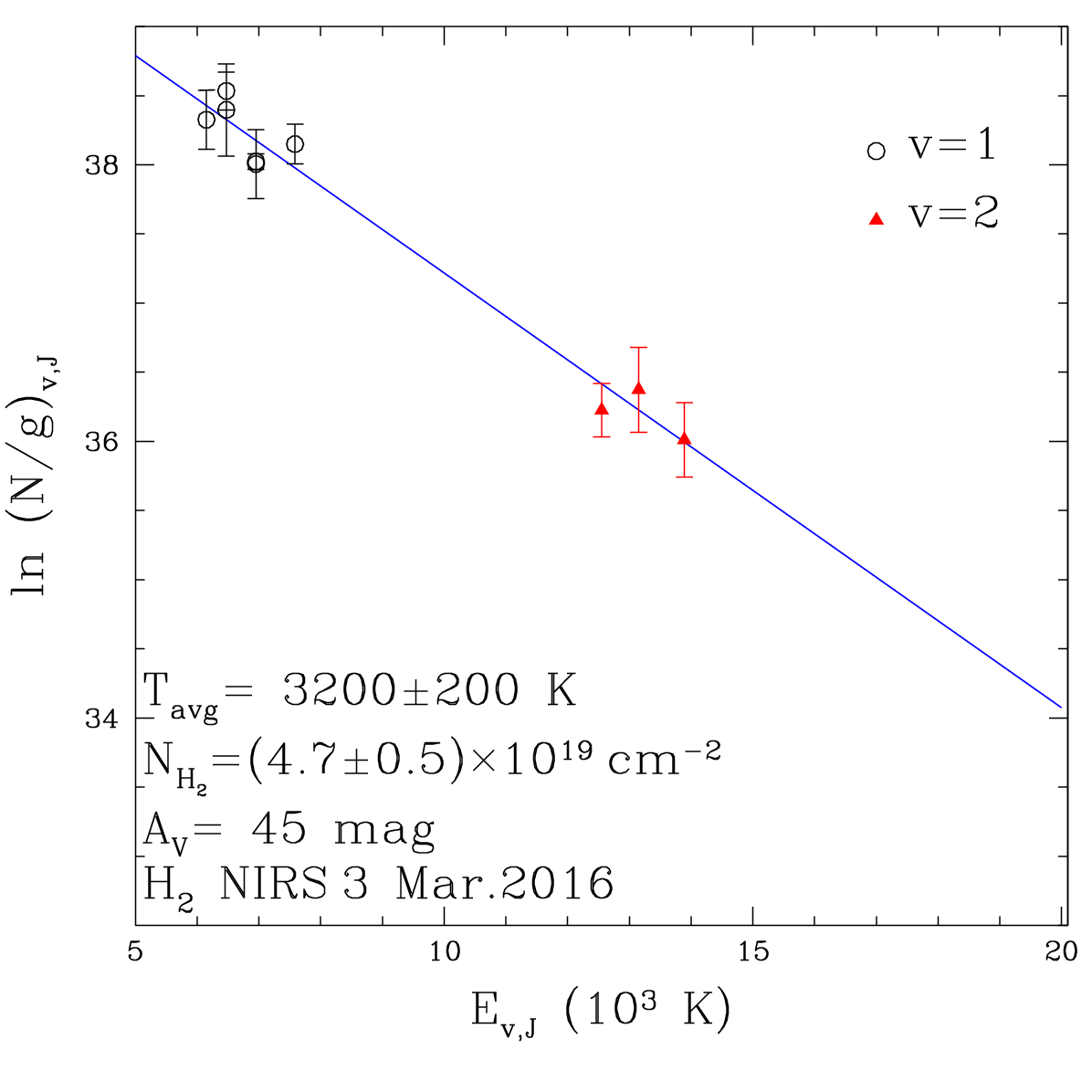}
   \includegraphics [width= 0.245\textwidth]{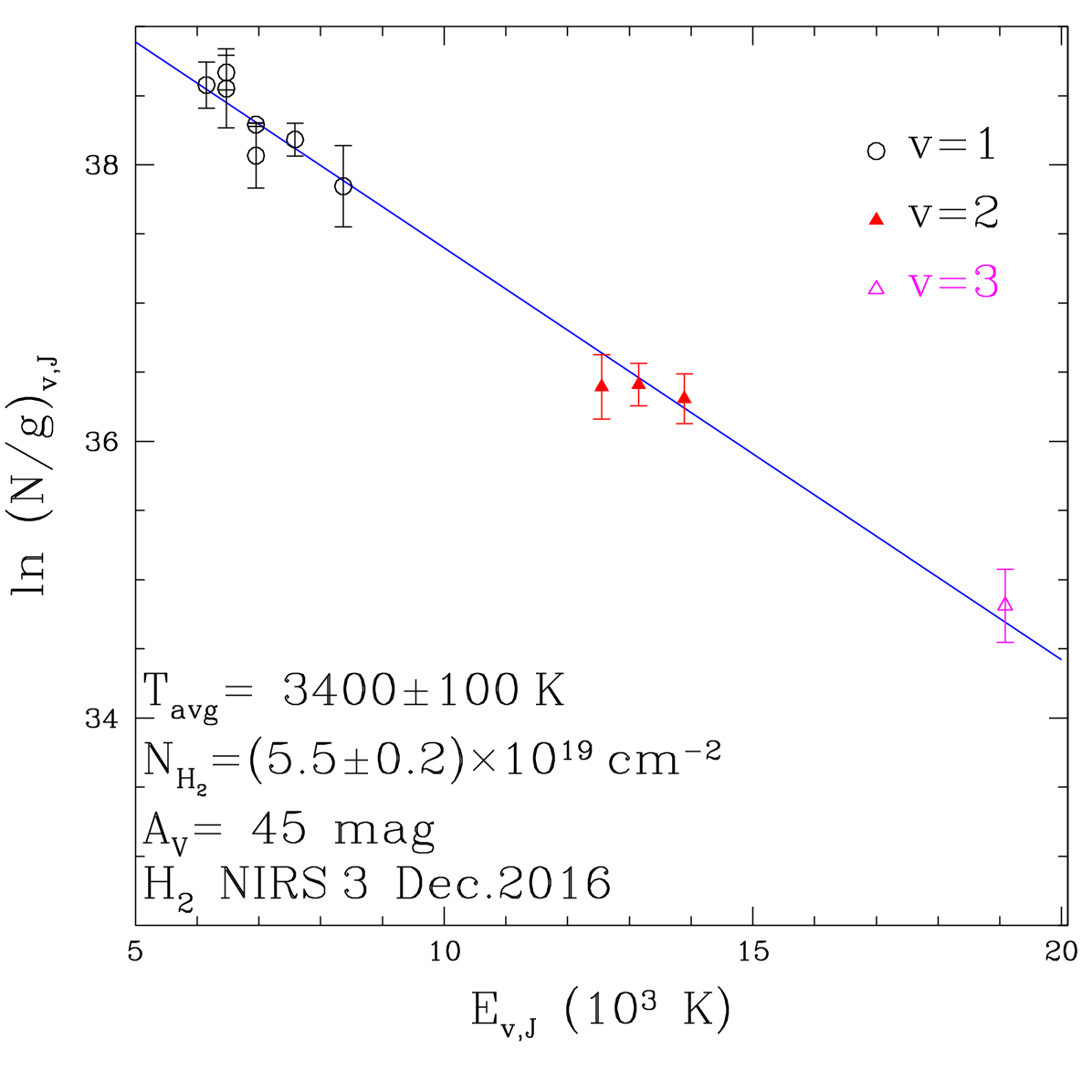}
   \includegraphics [width= 0.245\textwidth]{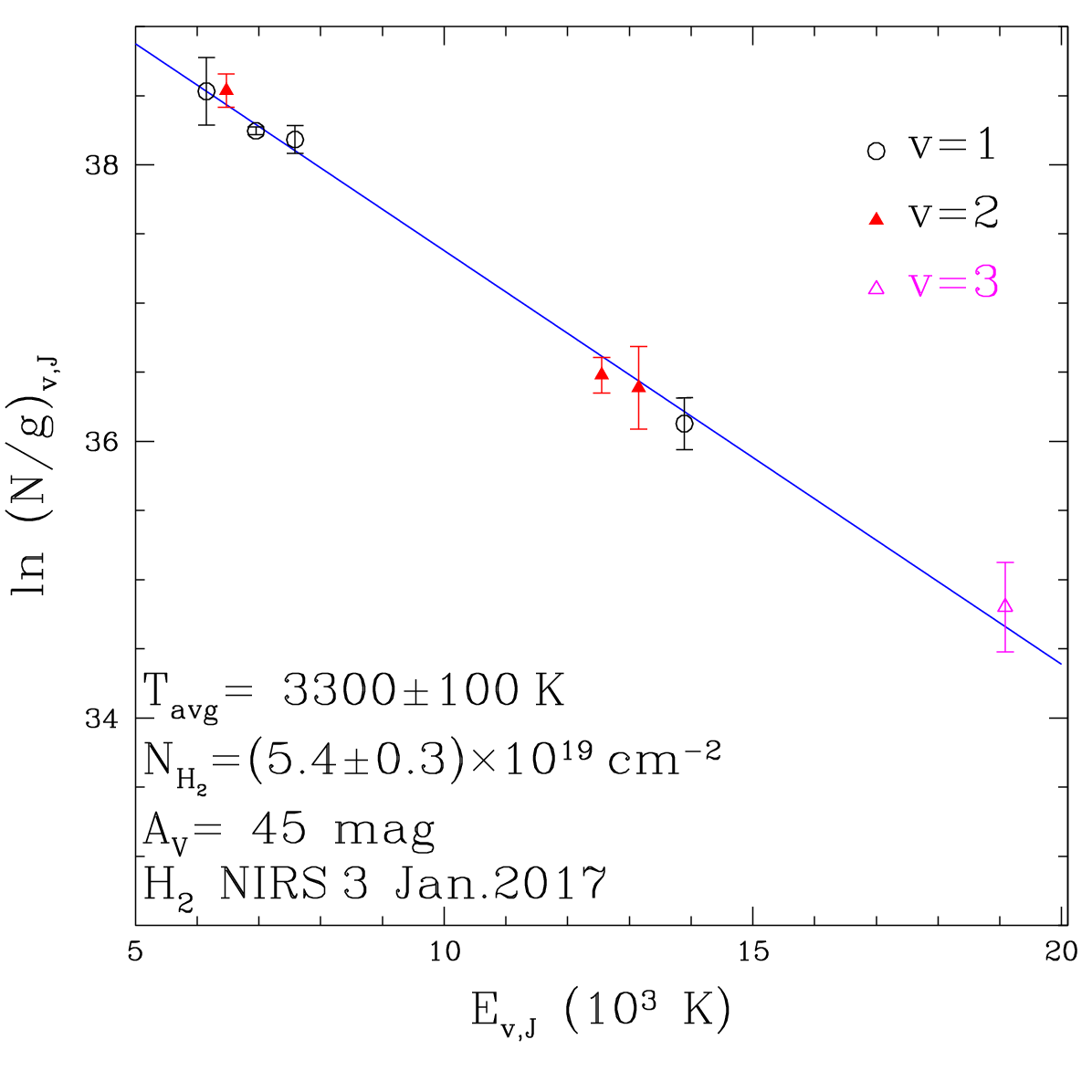}\\
   \includegraphics [width= 0.245\textwidth]{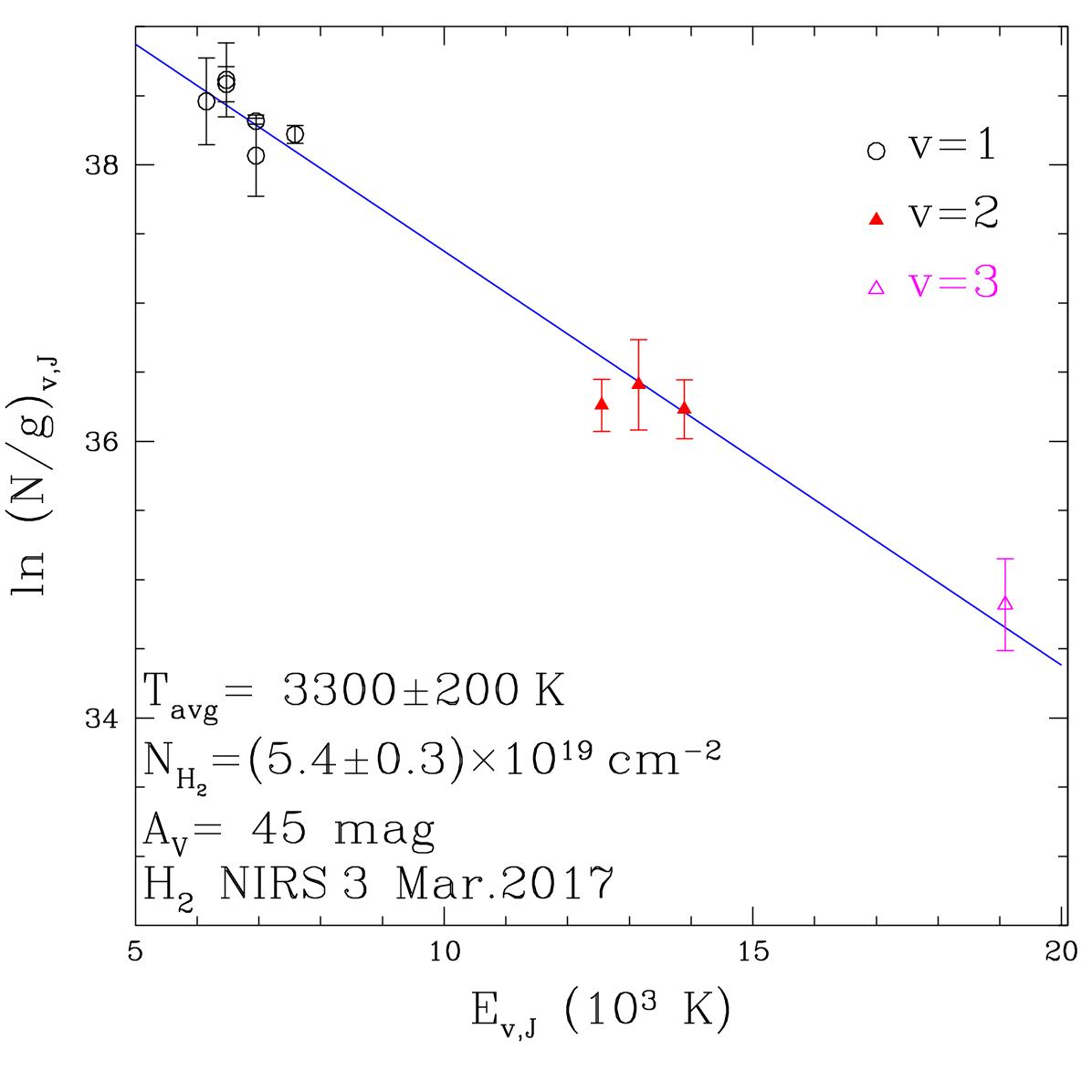}
   \includegraphics [width= 0.245\textwidth]{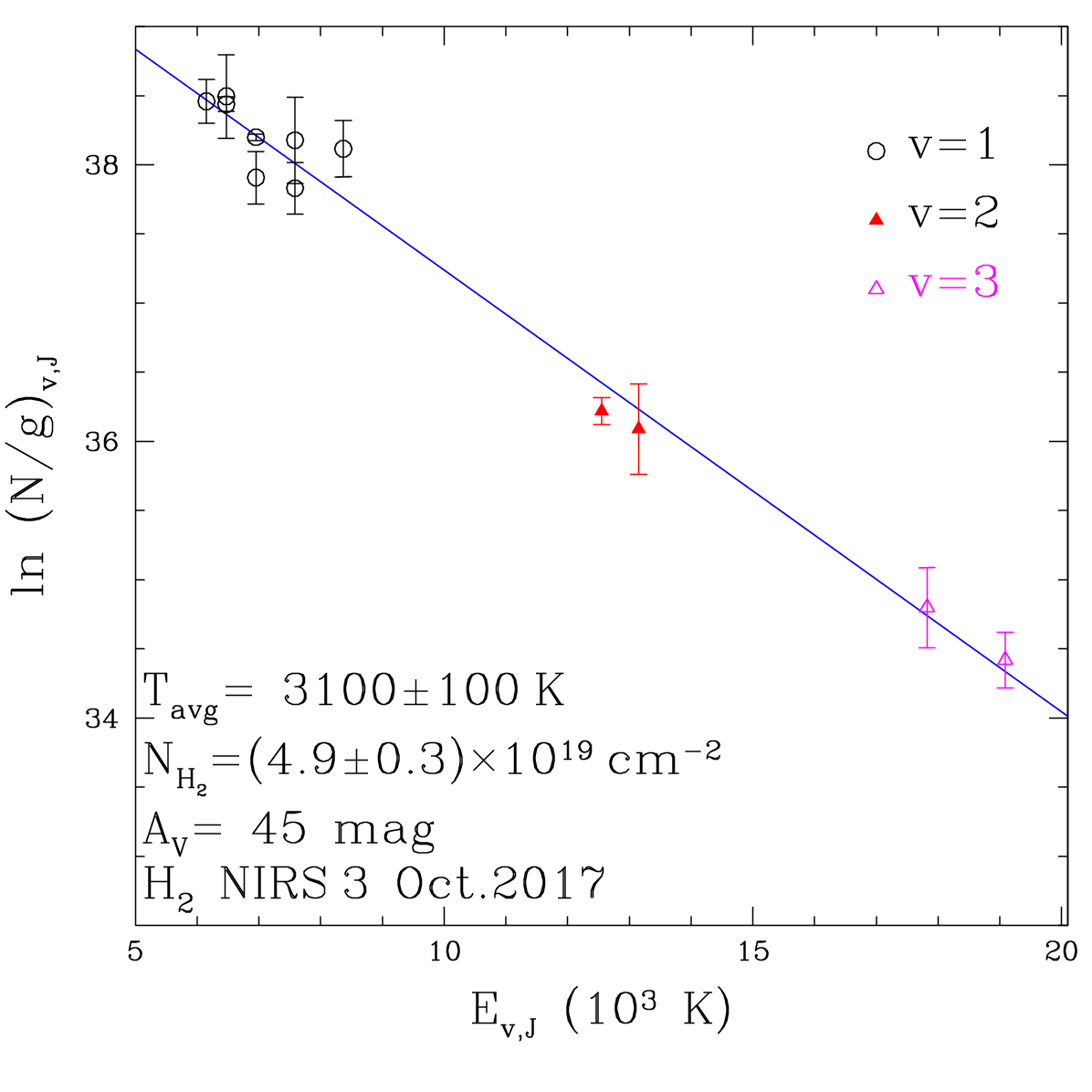}
   \includegraphics [width= 0.245\textwidth]{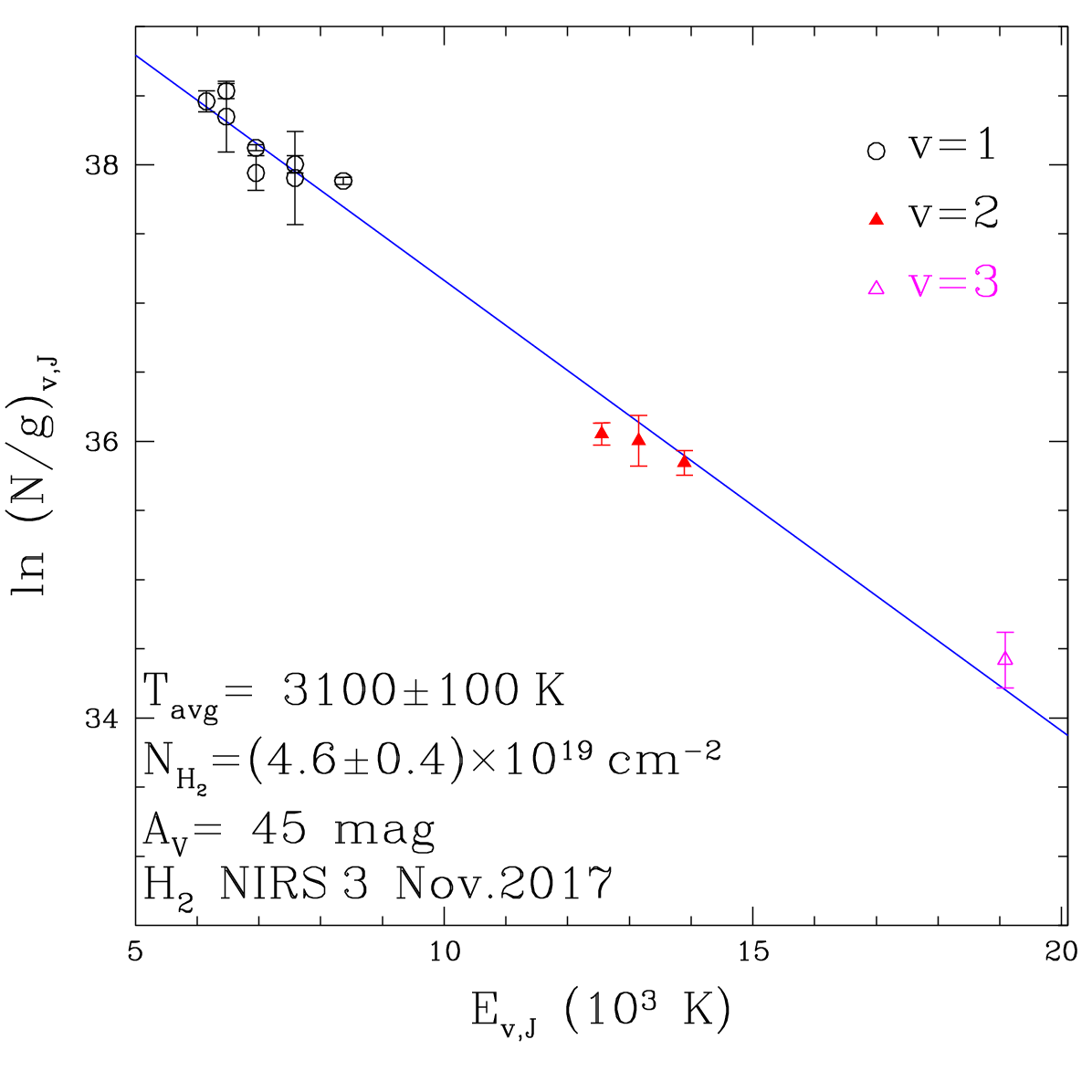}
   \includegraphics [width= 0.245\textwidth]{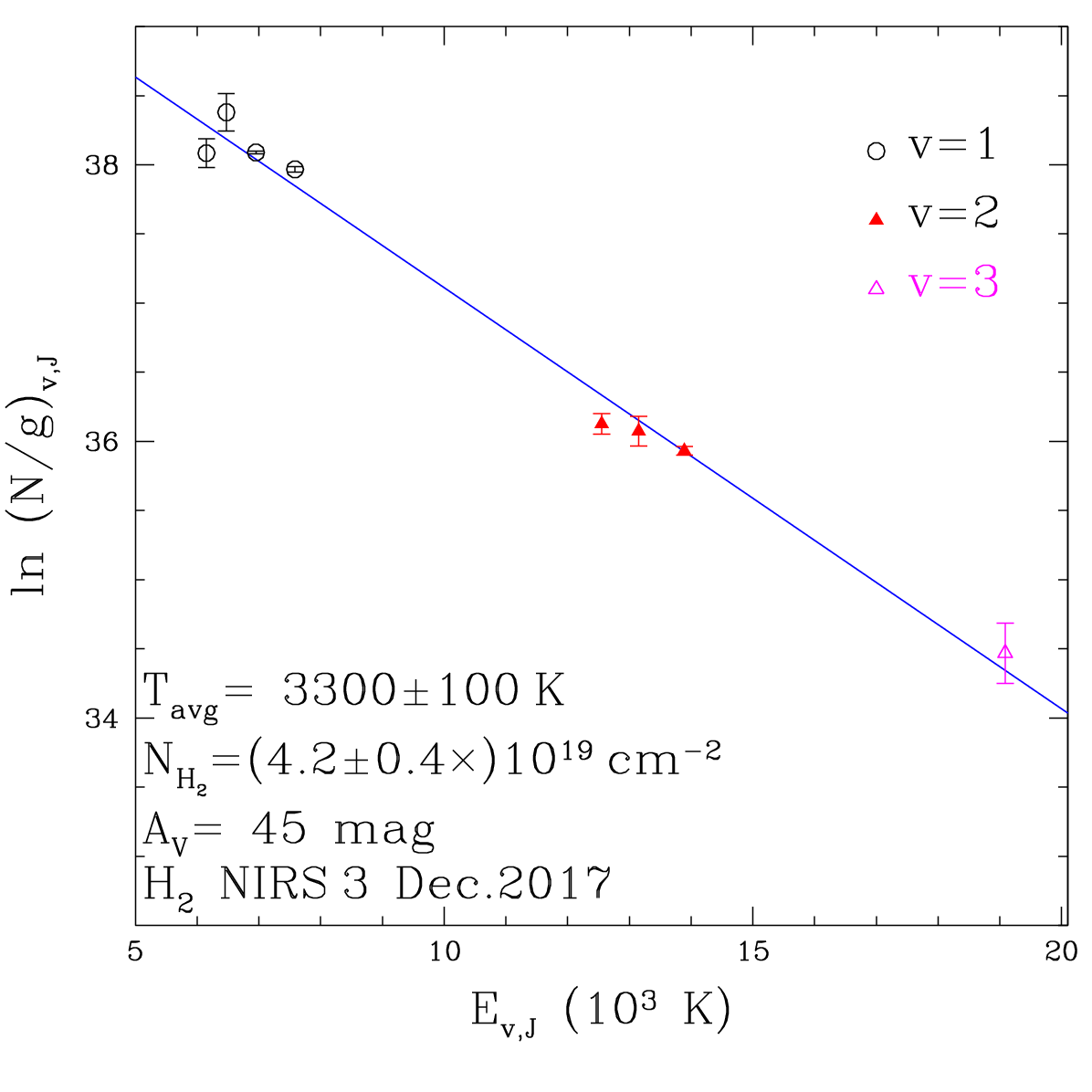}
   \caption{Multi-epoch H$_2$ ro-vibrational diagrams for the NIRS\,3 source (from February 2007 to December 2017). Different symbols indicate transitions from different vibrational levels. Derived visual extinction is labelled. The blue straight line represents the best fit through the whole dataset. The derived temperature and column density are also indicated.  \label{RVdiagNIRS3:fig}}
\end{figure*}

Figure~\ref{RVdiagNIRS3:fig} shows the ro-vibrational diagrams for each epoch. Results of each epoch fit are shown in each panel and also reported in Table~\ref{RV_NIRS3:tab}. 
The observed transitions originate from the vibrational levels $v$=1, 2 and 3 and are distributed over a straight line in the log-linear plot. This indicates that the gas should be mostly thermally excited (i.e. UV pumping is not detected or, if present, it is not the main source of excitation) at a single temperature. This is also confirmed by the H$_2$\,\mbox{1\,$-$\,0\,S(1)} and \mbox{2\,$-$\,1\,S(1)} ratio values, which are always larger than 3 (between 3.1 and 5), after being de-reddened by $A_\mathrm{V}$=45\,mag.

Even considering uncertainties, which can be as high as 200\,K, our results indicate that there is no clear temporal change in the H$_2$ gas temperature between the pre-burst and burst phase, with values in the the range of $T_{\rm ex}=$3100--3300\,K. 
On the other hand, the H$_2$ column density towards the source increases by a factor of $\sim$7 between February 2007 (8.2$\pm$0.5$\times$10$^{18}$\,cm$^{-2}$) and December 2016 (5.5$\pm$0.2$\times$10$^{19}$\,cm$^{-2}$), indicating that the burst is exciting the outflow gas at larger radii. The $N_\mathrm{H_2}$ values reach a plateau through March 2017, while, considering the large uncertainties, data after October 2017 suggest a potential decline. 

As noted in Section~\ref{maps:sec}, the $A_\mathrm{V}$ towards the source is 45$\pm$5\,mag. Given the large uncertainties, it does not change significantly (i.e. $\Delta A_V\leq$5\,mag) between 2007 and 2017.

\subsubsection{CO ro-vibrational diagrams}
\label{CORV_NIRS3:sec}

During the burst, the NIRS 3 spectra show $R-$ and $P-$branch low-J components of the CO $\mathrm{v}=2-0$ band head in absorption, absent during quiescence. In contrast, the CO band heads ($\mathrm{v}=2-0$ to $\mathrm{v}=5-3$) are in emission towards the outflow cavities. The absorption on source indicates cool or cold gas in the disc or envelope, as the low-J components are sensitive to gas from tens to several hundreds Kelvin, whereas the high-J transitions trace gas from several hundreds to several thousands Kelvins. Therefore, unlike the band heads observed in emission from the outflow cavity, the CO $\mathrm{v}=2-0$ low-J transitions in absorption must come from the dusty disc or envelope, not the inner gaseous disc.

The CO column density ($N_\mathrm{CO}$) and temperature ($T_\mathrm{CO}$) were derived using Boltzmann plots following \citet{goto} (see details in Appendix~\ref{rovib_NIRS3:Sec}). Figure~\ref{CO_rvdiag:fig} presents results for March and December 2016, and November 2017, whereas all epochs are presented in Figure~\ref{CO_rvdiag_all:fig}. Data were fitted with a single $T_{ex}$ value, though several epochs suggest a second, colder component ($T_{ex}<$100\,K) with higher column densities. In March 2016, about three months after the burst maximum, the CO gas had $T_{ex}$ of $\sim$220$\pm$20\,K and $N_\mathrm{CO}\sim$5$\times$10$^{19}$\,cm$^{-2}$. Both values increase in later epochs reaching $T_{ex}\sim$260--270\,K and $N_\mathrm{CO}\sim$5$\times$10$^{19}$\,cm$^{-2}$, with some temperature stratification. From November 2017, both values decrease, and the most energetic transitions ($E_J>$450\,K) show lower column densities.

The observed trend mirrors that of H$_2$: as the burst proceeds, the heatwave affects more of the disc and envelope, including colder areas, explaining
the delayed rise in column densities and temperatures of the molecules with respect to Br$\gamma$ and continuum light curve. Notably, H$_2$ and CO column densities are similar, but they trace different regions at different temperatures. H$_2$ samples the hot inner disc/outflow, while CO comes from a larger, colder disc-envelope zone.

When comparing the CO results (Table~\ref{CO_NIRS3:tab}), we see that in some epochs (i.e. January, March, and December 2017) several lines at high $E_J$ are not detected (see Figure~\ref{CO_rvdiag_all:fig}) due to the higher noise of the spectra. Therefore, the $N_\mathrm{CO}$ and $T_{ex}$ inferred values in such epochs are not fully consistent with the others (see Table~\ref{CO_NIRS3:tab}).

\begin{figure}
 \centering
   \includegraphics [width= 8.5cm]{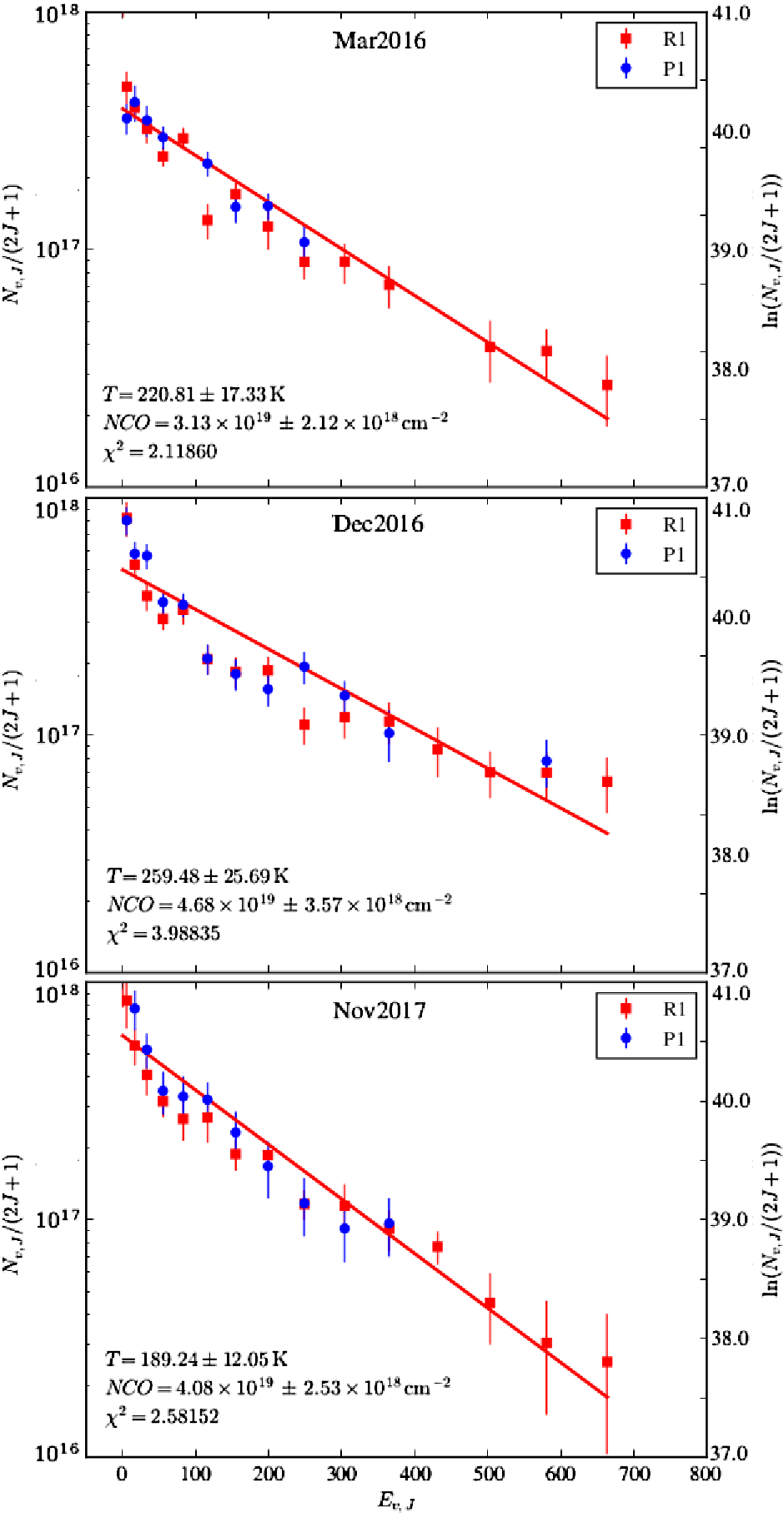}
    \caption{Boltzmann plots of the low-J CO (${\rm v}$=2-0) components for three epochs: March 2016 ({\it top}), December 2016 ({\it middle}), and November 2017 ({\it bottom}). Lines from the R- and P-branch are in red and blue, respectively.
\label{CO_rvdiag:fig}}
\end{figure}


\subsection{Multi-epoch spectra of the redshifted outflow cavity}
\label{spec_cavity:sec}

\begin{figure}
 \centering
   \includegraphics [width=9 cm]{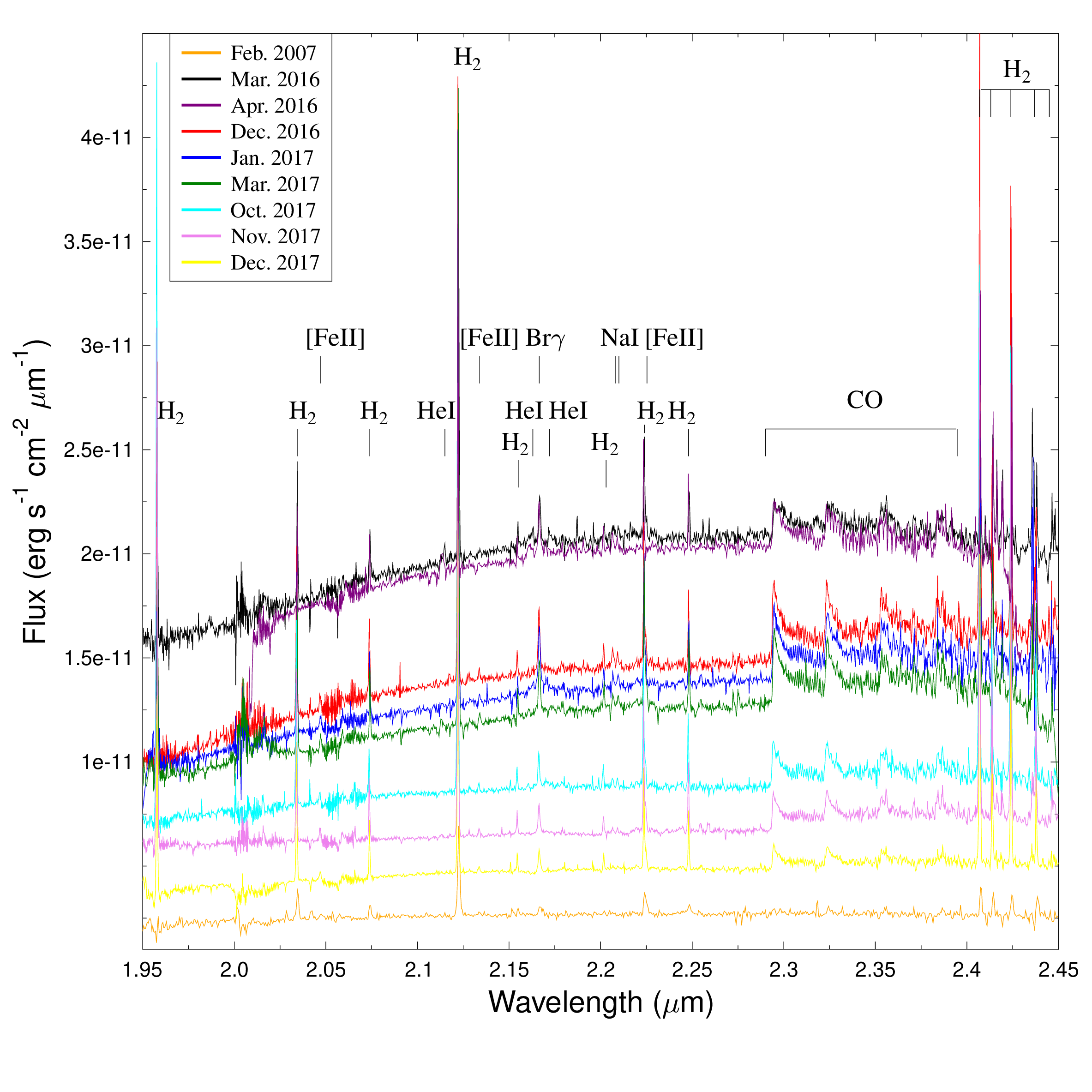}
   \caption{S255IR\,NIRS3 redshifted cavity $K$-band multi-epoch spectroscopy.
\label{cavity_spec:fig}}
\end{figure}

\begin{figure}
 \centering
   \includegraphics [width=9 cm]{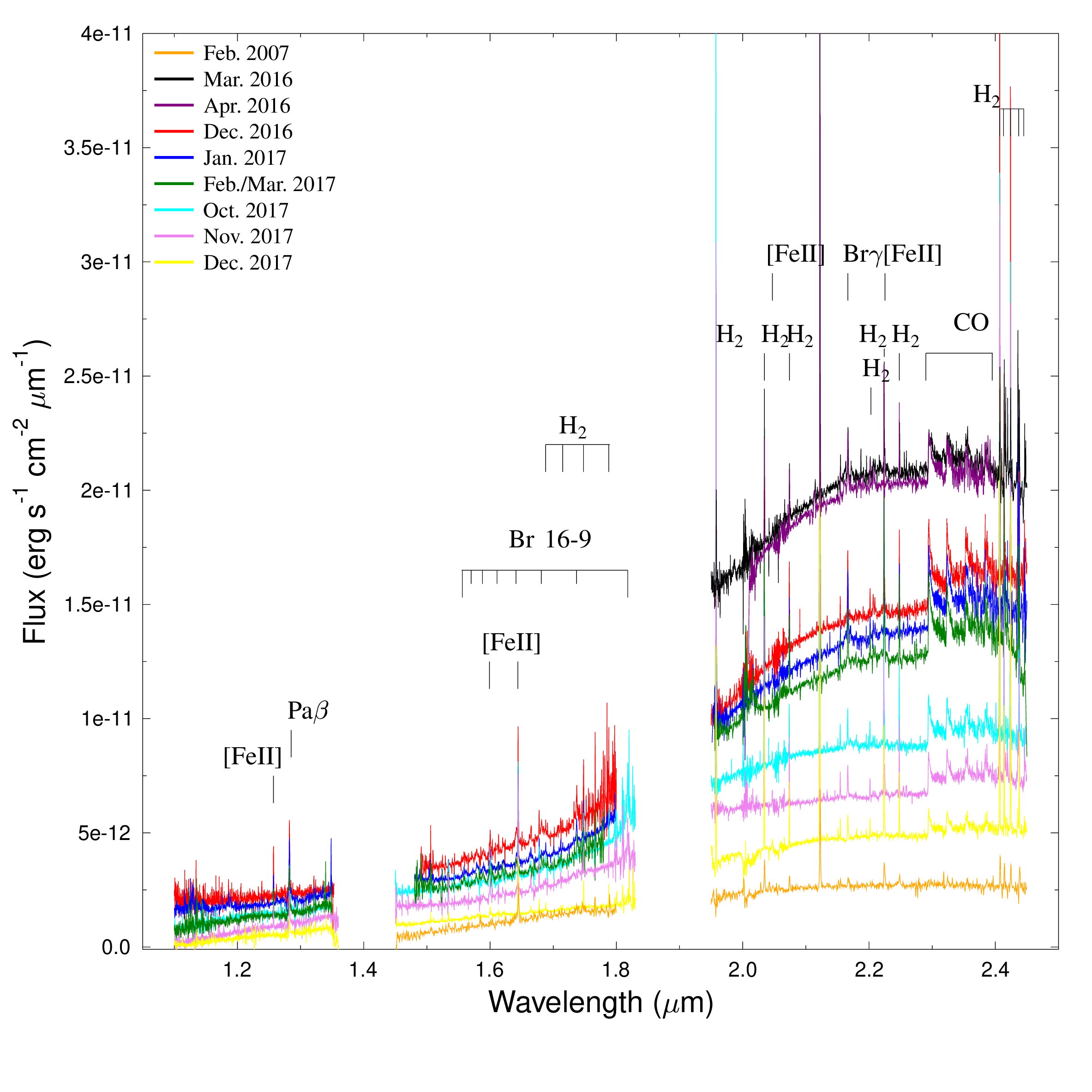}
   \caption{S255IR\,NIRS3 redshifted cavity $J$-, $H$-, and $K$-band multi-epoch spectroscopy.
\label{cavity_specJHK:fig}}
\end{figure}

\begin{figure}
 \centering
   \includegraphics [width=9 cm]{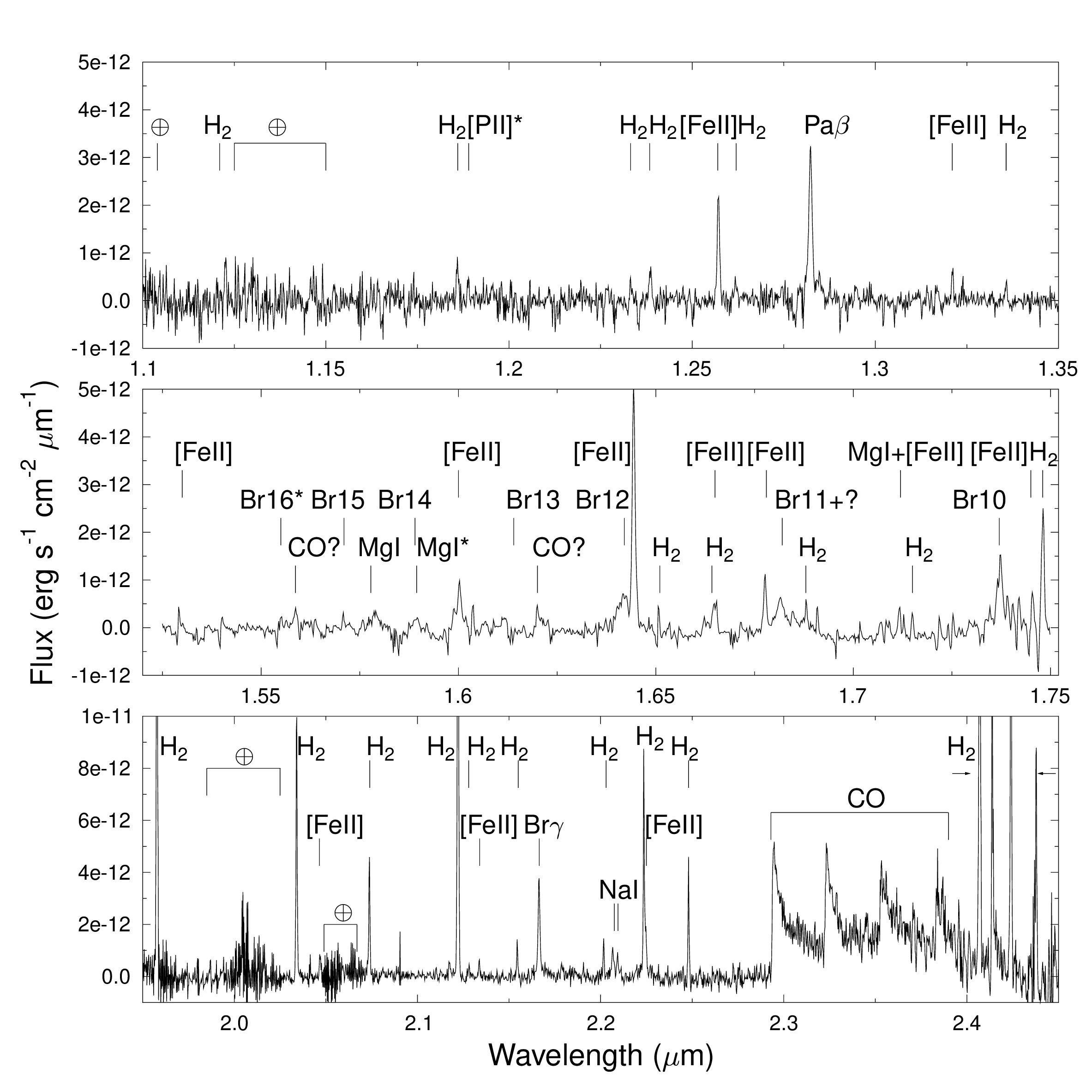}
   \caption{$J$-, $H$-, and $K$-band continuum-subtracted spectra of the redshifted cavity from December 2016. Detected spectral features are labelled.
\label{cavity_contsub_specJHK:fig}}
\end{figure}

Figure~\ref{cavity_spec:fig} shows multi-epoch $K$-band spectra of the NIRS\,3 redshifted outflow cavity. Figure~\ref{cavity_specJHK:fig} adds $J$- and $H$-band spectra (available from December 2016). Figure~\ref{cavity_contsub_specJHK:fig} presents December 2016 continuum-subtracted spectra with the main detected features.

The redshifted outflow cavity region used for the multi-epoch spectra lies $\sim$6$\arcsec$ from NIRS\,3 (Sect.~\ref{morphology:sec}; Fig.~\ref{tricolor:fig}).  At 1.78\,kpc, this corresponds to a projected distance of $\sim$10\,700\,au and the MYSO radiation takes at least 61\,days to reach it (depending on deprojection). Thus, Figures~\ref{NIRS3_spec:fig} and \ref{cavity_spec:fig} probe different times during the event. The March 2016 cavity spectrum therefore traces NIRS\,3 circumstellar emission $\lesssim$28 days after the burst peak (assumed happening at MJD$\sim$57429 in the cavity time frame).

Notably, the spectra of Fig.~\ref{cavity_spec:fig} are completely different from what is seen in Fig.~\ref{NIRS3_spec:fig} in two main aspects:
{\it i)} a less steep rising continuum; {\it ii)} plenty of emission lines.

Given NIRS\,3 geometry, disc and surrounding envelope partially or totally block the NIR emission of the inner disc and outbursting source, reddening the spectrum (see Fig.~\ref{NIRS3_spec:fig}). On the other hand, the redshifted outflow cavity also scatters the light from NIRS\,3 inner disc regions and allows us to peer directly into the central accreting region. The  visual extinction towards the outflow cavity is much lower than that towards the source (see Fig.~\ref{Av:fig}) and allows us to detect both line and continuum emission at shorter wavelengths, and to monitor how the hot gas in the inner disc evolves as the burst proceeds.

Due to the lower $A_\mathrm{V}$, Figs.~\ref{cavity_spec:fig} and \ref{cavity_specJHK:fig} display rising continua, which are less steep than those of Figure~\ref{NIRS3_spec:fig} and peak in the $K$ band around 2.2\,$\mu$m. As the burst fades, the continuum flux decreases and flattens until, in the last epoch (December 2017, in yellow), its shape barely resembles the pre-outburst spectrum (February 2007, orange spectrum). These observations suggest that, as the burst proceeds, a larger area of the dusty disc is heated just below the dust sublimation temperature ($\sim$1500\,K) peaking in the $K$ band.

Tables~\ref{spec_red_H2:tab} and \ref{spec_red_lines:tab} report, respectively, the observed fluxes of H$_2$ and other identified lines in the spectra at each epoch. The main emitting features (see Figs.~\ref{cavity_spec:fig}, \ref{cavity_specJHK:fig}, and \ref{cavity_contsub_specJHK:fig}) are atomic ({\ion{H}{i}}, {\ion{He}{i}}, {\ion{Na}{i}}, {\ion{Mg}{i}}), molecular (H$_2$, CO band heads) and forbidden ({[\ion{Fe}{ii}]}) lines. These features are typically detected in the NIR spectra of low-mass EXor-like outbursts~\citep[see e.g.][]{audard,giannini}. Because of the higher noise in the $H$ and $J$ bands, some features are just tentatively identified (e.g. CO and {\ion{Mg}{I}} in the $H$-band; see Fig.~\ref{cavity_contsub_specJHK:fig}). Indeed, both $J$ and $H$ bands show strong line residuals (both in emission and absorption) after subtracting telluric and OH lines. Because of this and the high veiling of NIRS\,3, no obvious photospheric feature was identified in the spectra.

Among the identified emitting lines, only the Pa$\beta$ line shows two velocity components. The brightest peak has a radial velocity around $\sim$0\,km\,s$^{-1}$, while a second, fainter component is highly redshifted at $\sim$520$\pm$80\,km\,s$^{-1}$ (December 2016 and January 2017 epochs). In addition to these two resolved components, the main feature also displays a blueshifted shoulder at $\sim$-200\,km\,s$^{-1}$. As the burst fades, the intensity of both components and the redshifted velocity decrease. By the last epoch (December 2017), the line flux drops by four times, the redshifted component's velocity is ${\rm v_r}$=340$\pm$80\,km\,s$^{-1}$, and the blueshifted shoulder disappears. The FWZI of the line drops from $\sim$1200\,km\,s$^{-1}$ (December 2016 and January 2017 epochs) to $\sim$700\,km\,s$^{-1}$ (see the bottom panel of Fig.\,\ref{FWZI:fig}).

In contrast, the Br$\gamma$ line is single peaked at $\sim$0\,km\,s$^{-1}$, but has broad wings and a redshifted shoulder, and its profile cannot be fitted by a single Gaussian. The FWZI increases $\sim$550\,km\,s$^{-1}$ (March/April 2016) to $\sim$700\,km\,s$^{-1}$ (December 2016), then drops to $\sim$600\,km\,s$^{-1}$ after one year (see the bottom panel of Fig.\,\ref{FWZI:fig}). This trend parallels Pa$\beta$, though Pa$\beta$ FWZI drops more quickly. The Br$\gamma$ FWHM shows a similar pattern, rising from $\sim$150\,km\,s$^{-1}$ to $\sim$190\,km\,s$^{-1}$ and then dropping to 170-150\,km\,s$^{-1}$ by late 2017 (see the top panel of Fig.\,\ref{FWZI:fig}). 
Also the H$_2$ 1-0\,S(1) line is single peaked near $\sim$0\,km\,s$^{-1}$, while the {[\ion{Fe}{ii}]} lines at 1.257 and 1.644\,$\mu$m appear slightly redshifted (10 and 50\,km\,s$^{-1}$). However, given velocity uncertainties between 20 and 70\,km\,s$^{-1}$, depending on the line $S/N$, this is not conclusive.

\begin{figure}
 \centering
   \includegraphics [width=9 cm]{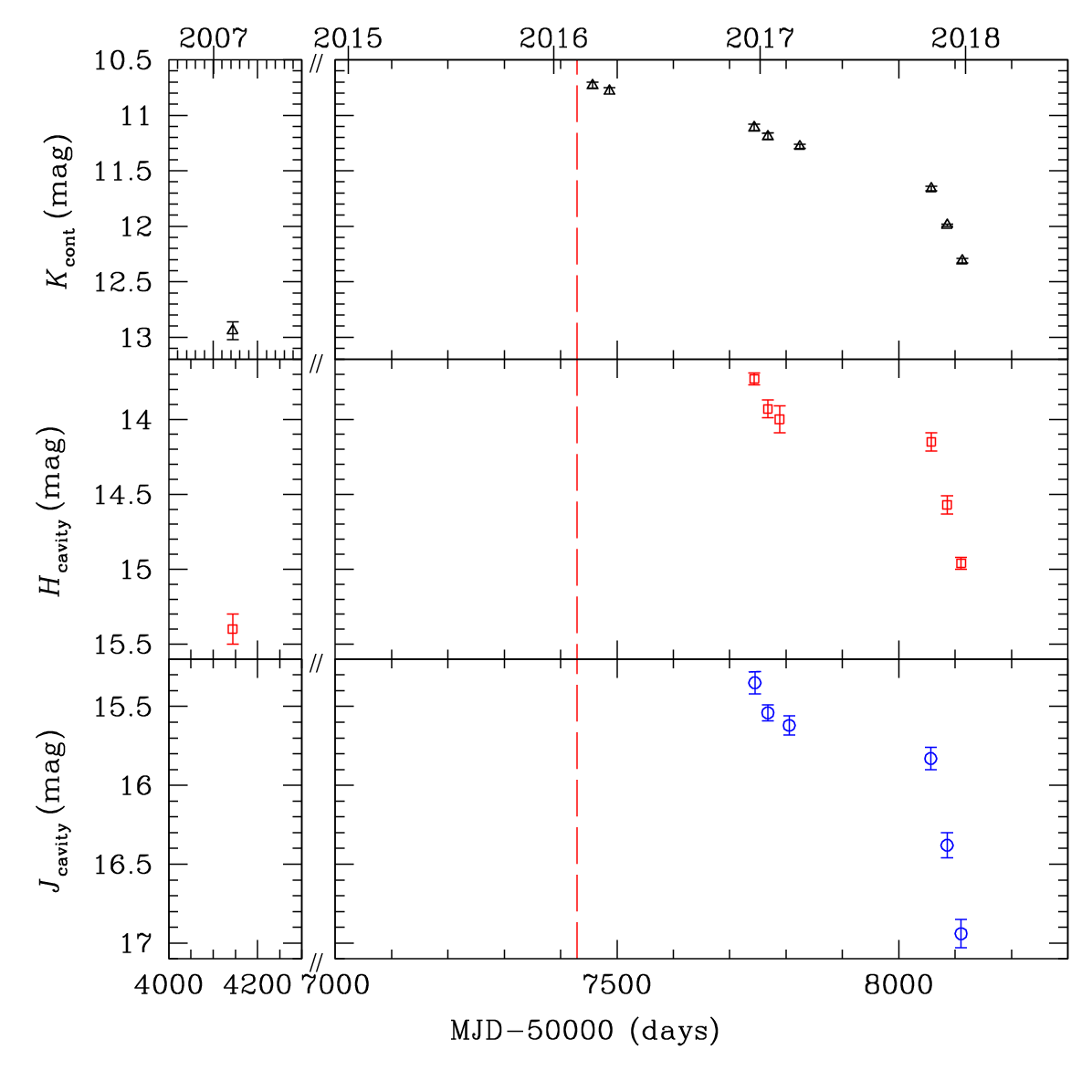}
   \caption{$J$- ({\it bottom}), $H$- ({\it middle}), and $K$-band ({\it top}) light curves towards the redshifted outflow cavity as measured from the multi-epoch spectra. The dashed red-line indicates the presumed epoch of the burst maximum in the time-frame of the cavity (see text).
\label{cavity_lightcurves:fig}}
\end{figure}

Figure~\ref{cavity_lightcurves:fig} shows the $J$-, $H$-, and $K$-band light curves towards the redshifted outflow-cavity (Table~\ref{cavity_phot:tab}).
The $K$-band light curve (Fig.~\ref{cavity_lightcurves:fig}, top) slowly declines after the maximum (dashed red line; 61 days after the on-source light curve maximum) (0.00147(8)\,mag\,day$^{-1}$) with a sharp drop in the last three epochs (0.0118(6)\,mag\,day$^{-1}$). Because these slopes differ from those inferred on-source (see Sect.~\ref{NIRS3spectra:sec} and the top panel of Fig.~\ref{NIRS3_lightcurve:fig}), the NIR light of the accretion burst is clearly reprocessed differently depending on the viewing angle and extinction path. 
The $H-$ and $J-$band light curves (Fig.~\ref{cavity_lightcurves:fig}, middle and bottom panels) exhibit similar behaviors, featuring a fast initial decline between December 2016 and February 2017 (0.007(2)\,mag\,day$^{-1}$ and 0.004(2)\,mag\,day$^{-1}$, respectively), followed by a sharp drop in the final three epochs (0.015(1)\,mag\,day$^{-1}$ and 0.020(2)\,mag\,day$^{-1}$, respectively).

\begin{figure}
 \centering
   \includegraphics [width=9 cm]{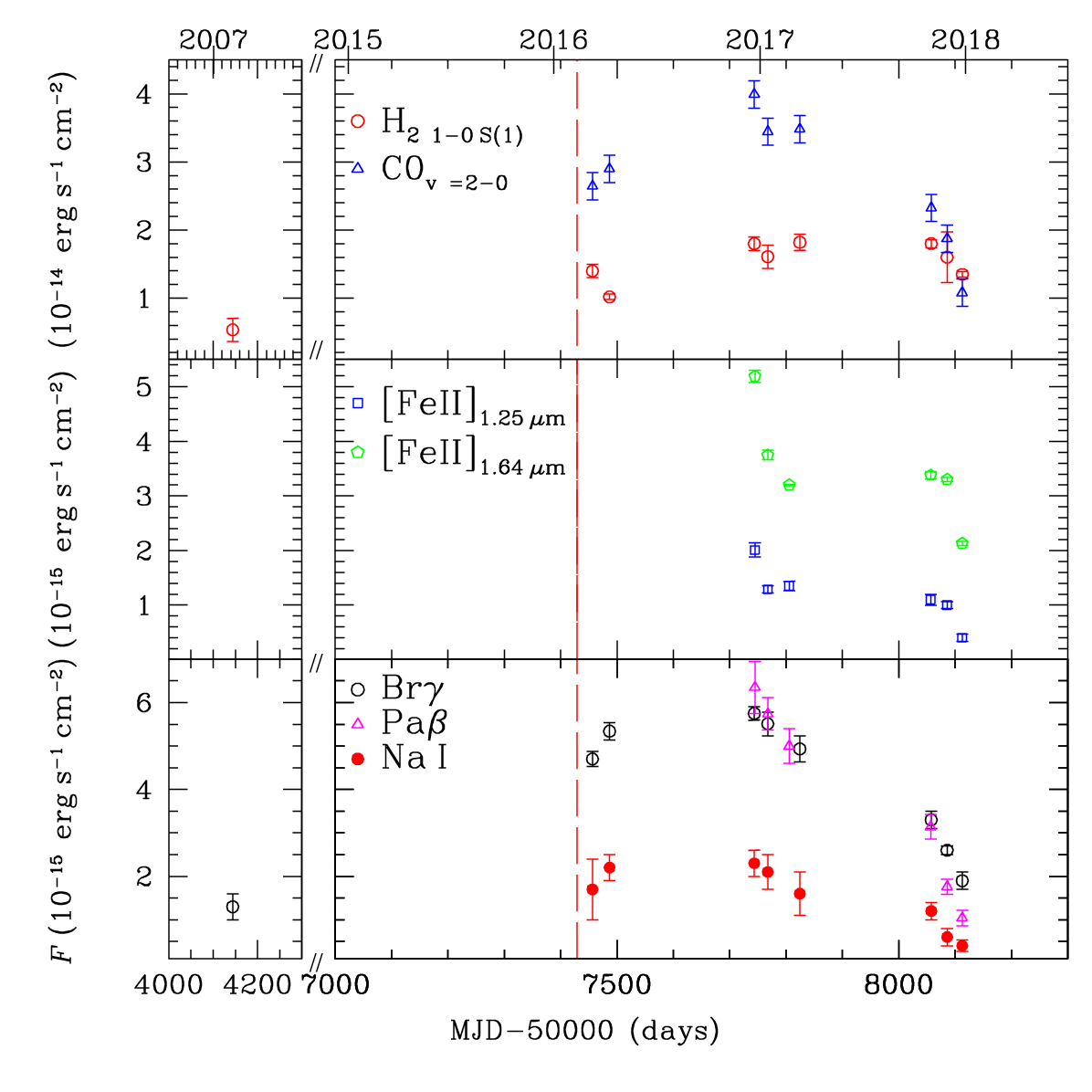}
   \caption{Line flux variability of the multi-epoch spectra towards the redshifted outflow-cavity. {\it Top:} line flux variability of the H$_2$ 1-0\,S(1) line and CO $\mathrm{v}=2-0$ band head. {\it Middle:} line flux variability of the [\ion{Fe}{ii}] lines at 1.25\,$\mu$m and 1.64\,$\mu$m. {\it Bottom:} line flux variability of the Br$\gamma$, Pa$\beta$, and \ion{Na}{I} doublet lines. The dashed red-line indicates the presumed epoch of the burst maximum in the time-frame of the cavity (see text).
\label{line_lightcurves:fig}}
\end{figure}

The evolution of the brightest lines (CO $\mathrm{v}=2-0$, H$_2$ 1-0\,S(1), Br$\gamma$, Pa$\beta$, \ion{Na}{I} doublet, and [\ion{Fe}{ii}] at 1.25 and 1.64\,$\mu$m) is shown in Fig.~\ref{line_lightcurves:fig}.
While the continuum towards the cavity traces both the star and inner dusty disc, the detected lines trace different processes: accretion ({\ion{H}{i}}, {\ion{He}{i}}), ejection and winds (H$_2$, {[\ion{Fe}{ii}]}) and disc (CO, {\ion{Na}{i}}, {\ion{Mg}{i}}).
As the burst proceeds, these lines evolve, some brighten, fade, or disappear. For example, the {\ion{He}{i}} lines seen March/April 2016 ($\sim$28 and 58 days after maximum) disappear from December 2016 onwards (see Fig.~\ref{cavity_spec:fig}), linking them to the accretion outburst. Other gas tracers behave differently. Notably, emission line fluxes peak months after the outburst maximum and do not follow the continuum. Br$\gamma$ and {\ion{Na}{i}} (bottom panel, black and red circles, respectively) are first to peak 100–-200\,days after maximum, while Pa$\beta$ (magenta triangles) shows a similar but steeper decline (possibly due to increasing extinction; see Sect.~\ref{scattering:sec}). 
The CO band-head light curve (top panel, blue triangles) follows Br$\gamma$ and {\ion{Na}{i}}, but may peak $\sim$50--100 days later. The H$_2$ light curve (red circles) is flatter, peaking between December 2016 and October 2017, similar to on-source emission. [\ion{Fe}{ii}] line fluxes at 1.25 and 1.64\,$\mu$m (middle panel, blue and green squares, respectively), tracing the jet, behave erratically: a fast decline after December 2016 to February 2017, then remain roughly constant (1.25\,$\mu$m) or increase (1.64\,$\mu$m) until November 2017, and finally drop in December 2017.

Notably, the Br$\gamma$ light curve differs from that on-source (Fig.~\ref{NIRS3_lightcurve:fig}, middle panel), implying different emitting regions. This is supported by contrasting FWZI and FWHM, suggesting that \ion{H}{i} emission in scattered light has multiple components from both accretion and ejection.

\subsubsection{Scattering and visual extinction variability}
\label{scattering:sec}

A striking feature seen in the $J$-band spectra is the presence of faint H$_2$ lines from vibrational levels 3 and 2 (see the top panel of Fig.~\ref{cavity_contsub_specJHK:fig} and Table~\ref{spec_red_H2:tab}). Such features are typically invisible in regions with visual extinction greater than $\sim$10\, mag~\citep[see e.g.][]{caratti15}.  

\begin{figure}
 \centering
   \includegraphics [width=9 cm]{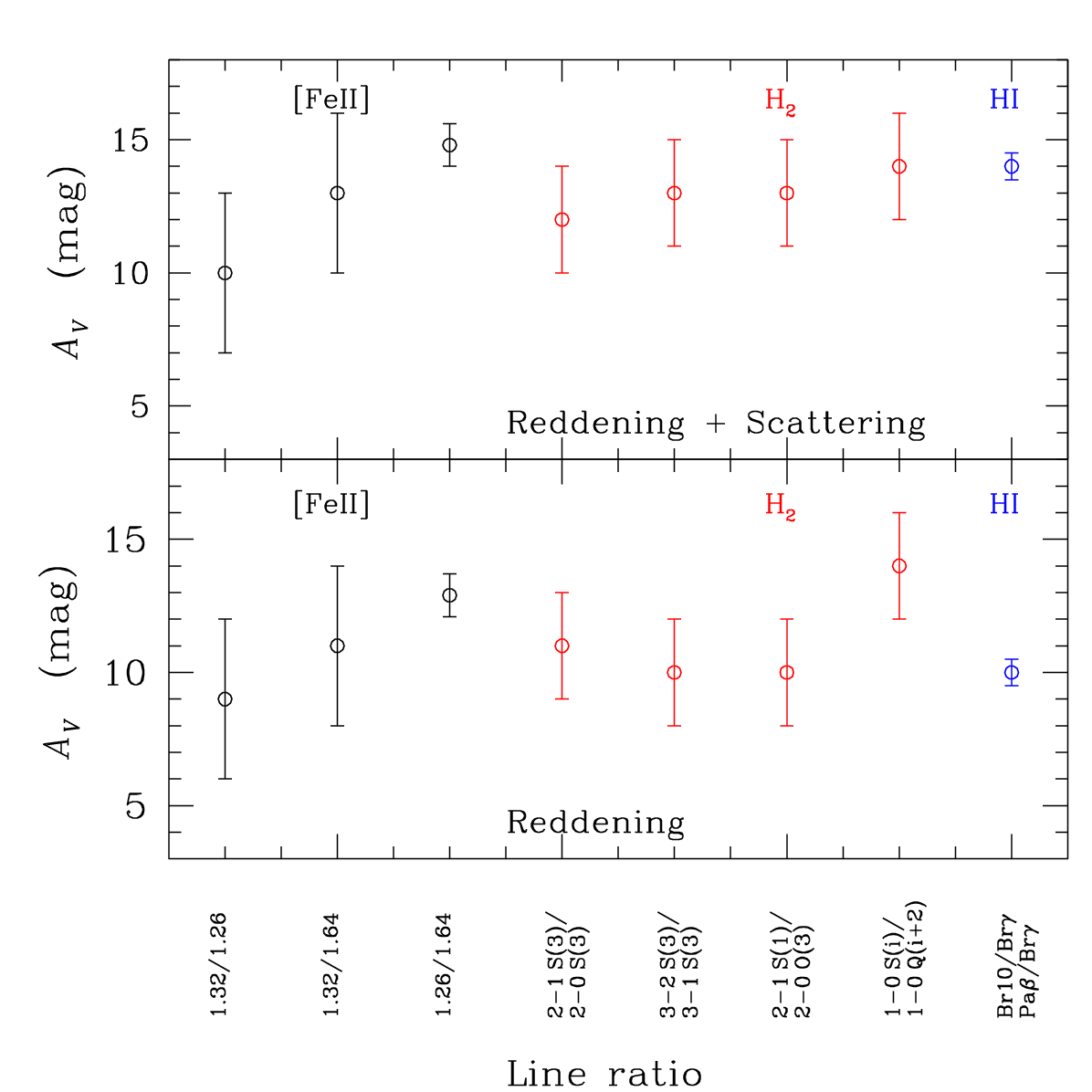}
   \caption{{\it Bottom:} Visual extinction values derived from Eq.~\ref{eq:av} using line ratios from [\ion{Fe}{ii}] (black), H$_2$ (red) and \ion{H}{i} (blue) (spectra from December 2016).
   {\it Top:} Line fluxes have been corrected for scattering using \citet{draine2001} model. 
\label{Av_plot:fig}}
\end{figure}

Our analysis must consider both interstellar extinction (which reddens spectra) and scattering from the outflow cavity walls (which blues the emission). Both processes change the observed spectra in scattered light. Calculations of $A_\mathrm{V}$ using Eq.~\ref{eq:av} (considering only reddening) yield inconsistent results depending on the line pairs used.
For example, from the spectra of December 2016, we infer $A_\mathrm{V}$=14$\pm$2\,mag from the H$_2$ line ratios in the $K$-band (i.e. \mbox{1\,$-$\,0\,S(i)}/\mbox{1\,$-$\,0\,Q(i+2)}), and $A_\mathrm{V}$=10$\pm$2\,mag and 11$\pm$2\,mag from H$_2$ line ratios of transitions from the $J$- and $K$-band (i.e. \mbox{3\,$-$\,1\,S(i)}/\mbox{3\,$-$\,2\,S(i)}, and \mbox{2\,$-$\,0\,S(i)}/ \mbox{2\,$-$\,0\,O(i+2)}/ \mbox{2\,$-$\,1\,S(i)}; see Table~\ref{spec_red_H2:tab} and the bottom panel of Fig.~\ref{Av_plot:fig}). A similar result is obtained from the [\ion{Fe}{ii}] line ratios at 1.26/1.64\,$\mu$m, 1.32/1.64\,$\mu$m and 1.26/1.32\,$\mu$m, which give $A_\mathrm{V}$=12.9$\pm$0.8, 11$\pm$3, and 9$\pm$3\,mag, respectively. Taking into account the \ion{H}{i} ratios (Br10/Br$\gamma$ and Br$\gamma$/Pa$\beta$) and adopting the models by \cite{KF}~\citep[see e.g.][]{edwards}, we obtain $A_\mathrm{V}$=10.0$\pm$0.5\,mag (see the bottom panel of Fig.~\ref{Av_plot:fig}).

Greater wavelength separation between line pairs increases the blueing effect and decreases the inferred $A_\mathrm{V}$. We tested various dust grain models to correct for scattering; while none fit perfectly, \citet{draine2001} model B (R$_V$=5.5) is most consistent and used for our corrections (see the top panel of Fig.~\ref{Av_plot:fig}).

\begin{figure}
 \centering
   \includegraphics [width=9 cm]{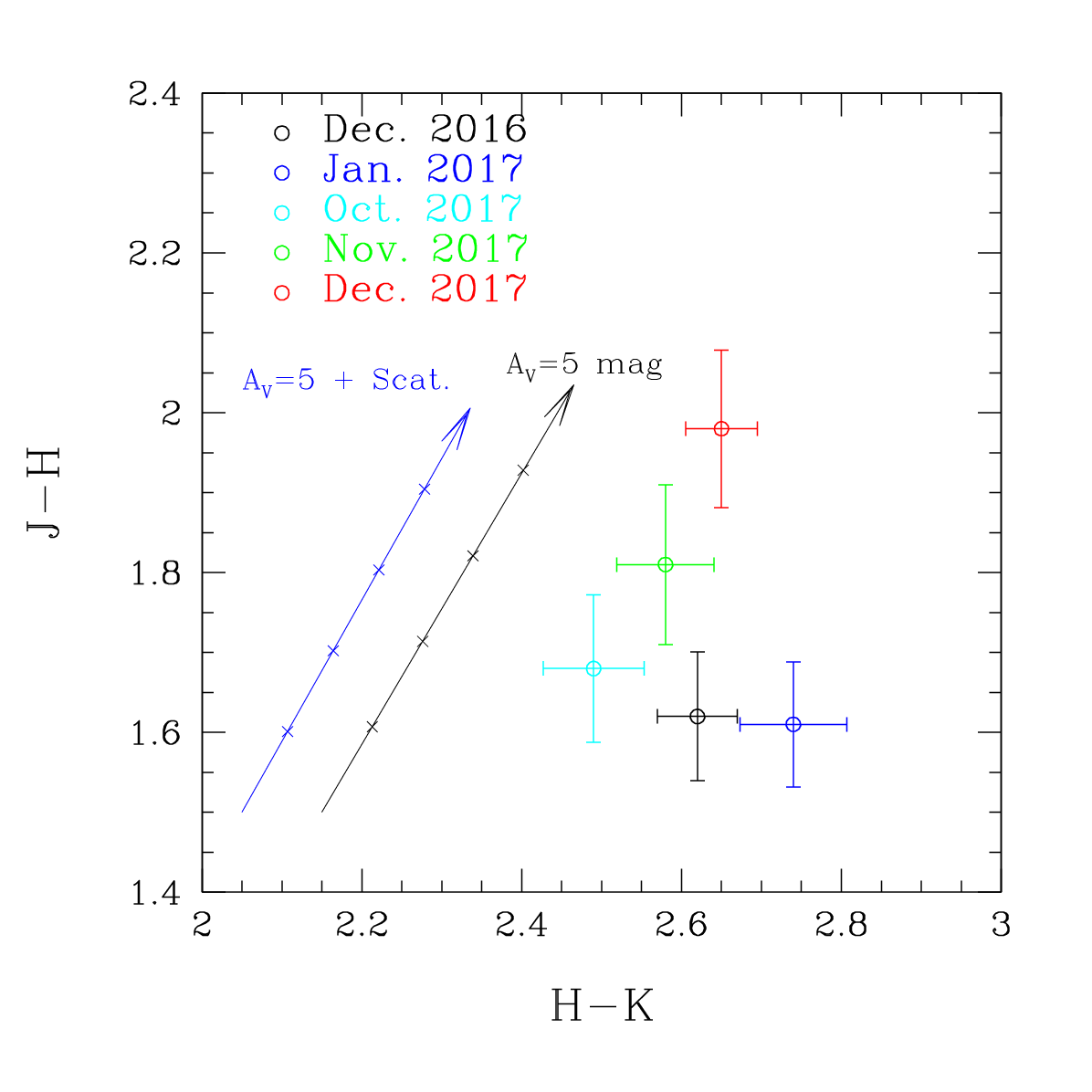}
   \caption{$J-H$ and $H-K$ plot of multi-epoch photometry towards the redshifted cavity. Different epochs are plotted in different colours. To avoid variability, only photometric points observed within 2 days have been considered for the plot. Arrows show a reddening vector of $A_V$=5\,mag (black arrow) and the same reddening vector after scattering is taken into account (blue arrow).
\label{col_col_plot:fig}}
\end{figure}

The $A_\mathrm{V}$ weighted-mean values from the different species at different epochs are reported in Table~\ref{Av:tab}. 
Weighted-mean $A_\mathrm{V}$ values at different epochs are in Table 2. Between March 2016 and March 2017, $A_\mathrm{V}$ averages 13.7–14.7 mag, with some epochs having large errors (up to 5\,mag) due to limited line pairs and low $S/N$. We use a mean $A_\mathrm{V}$=14.0$\pm$0.3\,mag for correcting line fluxes in this period.
In the last three epochs (October–December 2017), inferred visual extinction rises by several magnitudes (16$\pm$2\,mag to 18$\pm$3\,mag). This is also supported by the steeper J-band continuum decline (see Fig.~\ref{cavity_lightcurves:fig}). Figure~\ref{col_col_plot:fig} shows this as a $\Delta A_V$$\sim$3--4\,mag reddening in the colour-colour ($J-H$ vs. $H-K$) plot, based on photometric points within 2 days for five selected epochs.

Such rapid $A_\mathrm{V}$ changes along the line of sight are unlikely. The variation likely occurs between the source and the cavity, coinciding with maximum H$_2$ outflow activity (see the bottom panel of Fig.~\ref{NIRS3_lightcurve:fig} and top panel of Fig.~\ref{line_lightcurves:fig}). Increased H$_2$ activity may lift dust from the disc, raising extinction and affecting both gas and continuum emission. Admittedly, such an $A_\mathrm{V}$ variability is not seen towards the source, although large uncertainties ($\leq$5\,mag) may obscure smaller changes.

\begin{table}
\caption{$A_\mathrm{V}$ weighted-mean values (from different species) towards the redshifted outflow cavity after scattering correction. \label{Av:tab}}
\begin{center}
\begin{tabular}{cc}
\hline\\[-5pt]
Epoch  & $A_\mathrm{V}$ (mag)\\
\hline\\[-5pt]
Mar.2016	  & 14$\pm$5 \\
Dec.2016      & 13.9$\pm$0.4 \\
Jan.2017	  & 14.7$\pm$0.8 \\
Feb.2017      & 13.7$\pm$0.8 \\
Mar.2017	  & 14$\pm$5 \\
Oct.2017	  & 16$\pm$2 \\
Nov.2017	  & 17$\pm$2 \\
Dec.2017      & 18$\pm$3 \\
\hline\\[-5pt]
\hline
\end{tabular}
\end{center}
\end{table}


\subsubsection{Brackett decrement}
\label{Brdec:sec}

\begin{figure}
 \centering
   \includegraphics [width=9 cm]{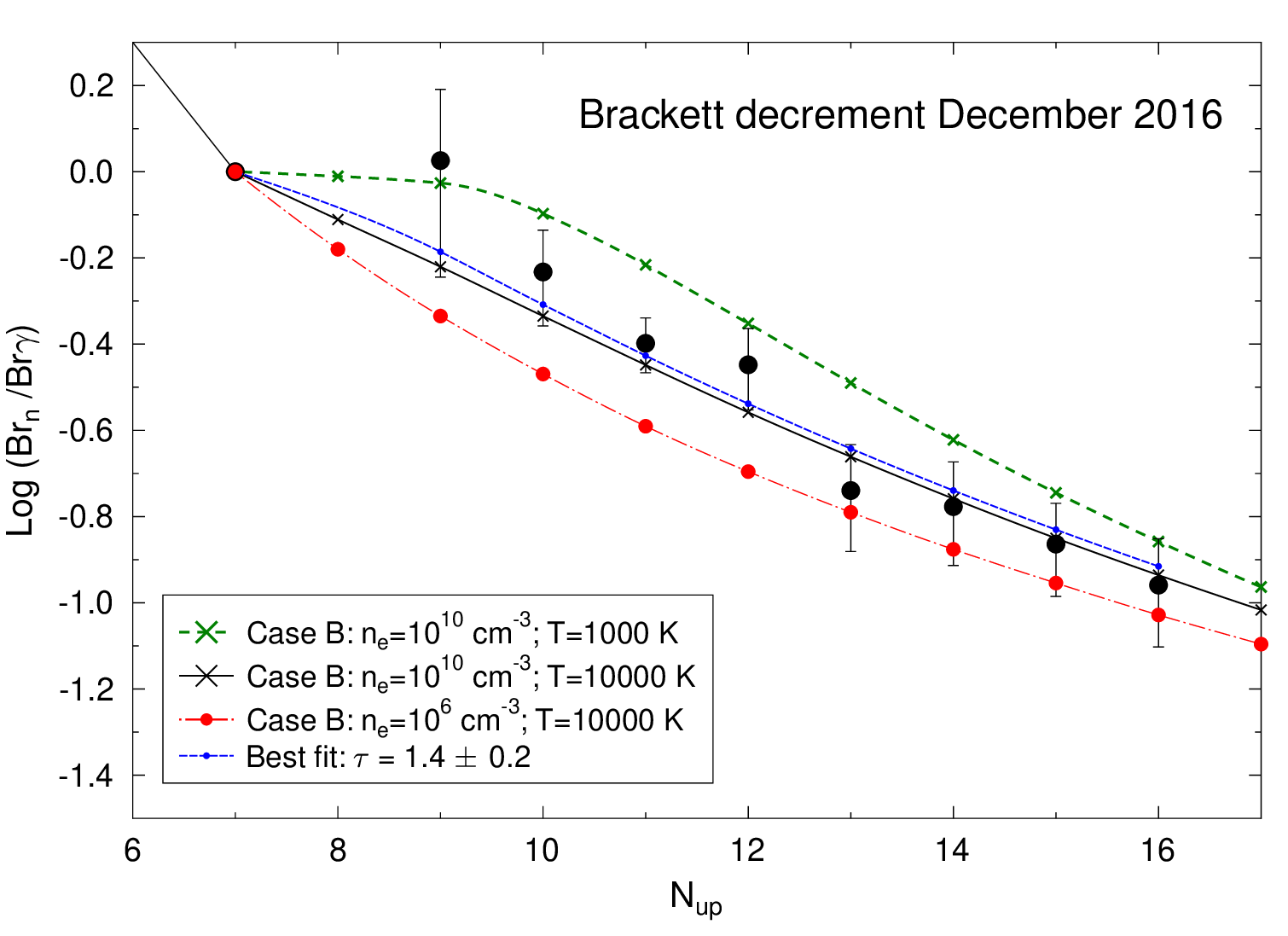}
   \caption{Brackett decrement for the December 2016 dataset. Data points are reported as black dots. Line fluxes have been corrected for extinction and scattering using \citet{draine2001} model. Case B values for different densities and temperatures are reported as green crosses ($n$=10$^{10}$\,cm$^{-3}$, $T$=1000\,K), black crosses ($n$=10$^{10}$\,cm$^{-3}$, $T$=10\,000\,K), and red dots ($n$=10$^{10}$\,cm$^{-3}$, $T$=6\,000\,K). The blue line shows the best fit for each set of data points. The inferred optical depth ($\tau$) along with the fit uncertainty is also reported.  
\label{Decrement:fig}}
\end{figure}

Detection of multiple Brackett lines in the $H$- and $K$-band enables the analysis of the physical conditions of the \ion{H}{i} emitting region in the outflow cavity during the burst. Following \citet{fedriani18}, 
we use an LTE model, assuming a homogeneous, single-temperature \ion{H}{i} emitting region. We expect high densities ($n\geq$10$^{6}$\,cm$^{-3}$) and high temperatures ($T\geq$10\,000\,K), typical of such an environment~\citep[see e.g.][]{fedriani18}. Indeed, only case B recombination fits our data for $n>$10$^9$\,cm$^{-3}$ and $T\sim$10\,000\,K (see Fig.~\ref{Decrement:fig}).

We therefore fit the Brackett decrement (i.e. the line ratios relative to Br$\gamma$) using Eq.~5 from \citet{fedriani18}, varying the density from 10$^9$ to 10$^{11}$\,cm$^{-3}$, assuming $T$=10\,000\,K, and deriving the optical depth ($\tau$) of the gas. Figure~\ref{Decrement:fig} shows the best fit for December 2016 (blue line, and provides $\tau$=1.4$\pm$0.2, and $n\sim$10$^{10}$\,cm$^{-3}$. Figure~\ref{DecrementAll:fig} provides the results for all available epochs. Except for December 2017 (last epoch), density, temperature, and optical depth are similar. The \ion{H}{i} emitting region is optically thick (1.0$\leq\tau\leq$1.7) with $T\sim$10\,000\,K and $n\sim$10$^{10}$\,cm$^{-3}$. The last epoch fit is unreliable due to underestimated Br\,10 and Br\,11 fluxes from poor telluric correction.

\subsubsection{[\ion{Fe}{ii}] and [\ion{Fe}{iii}] emission}
\label{FeII:sec}

In addition to $A_\mathrm{V}$, the [\ion{Fe}{ii}] emission lines from the outflow cavity reveal the main excitation conditions (electron density - $n_e$ and temperature - $T_e$) of the jet in outburst. Moreover, the detection of [\ion{Fe}{iii}] lines in the deep NIFS data (April 2016; Tab.~\ref{spec_red_lines:tab}) allows a rough estimate of the jet ionisation fraction ($\chi_e$).

These three parameters, along with their uncertainties are inferred using the non-local thermal equilibrium (NLTE) excitation model presented in \cite{giannini13}. The model assumes electronic collisional excitation/de-excitation and spontaneous radiative decay. It uses the atomic database of the XSTAR tool~\citep{bautista}, which provides energy levels, Einstein coefficients, and collision rates (for temperatures between 2000\,K and 20\,000\,K) for the first 159 and 34 fine-structure levels of Fe$^+$ and Fe$^{++}$, respectively.

Line fluxes were de-reddened (Table~\ref{Av:tab}) and line ratios were used to find the best fit to the model, $T_e$ and $n_e$ as free parameters. 
We used the [\ion{Fe}{ii}] line ratios to infer $n_e$, whereas $T_e$ was inferred from the [\ion{Fe}{iii}] line ratios, obtaining $n_e\sim$1.2$\times$10$^4$\,cm$^{-3}$ and $T_e\sim$20\,000\,K. We followed \cite{giannini13} to estimate the uncertainties, using a statistical $\chi^2$ minimisation and contour mapping approach across our grid of NTLE model solutions. Uncertainties of $\sim$20\% and $\sim$10\% were derived for $n_e$ and $T_e$, respectively.

\begin{figure}
 \centering
   \includegraphics [width=9 cm]{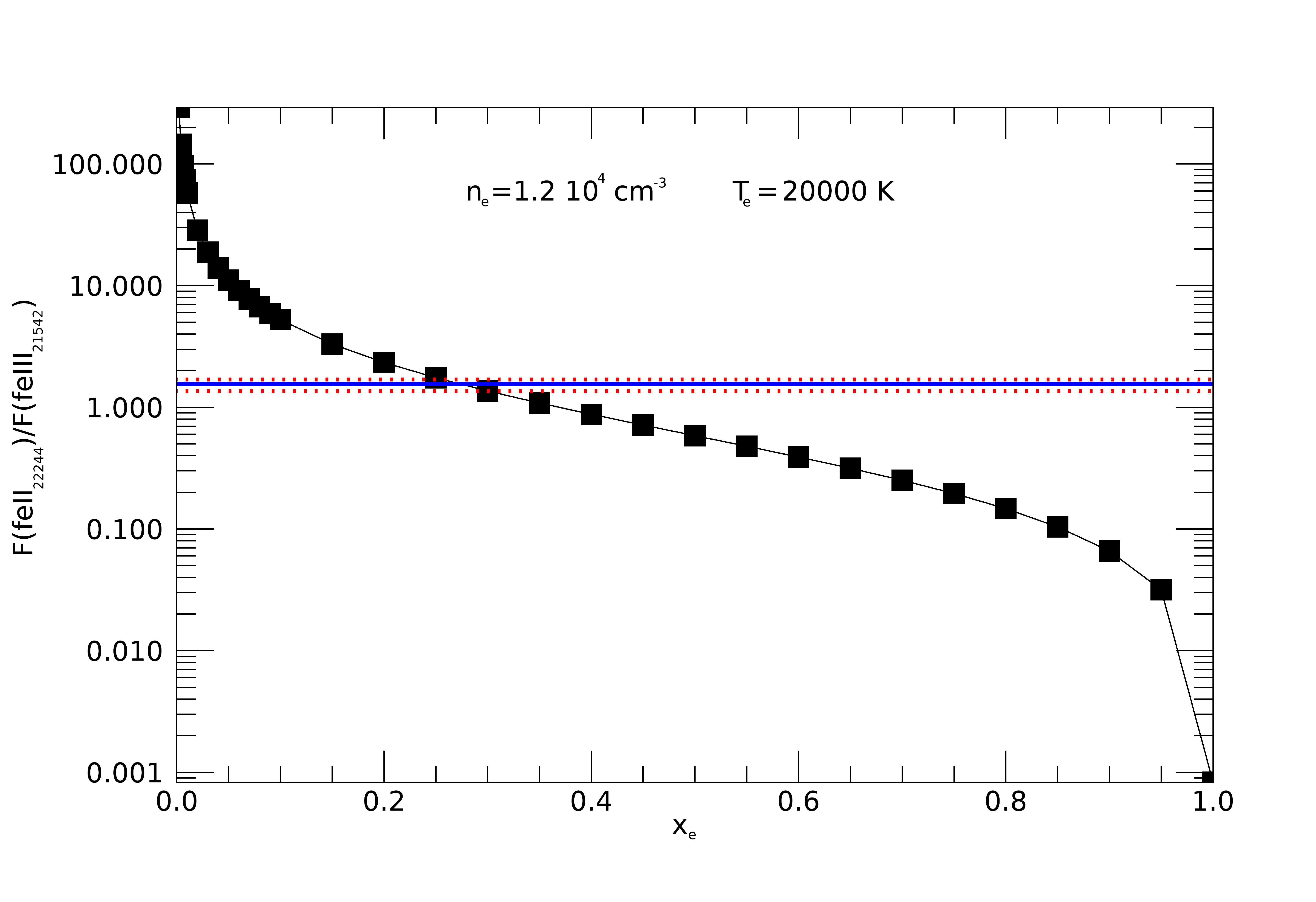}
   \caption{Ratio of the [\ion{Fe}{ii}] (at 2.224\,$\mu$m) over the [\ion{Fe}{iii}] (at 2.154\,$\mu$m) vs ionisation fraction for $n_e$=1.2$\times$10$^4$\,cm$^{-3}$ and $T_e$=20\,000\,K. 
\label{Xe:fig}}
\end{figure}

These values were then used as an input to derive $\chi_e$ from the model (see Fig.\,\ref{Xe:fig}), obtaining $\chi_e$=0.27$^{+0.03}_{-0.02}$ from the [\ion{Fe}{ii}] (at 2.224\,$\mu$m) over the [\ion{Fe}{iii}] (at 2.154\,$\mu$m) ratio reported in Fig.\,\ref{Xe:fig}, where the uncertainty is due to flux errors only. However, if we also consider the uncertainties on the $n_e$ and $T_e$ values, the range of ionisation values becomes much larger ($\chi_e$$\sim$0.15--0.35). Notably, this value is in line with the $\chi_e$ value estimate of $\sim$0.2 reported in \citet{cesa18,cesa23} for the radio jet during the burst, confirming that the ionised component constitutes but a minor fraction of the entire jet, which is predominantly neutral.

\subsubsection{H$_2$ ro-vibrational diagrams}
\label{H2RV_cavity:sec}

\begin{figure*}
 \centering
   \includegraphics [width= 0.33\textwidth]{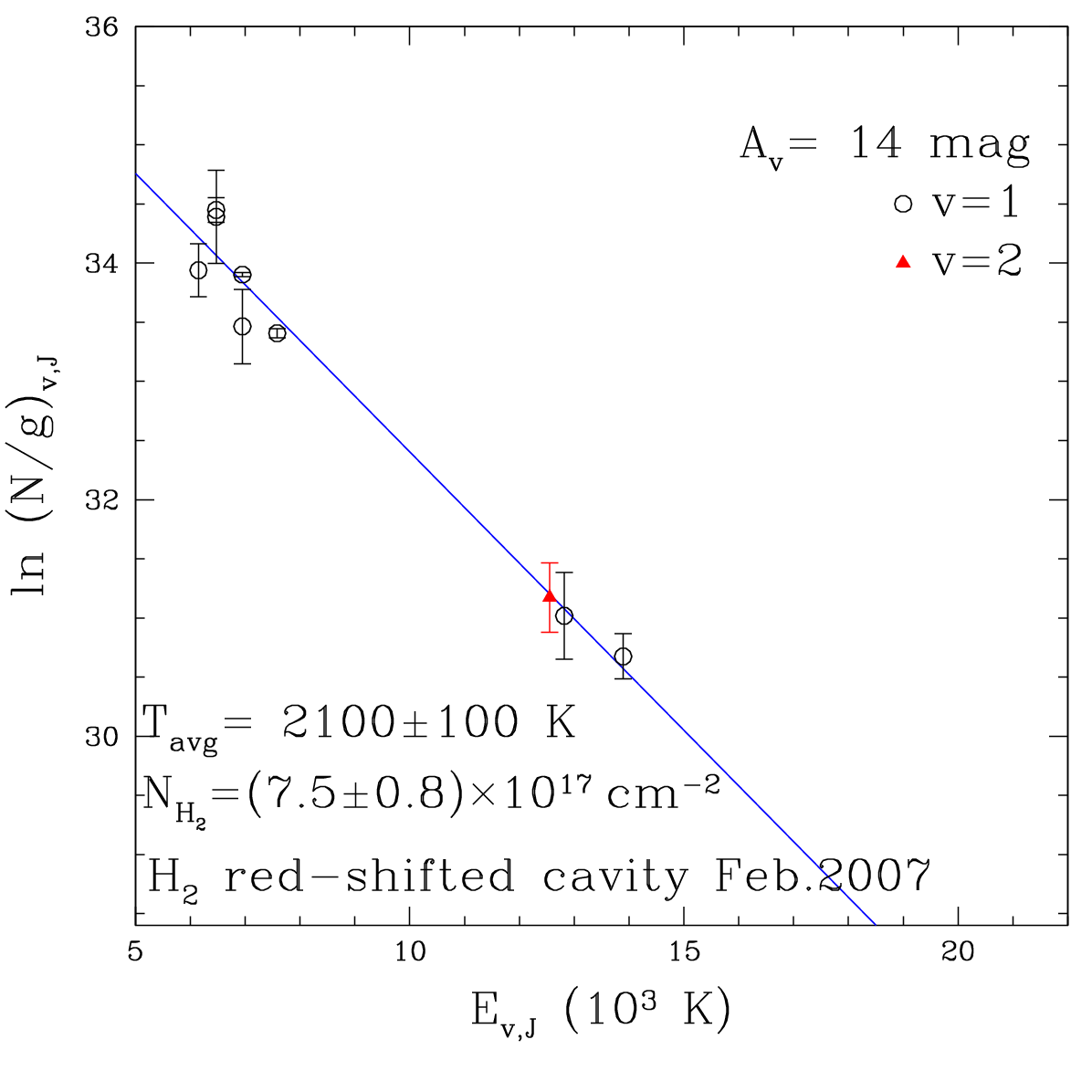}
   \includegraphics [width= 0.33\textwidth]{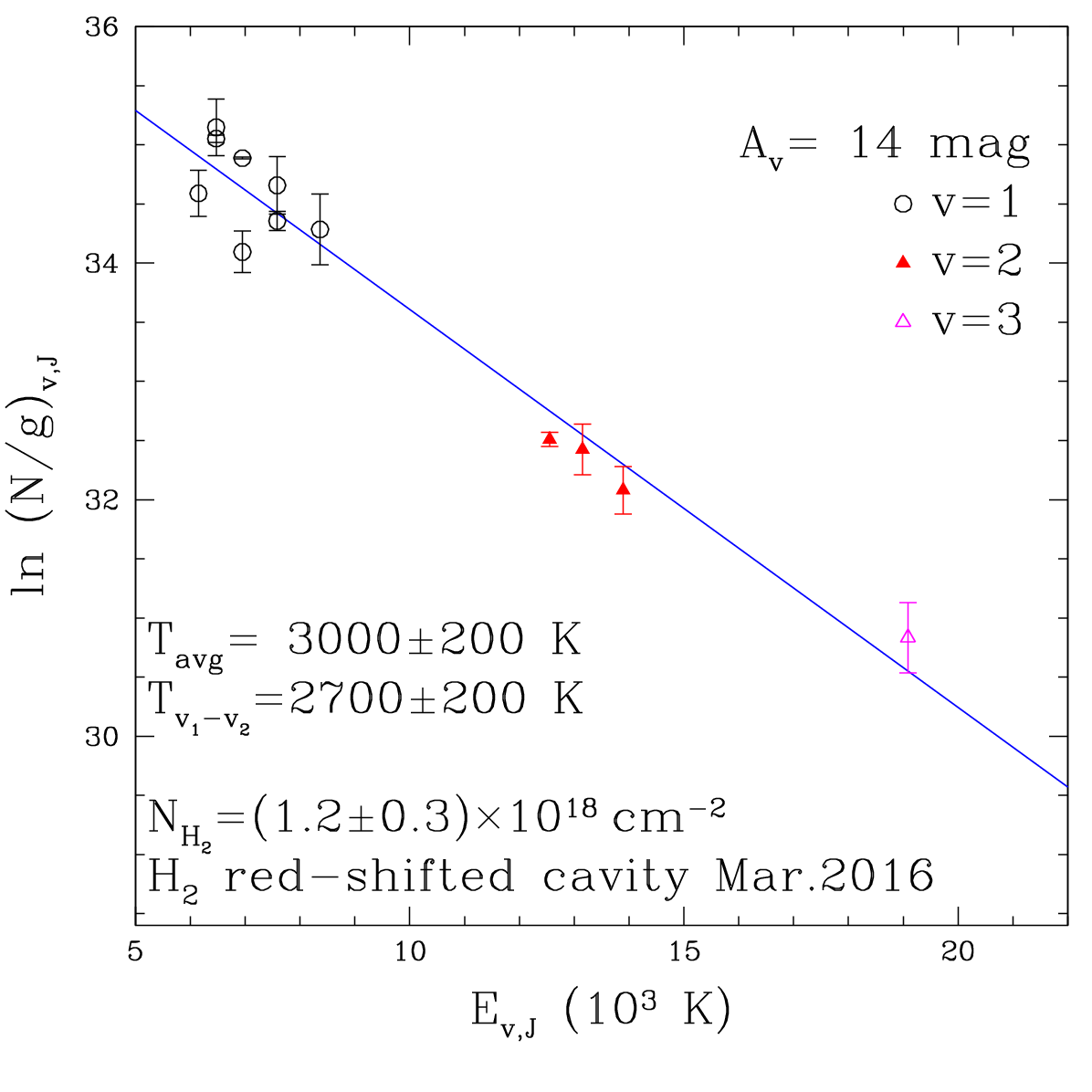}
   \includegraphics [width= 0.33\textwidth]{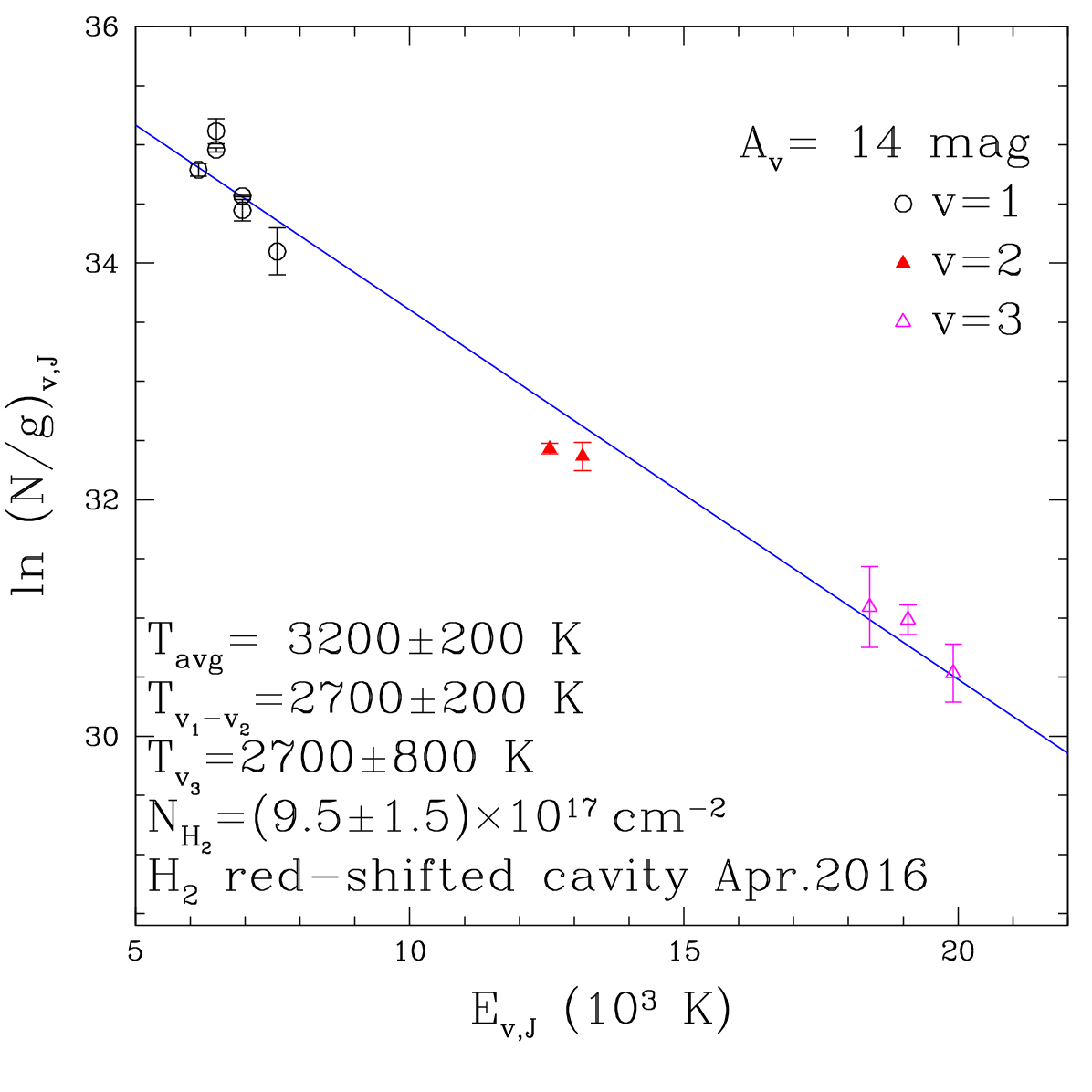}\\
   \includegraphics [width= 0.33\textwidth]{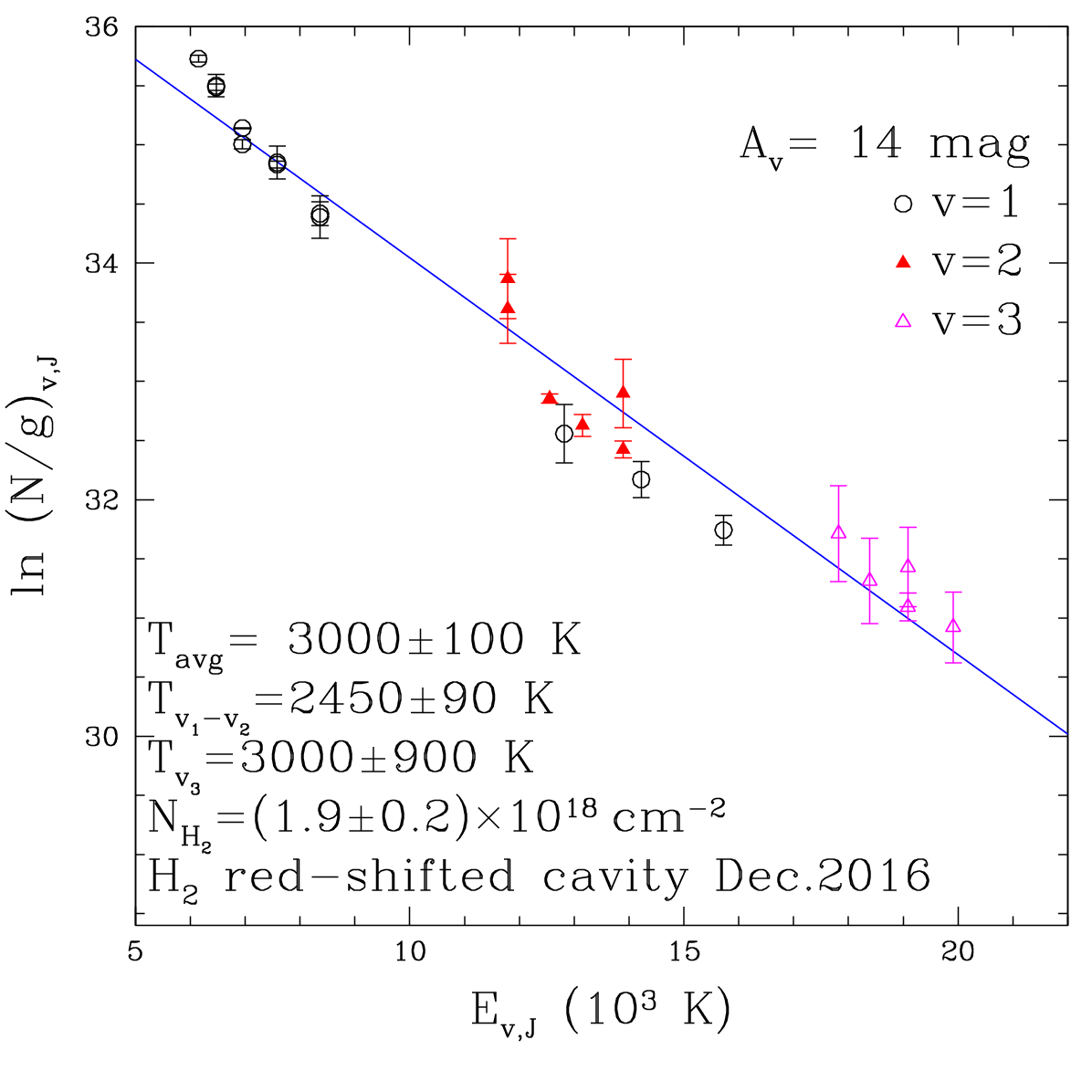}
   \includegraphics [width= 0.33\textwidth]{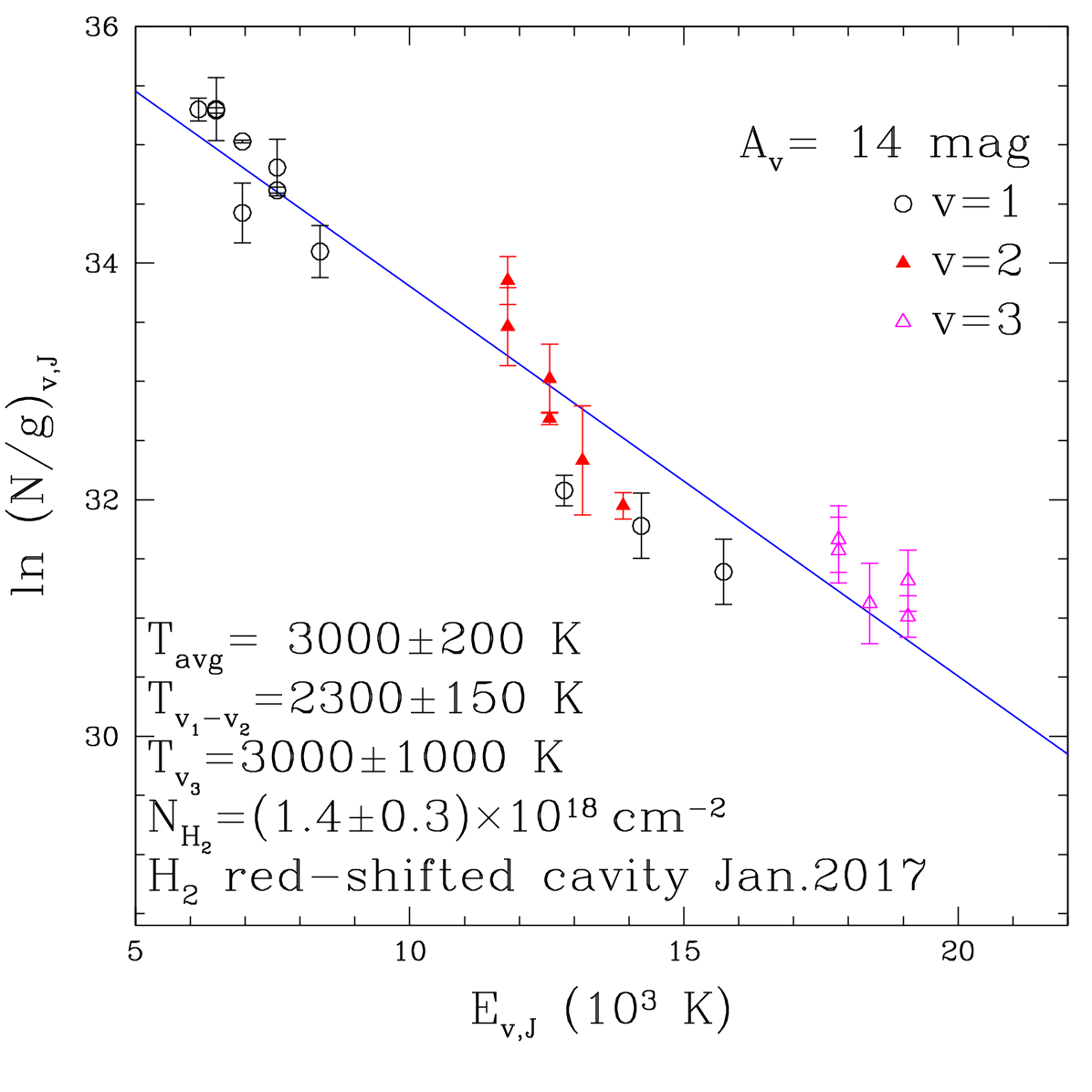}
   \includegraphics [width= 0.33\textwidth]{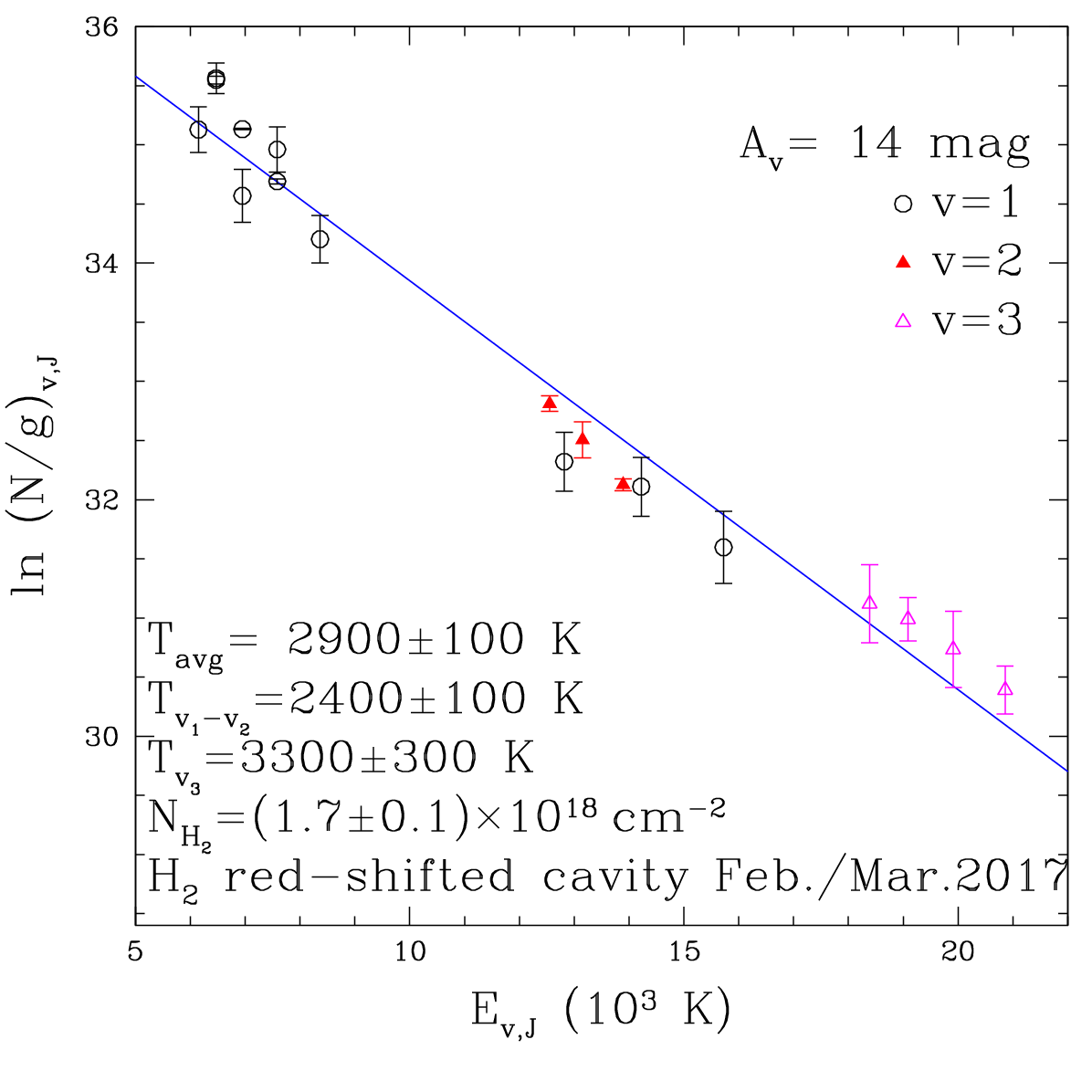}\\
   \includegraphics [width= 0.33\textwidth]{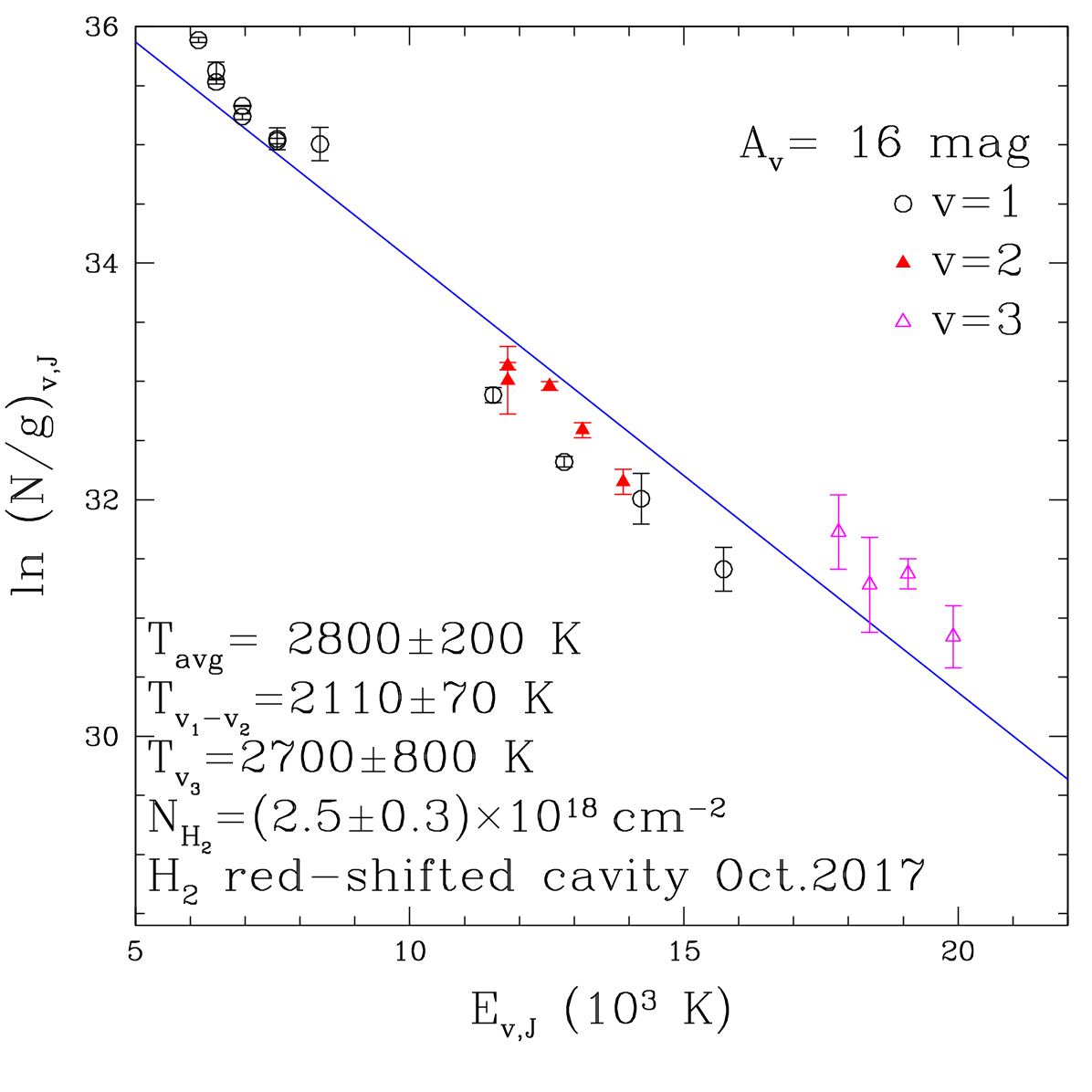}
   \includegraphics [width= 0.33\textwidth]{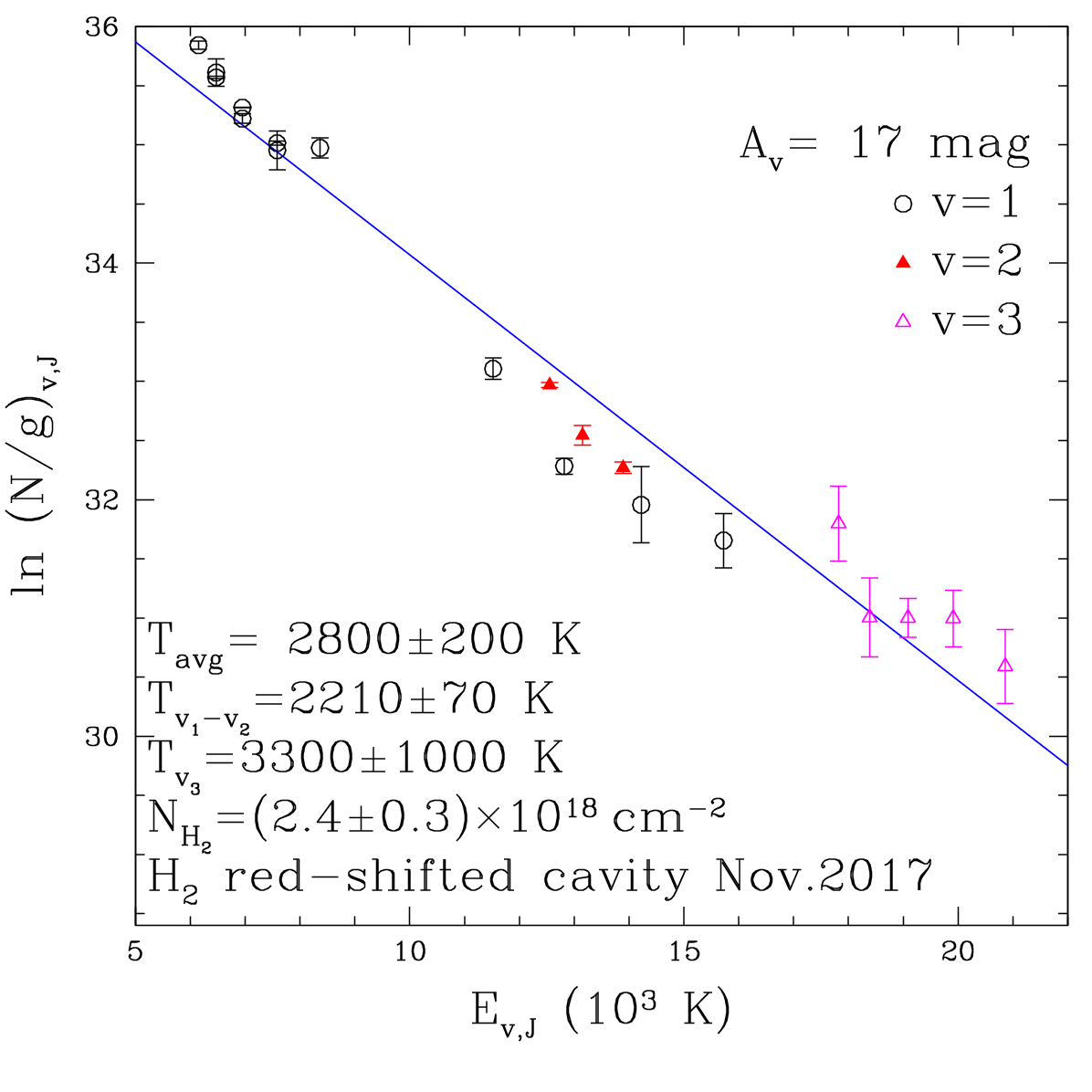}
   \includegraphics [width= 0.33\textwidth]{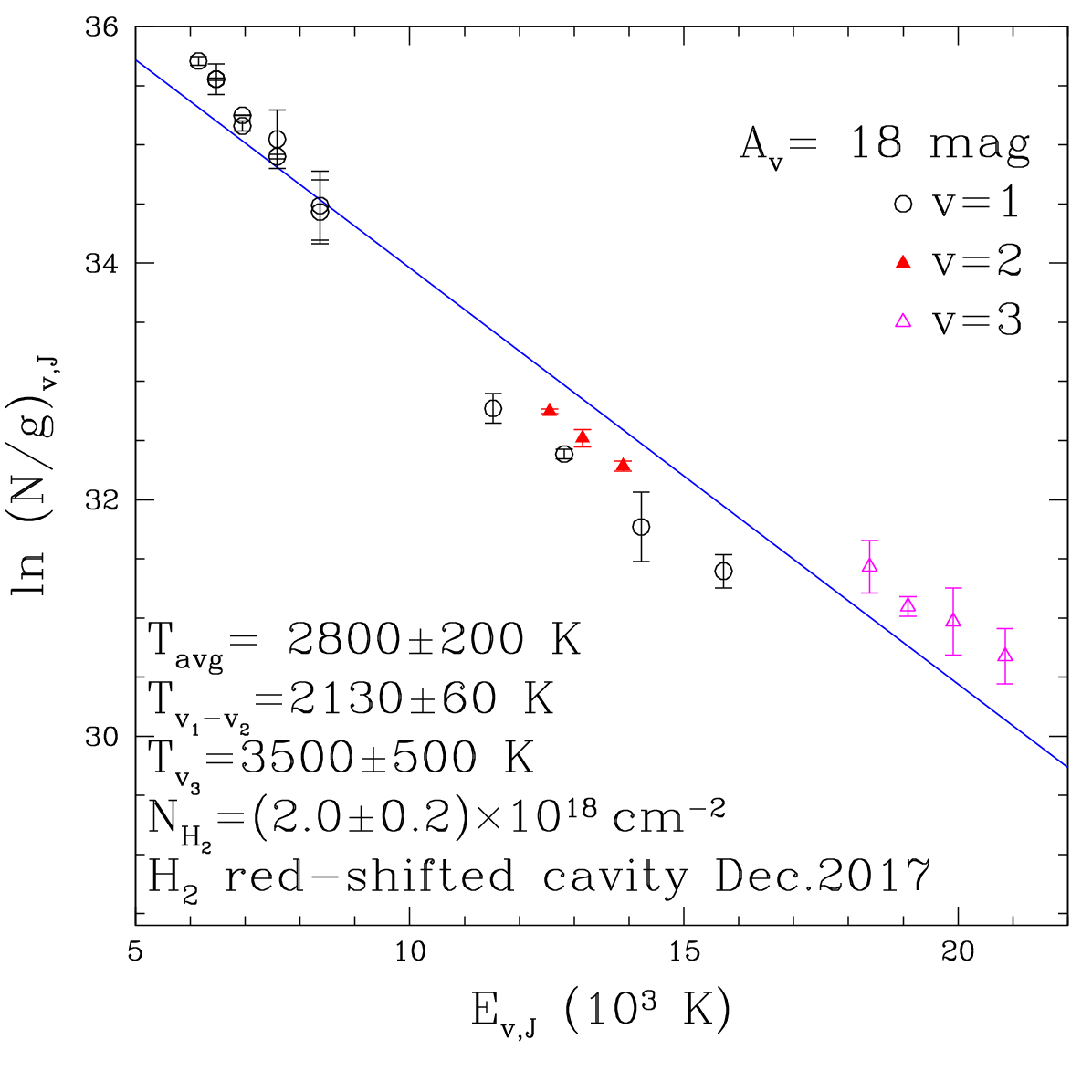}
   \caption{Multi-epoch H$_2$ ro-vibrational diagrams of the NIRS\,3 redshifted cavity (from February 2007 to December 2017). Different symbols indicate transitions from different vibrational levels. Derived visual extinction is labelled. The blue straight line represents the best fit through the whole dataset. The derived temperature and column density are also indicated. If different from the average temperature, temperatures from the $v$=1, 2 and $v$=3 levels are also reported.
   \label{RVdiagcavity:fig}}
\end{figure*}

As in Sect.~\ref{H2RV_NIRS3:sec}, we analysed H$_2$ scattered emission detected towards the outflow cavity.
Figure~\ref{RVdiagcavity:fig} shows the ro-vibrational diagrams for different epochs. Gas physical parameters (average column density  - $\overline{N}(H_2)$, temperature - $\overline{T}(H_2)$, and $A_V$) are also reported (Table~\ref{RV_cavity:tab}).
$\overline{T}(H_2)$ and $\overline{N}(H_2)$ were computed by fitting all vibrational lines with a single temperature. In some cases, the gas shows a temperature stratification and the plots also report the values of transitions from the $v$=1 and 2 levels, as well as $v$=3 level. Line fluxes were de-reddened and corrected for scattering in the outflow cavity (see Sect.\,\ref{scattering:sec}).

Both $\overline{T}(H_2)$ and $\overline{N}(H_2)$ increase from the pre-outburst to the burst phase, although they appear to exhibit different patterns during the burst. The average temperature increases from 2100$\pm$100\,K (pre-burst stage) to 3000--3200\,K, reaching its peak a few months after the burst maximum. $\overline{T}(H_2)$ remains roughly stable for one year or more as $\overline{T}(H_2)$ is still 2800$\pm$200\,K the last three epochs. 

Interestingly, the different vibrational levels are thermalised at a single temperature in pre-outburst and outburst stage until April 2017. The last six epochs show a persistent temperature decline from $v$=\,1 and 2 levels, whereas the temperature traced by the third vibrational-level remains stable at $\sim$3000\,K during the burst and declining phase.

The average column density increases by more than a factor of three from the pre-burst (7.5$\pm$0.8$\times$10$^{17}$\,cm$^{-2}$; Feb. 2007) to the burst phase, reaching its maximum density ($\overline{N}(H_2)$=2.5$\pm$0.3$\times$10$^{18}$\,cm$^{-2}$) in October 2017, namely more than 1.5\,yr after the accretion burst maximum.
Notably, there is possibly another maximum around or before December 2016. 

Remarkably, all the ro-vibrational diagrams clearly show that the H$_2$ lines are thermally excited, and there is no clear evidence of UV-pumping from the central source. 

\subsubsection{Variability of the CO band heads}
\label{CO_cavity:sec}

Analysis of the CO band heads in the redshifted outflow cavity reveals physical conditions and changes in the inner gaseous disc during the accretion burst.

\begin{figure}
 \centering
   \includegraphics [width=9 cm]{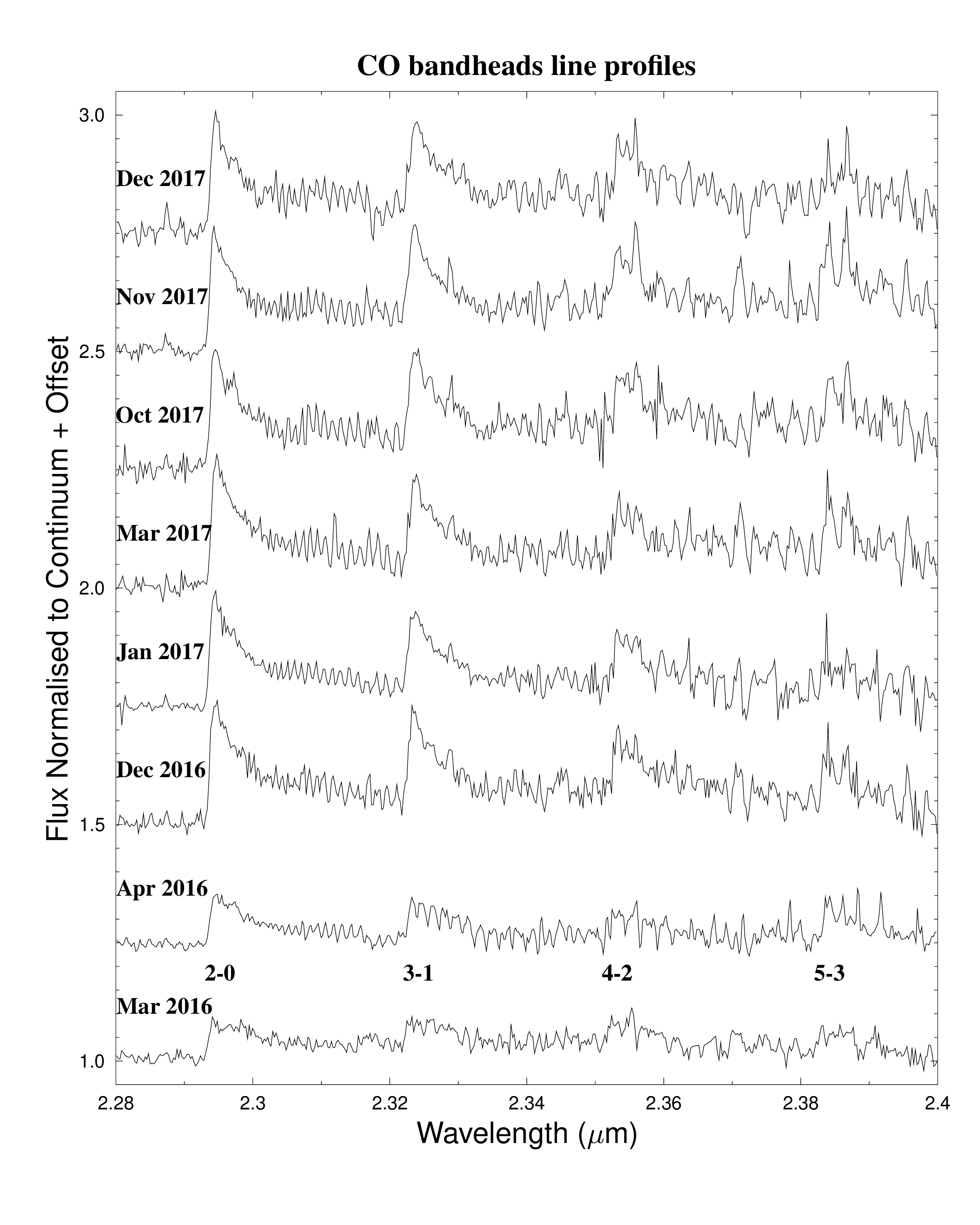}
   \caption{Multi-epoch (from March 2016 to December 2017) line profiles of the first four CO band heads (from $v$=2--0 to $v$=5--3) towards the redshifted cavity. Spectra are normalised to continua and vertically shifted by steps of 0.25.
\label{band heads:fig}}
\end{figure}

Figure\,\ref{band heads:fig} compares our multi-epoch spectra (continuum normalised and continuum subtracted) of CO band heads (from $v$=2--0 to 5--3). Spectra are vertically offset and chronologically sorted for clarity.
After accounting for noise and telluric residuals, we can arrange the spectra in two groups: the first two epochs (March and April 2016) and later epochs (from December 2016 to December 2017). Just after the burst maximum, CO band heads display very low line-to-continuum ratios (1.07$\pm$0.02), small equivalent widths ($\sim$0.5\,nm in the first band head at 2.29--2.3\,$\mu$m), and flat profiles. In later epochs, band heads show higher line-to-continuum ratios (1.22--1.26), larger $EWs$ (e.g. $\sim$1.1\,nm in the first band head), and more typical shapes. 

Notably, this behaviour matches predictions by \cite{ilee2018}. They modelled CO band-head emission (in LTE) from an MYSO similar to S255\,NIRS3 (i.e. $M_*$=20\,M$_\odot$, $L_\mathrm{bol}$=1.1$\times$10$^4$\,L$_\odot$, $M_{disc}$=10\,M$_\odot$) and varied mass accretion rates from 10$^{-8}$ to 10$^{-3}$\,M$_\odot$\,yr$^{-1}$.  
The NIR CO emission originates in the inner gaseous disc within the inner dusty rim. At very high mass accretion rates ($\sim$10$^{-3}$\,M$_\sun$\,yr$^{-1}$), the CO line-to-continuum ratio drops due to the large amount of flux emission from the inner dusty rim, which is much larger in size than the CO-emitting region~\citep[see Fig.~2F in][]{ilee2018}. Moreover, 
high temperatures and gas densities make the high-J transitions optically thick, flattening the band-head profiles. 
At lower accretion rates ($\sim$10$^{-5}$\,M$_\sun$\,yr$^{-1}$), these transitions become optically thin, 
band heads assume a more typical shape, the line-to-continuum ratio rises because the dust-emitting area shrinks, and
the $EW$ of the first band head increases (from $\sim$0.2 to 1.8\,nm; see their Fig.\,3).

We model the CO band-head properties using an LTE model~\citep[see][for details]{koutoulaki19,fedriani20,Koutulaki21} that assumes a flat, Keplerian disc with radial temperature and surface density profiles given by

\begin{equation}
T_\mathrm{CO}(r) = T_\mathrm{CO}(R_i) \left( \frac{r}{R_i} \right)^p ;\, N_\mathrm{CO}(r) = N_\mathrm{CO}(R_i) \left( \frac{r}{R_i} \right)^q ,
\label{CO:eq}
\end{equation}

\noindent where $T(R_i)$ and $N_\mathrm{CO}(R_i)$ are the temperature and column density at the inner radius, $R_i$ (see details in Appendix~\ref{CO_mod.sec}). 

\begin{figure}
 \centering
   \includegraphics [width=9 cm]{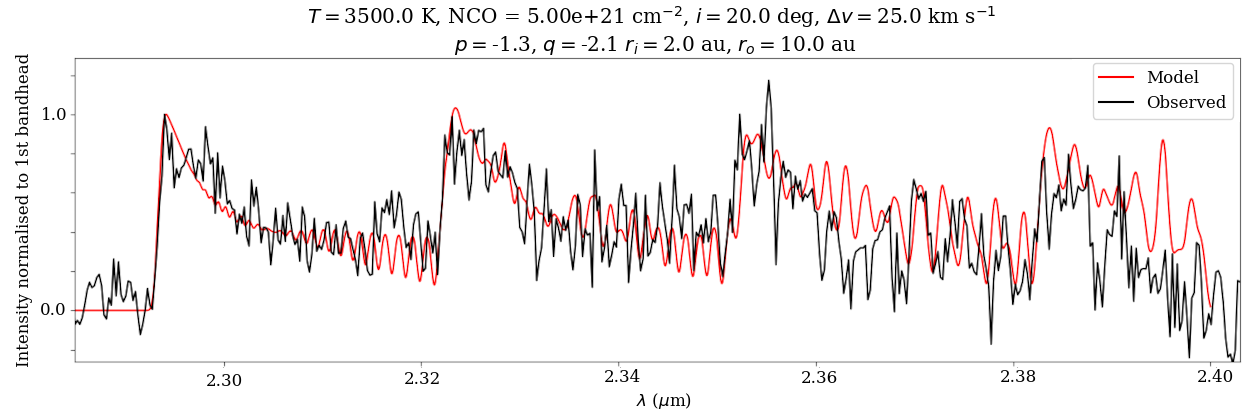}
   \\
   \includegraphics [width=9 cm]{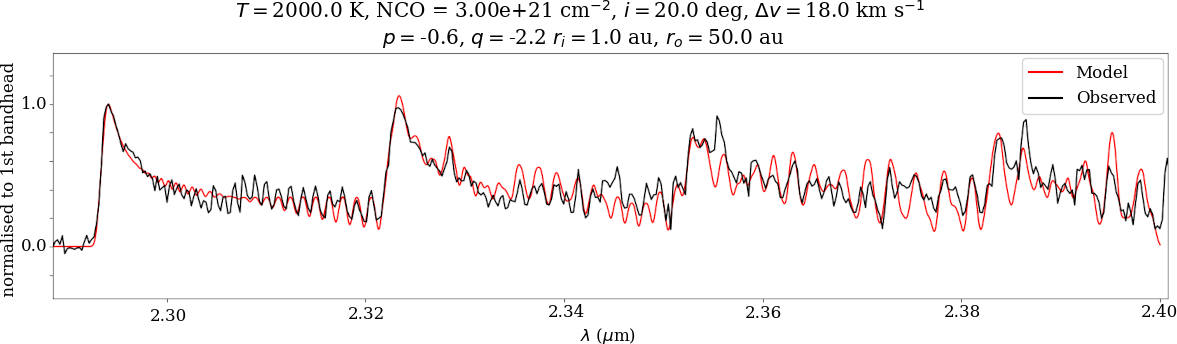}
   \caption{CO models for March 2016 ({\it top}) and December 2017 ({\it bottom}) panels.
\label{band heads_fit:fig}}
\end{figure}

As the two groups of spectra are similar, our modeling yields consistent results for both datasets within uncertainties. 
Figure~\ref{band heads_fit:fig} shows the model results for March 2016 and December 2017 (top and bottom panel, respectively).
In both epochs, the steep blueshifted shoulders of the first two band heads indicates an 
almost face-on disc ($i=20\degr\pm5\degr$). As the emission is seen in scattered light on the cavity walls (roughly perpendicular to the disc), this value agrees with the disc inclination measured with SMA~\citep[$i\sim$65$\degr$;][]{zinchenko15} and VLTI-MIDI~\citep[71$\fdg$5--82$\degr$;][]{boley}. The temperature and column density drop from 3500$\pm$500\,K to 2000$\pm$300\,K and from (5$\pm$1)$\times$10$^{21}$\,cm$^{-2}$ to (3$\pm$0.4)$\times$10$^{21}$\,cm$^{-2}$, respectively. The inner radius of the CO moves closer to the star, from $\sim$2\,au to 1\,au, whereas the outer radius expands from $\sim$10\,au to $\sim$50\,au.
Near the maximum, our model cannot fully reproduce the flattened band-head emission, which is optically thick.

\section{Discussion}
\label{discussion:sec}

\subsection{Probing the NIRS~3 circumstellar environment at different viewing angles}
\label{angles:sec}

Different spectral features trace different circumstellar regions and processes during the NIRS\,3 outburst. Notably, even the same line tracers can mark very distinct regions, depending on the viewing angle: almost face-on ($i\sim$20$\degr$; scattered light on cavity walls) or nearly edge-on ($i\sim$70$\degr$; on-source through the envelope/disc).
For example, CO band heads are in emission in scattered light, tracing hot (2000--4000\,K) and dense ($N_\mathrm{CO}\sim$10$^{21}$\,cm$^{-2}$) gas from the inner gaseous disc, whereas CO absorption lines on-source trace the cold (140--270\,K), less dense ($N_\mathrm{CO}\sim$10$^{19}$\,cm$^{-2}$) outer disc and envelope.

H$_2$ also traces slightly different physical regions due to the varying path lengths. It probes the shocked wind and outflow in both spectra, sampling different flow layers at different angles: along (in scattered light) and perpendicular to (on source spectrum) the flow axis. Column densities are higher on source ($N_\mathrm{H_2}\sim$10$^{19}$\,cm$^{-2}$) than in scattered light ($N_\mathrm{H_2}\sim$10$^{18}$\,cm$^{-2}$). 
Another indication that these species trace distinct circumstellar volumes and regions comes from the discrepancy in the abundances derived from the CO and H$_2$ species in both spectra.
The expected 10$^{-4}$ CO/H$_2$ abundance was not recovered from the two apertures (i.e. from six to four orders of magnitude larger in the scattered and on-source spectrum, respectively).

\subsection{\ion{H}{i} evolution seen at different viewing angles}

The Br$\gamma$ line has often been linked to accretion activity~\citep[see e.g.][]{muzerolle,medegutia11,hartmann} and/or inner regions of MYSOs~\citep{caratti15b}.

Our data show distinct temporal evolution of Br$\gamma$ emission on source and in the cavity spectrum (middle panel of Fig.\,\ref{NIRS3_lightcurve:fig} and bottom panel of Fig.\,\ref{line_lightcurves:fig}, respectively). 

\begin{figure}
 \centering
   \includegraphics [width=9 cm]{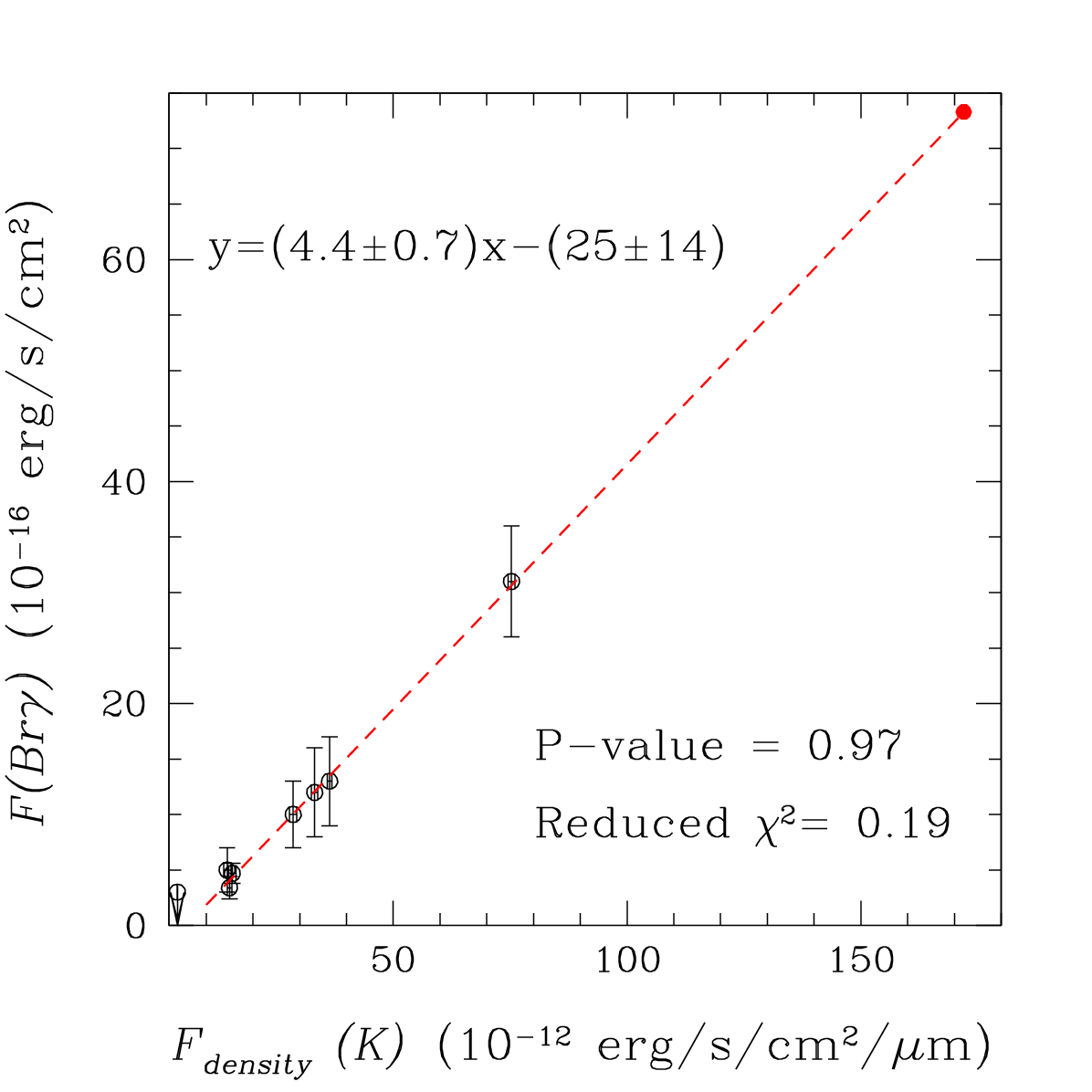}
   \caption{Observed Br$\gamma$ fluxes towards S255IR\,NIRS\,3 {\it vs} NIRS\,3 flux density in the $K$ band. The dashed red line shows the linear fit to the data. Line fluxes and continuum density fluxes have not been de-reddened. The red dot shows the possible Br$\gamma$ line flux at the burst maximum assuming that the relationship holds.
\label{cont_BrG_source:fig}}
\end{figure}

On source, the Br$\gamma$ line evolution closely follows the NIRS 3 outburst and $K$-band continuum emission. Figure\,\ref{cont_BrG_source:fig} shows the linear fit (dashed red line) between line flux (black dots; Tab.\,\ref{spec_NIRS3:tab}) vs its $K$-band flux-density continuum (Tab.\,\ref{NIRS3_phot:tab}) for the different epochs, including the pre-burst upper limit and inferred $Br\gamma$ line flux during the maximum~\citep[red circle; photometry from][]{uchiyama}. Fluxes are not de-reddened as Br$\gamma$ line and continuum suffer the same extinction.

\begin{figure}
 \centering
   \includegraphics [width=9 cm]{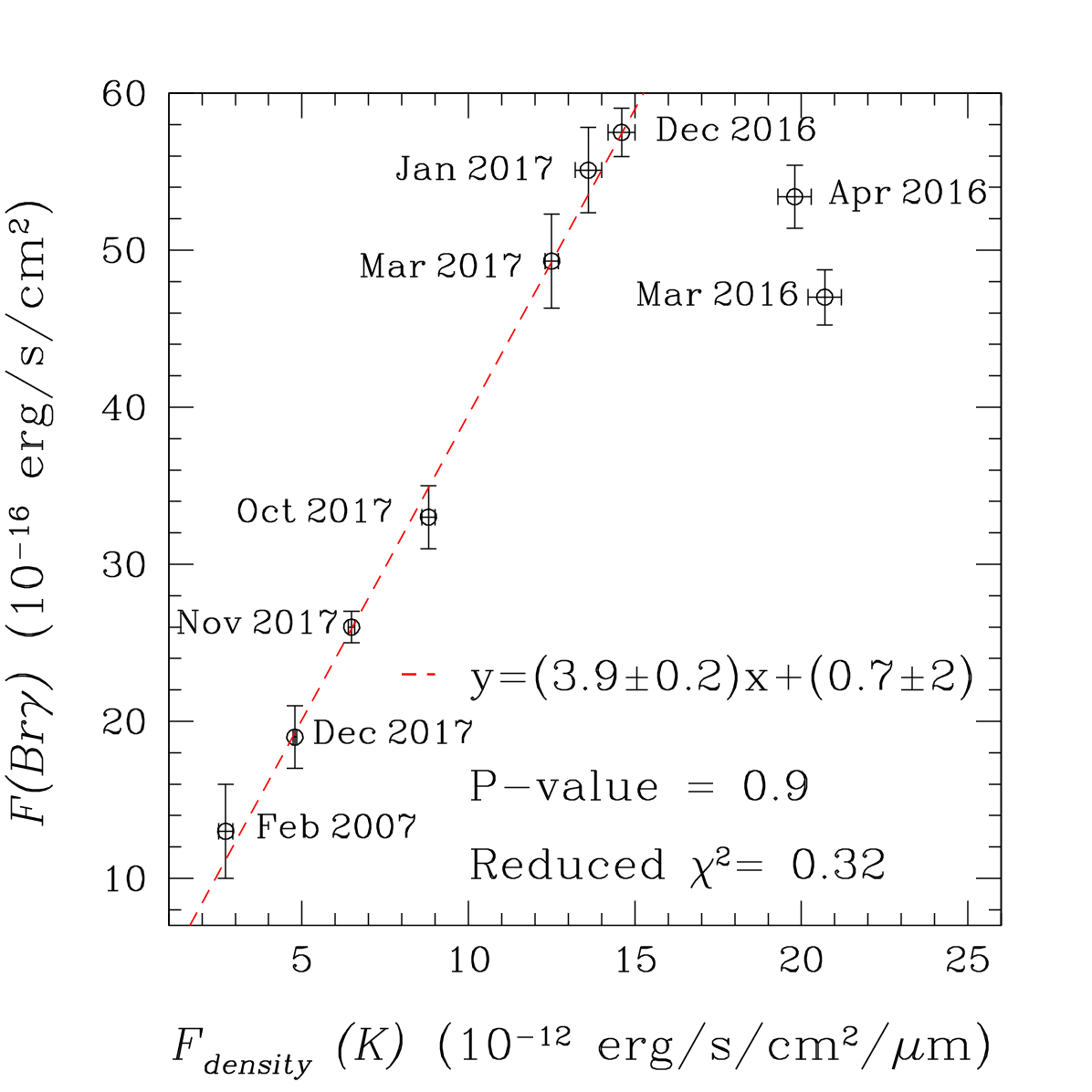}
   \caption{Observed Br$\gamma$ fluxes towards the redshifted outflow cavity of S255IR\,NIRS\,3  {\it vs} the continuum flux density in the $K$ band. The dashed red line shows the linear fit to the first seven data points. The remaining two epochs (March and April 2016) were not fitted). Line fluxes and continuum density fluxes have not been de-reddened.
\label{cont_BrG_cavity:fig}}
\end{figure}

In the cavity, the $K$-band continuum and the Br$\gamma$ line light curves evolve differently. The $K$-band trend is similar to that on source, but with different slopes, suggesting that the NIR light is differently reprocessed depending on the light path. The Br$\gamma$ peak occurs $\sim$150--200 days after the burst maximum (see Fig.~\ref{line_lightcurves:fig}). Figure\,\ref{cont_BrG_cavity:fig} shows the same plot as in Fig.\,\ref{cont_BrG_source:fig} but towards the redshifted outflow cavity (data from Table\,\ref{spec_red_lines:tab} and \ref{cavity_phot:tab}). 
A relationship is observed for all epochs but March and April 2016, namely the epochs closest to the burst maximum, outlining the discrepancy between the accretion burst and the \ion{H}{i} line flux evolution. In the first two epochs, the Br$\gamma$ fluxes are much lower than expected and are comparable to or lower than those of December 2016 and early 2017. 
From December 2016 on, the slopes of the two relationships (Fig.\,\ref{cont_BrG_source:fig} and \ref{cont_BrG_cavity:fig}) are the same within the errorbars, but the y-intercepts differ due to variations in solid angle and extinction. 

The discrepancy between the Br$\gamma$ line on-source and in the cavity suggests that these two datasets do not trace the same physical region or process, at least around the burst maximum, and this is likely due to viewing angles.
The Br$\gamma$ emission in scattered light seems to follow the evolution of other disc/wind tracers, such as \ion{Na}{i} and CO band heads or H$_2$ lines (see Fig.~\ref{line_lightcurves:fig}), although their evolution is otherwise delayed with respect to \ion{H}{i}. This indicates that \ion{H}{i} in the cavity is not tracing just accretion, but more likely emission from the inner gaseous disc or the base of a wind or jet. This also suggests that, depending on the tracer, we are probing slightly different regions of the inner disc, wind or jet.

The delay for the Br$\gamma$ emission can be possibly ascribed to optical depth effects. At the burst maximum, the inner gaseous disc became 'puffed-up' and optically thick. It possibly quenches line emission when seen towards the cavity. The lines only reach their maximum intensity as the mass accretion rate subsides and the gas becomes optically thinner. This hypothesis is also supported by the optical depth evolution of the CO band heads. 

Another possible explanation for the early line quenching could be self-absorption from a strong \ion{H}{i} wind, although no P-Cygni profile is observed in Br$\gamma$. 
However, the hypothesis that \ion{H}{i} in the cavity partly originates from a strong wind or base of the jet is supported by the
broad FWZI observed in Pa$\beta$ ($\sim$1200\,km\,s$^{-1}$) and Br$\gamma$ ($\sim$700\,km\,s$^{-1}$; see Fig.\,\ref{FWZI:fig} and Sect.\,\ref{spec_cavity:sec}). Notably, these values are typical of high-velocity outflows observed, for example in a massive 20\,M$_\odot$ protostar\,\citep[see e.g.][]{caratti15b,fedriani18}. Moreover, the increase and decrease in velocities of the FWZI and the FWHM (see Fig.\,\ref{FWZI:fig}) roughly follows the increase and decrease in intensity of the \ion{H}{i} and H$_2$ lines, which, again, supports the idea that the Br$\gamma$ line in the cavity is also tracing a wind and not just accretion.

\subsection{$L_\mathrm{acc}$ and $\dot{M}_\mathrm{acc}$ evolution during the burst}
\label{Lacc_Macc:sec}

In our discovery paper, we derived the burst accretion luminosity ($\Delta L_\mathrm{acc}$) of 1.3$\pm^{0.4}_{0.3}\times$10$^5$\,L$_\odot$ by comparing burst and pre-burst bolometric luminosity~\citep[see][]{caratti17}. Using the stellar parameters from Sect.~1 ($R_*$=10\,R$_\odot$, $M_*$=20\,M$_\odot$), we inferred an increase in the mass accretion rate ($\dot{M}_\mathrm{acc}$) of 5$\pm$2$\times$10$^{-3}$\,M$_\odot$\,yr$^{-1}$ ($L_\mathrm{acc}=GM_*\dot{M}_\mathrm{acc}/R_*$). However, this $\dot{M}_\mathrm{acc}$ value could be up to a factor of ten higher if the stellar radius was bloated, as predicted by evolutionary models of massive protostars with $\dot{M}_\mathrm{acc}$ above 10$^{-4}$\,M$_\odot$\,yr$^{-1}$~\citep[see e.g.][]{hosokawa09,hosokawa10,meyer19}.

\begin{figure}
 \centering
   \includegraphics [width=9 cm]{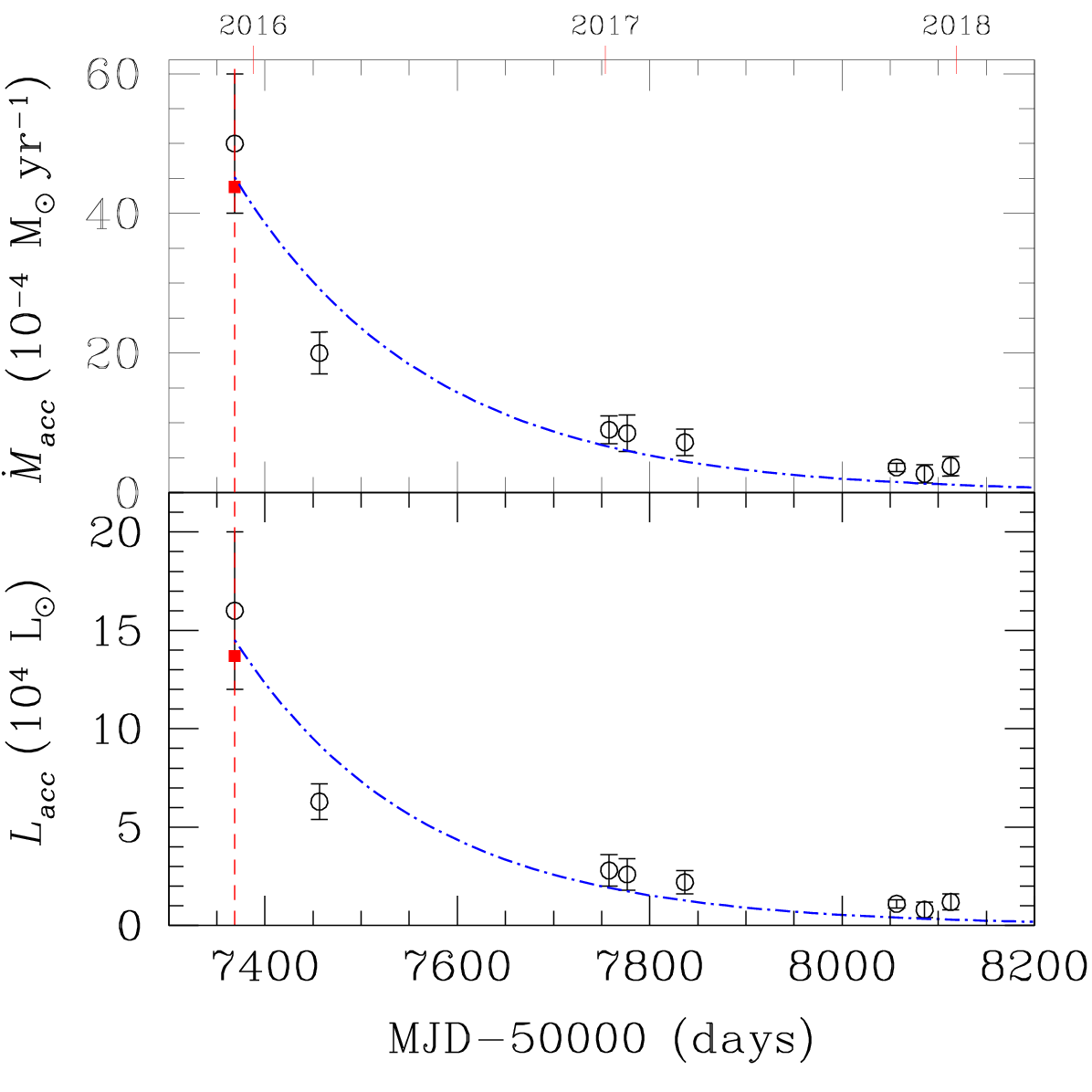}
   \caption{{\it Bottom:} Evolution of the accretion luminosity as a function of time. $L_\mathrm{acc}$ at maximum was inferred from the $\Delta L_\mathrm{bol}$ (outburst vs pre-outburst) in \citet{caratti17}. The remaining values are inferred from the on-source de-reddened Br$\gamma$ fluxes. The red dot is the accretion luminosity at the maximum as inferred from relationship of Fig.~\ref{cont_BrG_source:fig}. The dashed red line indicates the presumed epoch of the burst maximum. The blue dashed lines represents the single exponential fit.
   {\it Top:} Evolution of the mass accretion rates during the burst as inferred from the $L_\mathrm{acc}$ values in the bottom panel. 
\label{Lacc_Macc:fig}}
\end{figure}

Assuming that the Br$\gamma$ flux variability on-source is tracing accretion, we uses the empirical relationship from \cite{medegutia11} to infer the accretion luminosity ($L_\mathrm{acc}$) de-reddened Br$\gamma$ luminosities~\citep[see also][]{pomohaci17} via

\begin{equation}
\label{Lacc:eq}
Log(L_\mathrm{acc}/L_\odot)= (3.55\pm0.80)+(0.91\pm0.27)\times Log(L_{Br\gamma}/L_\odot)
.\end{equation}
The $L_\mathrm{acc}$ and $\dot{M}_\mathrm{acc}$ values and uncertainties are reported in Table~\ref{NIRS3_Lacc:tab}.
Figure~\ref{Lacc_Macc:fig} (bottom panel) shows the $L_\mathrm{acc}$ evolution from Eq.~\ref{Lacc:eq} using de-reddened Br$\gamma$ values of Table~\ref{spec_NIRS3:tab} (adopting $A_\mathrm{V}$=45\,mag). The accretion luminosity at maximum (dashed red line position) was derived from the $\Delta L_\mathrm{bol}$\,\citep[][]{caratti17}. The red square shows the $L_\mathrm{acc}$ value derived from the de-reddened Br$\gamma$ line flux of the F(Br$\gamma$) versus F($K$) relationship derived in Fig.~\ref{cont_BrG_source:fig}. Notably, the two values agree very well.

The top panel of Figure~\ref{Lacc_Macc:fig} shows the $\dot{M}_\mathrm{acc}$ inferred from the $L_\mathrm{acc}$ values. Both plots can be approximately fitted by an exponential curve $\propto e^{-(t-t_{peak})/\tau}$, where $t_{peak}$ is at MJD=7368.59 (green dashed line). Value of $\tau_{\dot{M}}$ is $\sim$202 days and that of $\tau_{\dot{L}}$ is 192 days.
The exponential decay suggests that the duration of the accretion burst is relatively short, from two to three years and, most importantly, implies that the burst was triggered by a compact clump falling onto the source.

By integrating the curve over time, we derive a clump mass of about 2.3\,M$_\mathrm{Jup}$ and the total energy released is (1.02$\pm$0.25)$\times$10$^{46}$\,erg.

Our results suggest that such a small low-mass clump can hardly be produced by gravitational instabilities (GIs), as they should be typically more massive fragments~\citep[tens to hundreds of Jupiter masses; see e.g.][]{meyer19} and these type of bursts last from several years to decades; nor thermal instabilities can reproduce the short burst duration~\citep{elbakyan24,elbakyan25}. Instead, the burst’s magnitude and duration are better matched by the destruction of a migrating massive Jupiter~\citep[][]{elbakyan21,elbakyan2023}. 

\subsection{The evolution of the circumstellar environment during the burst}

\begin{figure*}[!h]
 \centering
   \includegraphics [width=18 cm]{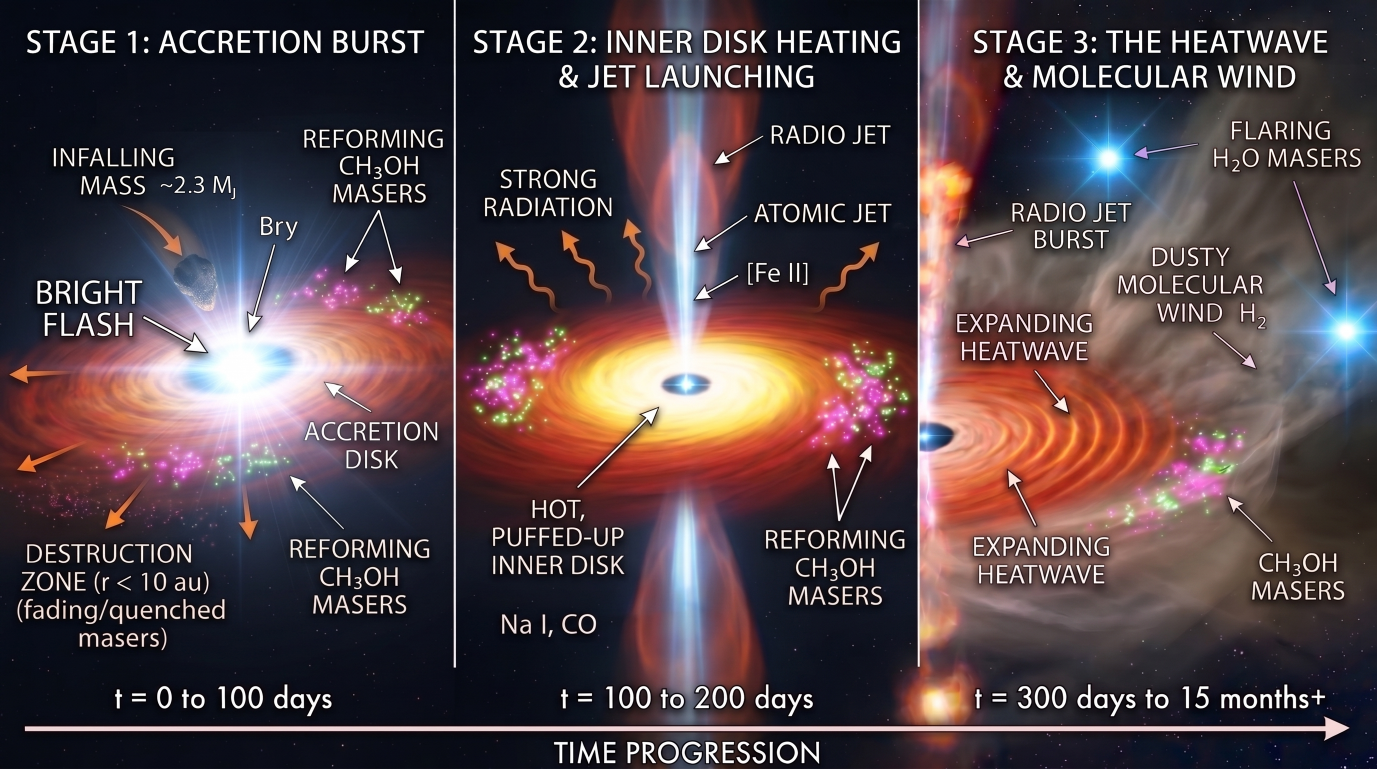}
   \caption{Cartoon (not-to-scale) illustrating the three stages of the proposed scenario.
\label{cartoon:fig}}
\end{figure*}

Multi-epoch monitoring of S255 NIRS\,3 reveals asynchronous and varying feedback as tracers respond to the strong radiation flash from the accretion burst at different rates, depending on their physical location, light-travel path, and excitation mechanism.
This evolution can be summarised in three stages (see cartoon in Fig.~\ref{cartoon:fig}): accretion burst, heating of the inner disc and jet launching, and mechanical expansion through the outer disc (i.e. the thermal "heatwave"). However, many details remain unclear due to the sparse sampling of our observations and observational uncertainties involved.

\subsubsection{ STAGE 1: Accretion Burst}

The NIR accretion burst started around mid-June 2015 and $\sim$2.3 Jupiter masses were dropped onto the source. The central engine peaked in December 2015, with a sharp rise in bolometric luminosity ($\sim$1.3$\times$10$^5$\,L$_\odot$) and mass accretion rate ($\sim$5$\times$10$^{-3}$\,M$_\sun$\,yr$^{-1}$). 
The on-source $K$-band continuum, Br$\gamma$ and \ion{He}{i} emissions provide immediate response to the accretion burst. The relationship between the on-source Br$\gamma$ flux and the $K$-band continuum confirms that these tracers, even when reprocessed through the disc/envelope, trace the outburst.

The class\,II CH$_3$OH maser flare~\citep[][]{moscadelli17,szymczak} can also be included among the accretion tracers, being excited by thermal radiation of disc heated dust at $\sim$100--150\,K~\citep{sobolev}. disc heating at 200-300\,K is also measured from low-J CO band heads in absorption.
The increased radiation triggered the CH$_3$OH maser flares~\citep[][]{moscadelli17,szymczak}. The closest methanol clusters (10--100\,au) were possibly quenched by the strong thermal radiation~\citep[see e.g.][]{moscadelli17,burns20}, while more were excited at larger distances~\citep[100--1000\,au;][]{moscadelli17}.

\subsubsection{STAGE 2: Disc Heating and jet launching}

The fast heating of the inner gaseous disc is testified by several tracers.
\ion{Na}{i}, and CO band heads observed in scattered light peak 100--300 days after the burst maximum. The delay is due to the disc becoming very hot and optically thick around the maximum as seen in "flat" CO band heads (March and April 2016), Brackett decrement ($\tau$=1.4) a year later, and "quenching" of the flux of the $Br\gamma$ line. The CO band heads in the inner gaseous disc reach T$\sim$3500\,K in March 2016 and the emitting region extends from $\sim$2 to 10\,au. The initial heating (T$\sim$250\,K) at larger distances ($\geq$10\,au) is testified by the low-J CO $v=2-0$ in absorption from the on-source March 2016 spectrum.
The disc wind response is quickly activated, possibly even during STAGE 1, namely at the burst maximum.
The presence of a strong wind is suggested by the \ion{H}{i} behaviour towards the cavity.
The Br$\gamma$ and Pa$\beta$ broad profiles (FWZI$\sim$700--1200\,km\,s$^{-1}$) and multiple components strongly suggest that \ion{H}{i} , seen in scattered light, traces both accretion and the base of a strong wind. H$_2$ emission line fluxes increase relative to quiescence, signaling wind from the inner disc. The wind quickly recollimates into an atomic jet as indicated by new [\ion{Fe}{ii}] lines detected in the $K$-band cavity spectra of March and April 2016, and the bright [\ion{Fe}{ii}] emission in the $J$- and $H$-band, both absent in 2007.

\subsubsection{STAGE 3: Heatwave and wind.}

A  year after the burst, the CO band heads cool to T$\sim$2000\,K, become optically thin, with the inner radius moving to 1\,au and the outer to 50\,au. 
The heatwave propagates along the disc and likely reaches the outflow cavity and envelope, as shown by increased low-J CO $v=2-0$ column density and the appearance of a low $T$ component at ~60-100\,K at higher column density.

Jet and wind components display a distinct hierarchy in timing and origin. [\ion{Fe}{ii}] lines, tracing the ionised jet, show erratic behavior: rapid decline after December 2016, temporary stabilisation or increase until October 2017, then a repeated decline.
The [\ion{Fe}{ii}] jet behaviour does not mirror the slower response of the radio-jet, whose burst began around July 2016 with a 13-month delay matching the time for ejected material ($\sim$900\,km\,s$^{-1}$) to reach the ionisation radius~\citep[$\sim$50\,au][]{cesa18}. Thus, the two tracers originate from different jet regions. Nevertheless, the low ionisation fraction ($\chi_e \sim$0.15--0.35) from [\ion{Fe}{ii}] and [\ion{Fe}{iii}] aligns with the radio continuum value~\citep[$\sim$0.2; see][]{cesa18,cesa23}, confirming that the radio jet is predominantly neutral.

The delay of the H$_2$ wind after the accretion burst is best explained if it traces a molecular wind launched at increasing disc radii(i.e. following the heatwave expansion): the farther from the star, the longer the delay. This also explains the higher H$_2$ column density and the increased visual extinction at peak outflow activity, caused by dust entrainment. As the wind-launching region expands from the inner to the dusty disc, more dust is lifted into the outflow cavity~\citep[see e.g.][]{kadam}. 

Finally, the slowest response to the accretion burst comes from the 22\,GHz H$_2$O masers in the outflow of NIRS\,3~\citep{hirota}: their flux rises from early 2017 and plateaus in 2018. This increase is likely due to radiative excitation from the declining IR outburst, rather than radio-jet expansion~\citep{hirota}. Alternatively, the slow, less-collimated H$_2$ wind and outflow may eventually reach these regions and collisionally pump the water masers.

\subsection{A possible scaled-up EXor-like burst from a massive protostar}

A striking feature of the accretion outburst in NIRS\,3 is its resemblance to EXor outbursts in low-mass YSOs. Several aspects of the burst would classify it as a scaled-up EXor-like event.

First, the NIR spectroscopic tracers, all in emission (in the redshifted cavity spectrum), are those seen in EXors: strong \ion{H}{i} lines (Brackett and Paschen series) and \ion{He}{i} (accretion and wind tracers), CO band heads and \ion{Na}{i} doublet (disc tracers), H$_2$ and [\ion{Fe}{ii}] (outflow tracers).
Second, the relatively short burst duration (2--3 years) is within the range of that of EXors~\citep[from a few months to few years; see e.g.][]{audard,fischer}.
Third, the ejection burst, following or coinciding with the accretion burst, has been observed in many EXors, for example the EXor protoype EX Lup~\citep[in the 2008 and 2022 bursts; see e.g.][]{sicilia,demiera}.
Another similarity is the relative strength of the burst: in EXors both luminosity and mass accretion rate ($\Delta L_\mathrm{acc}$ and ($\Delta \dot{M}_\mathrm{acc}$)) increase by one to two orders of magnitude~\citep[][]{audard,fischer}, as in NIRS\,3 (about one order of magnitude).

However, EXor-like outbursts and the S255 NIRS\,3 burst differ greatly in absolute energy released (i.e. 10$^{42}$--10$^{44}$\,erg $vs$ $\sim$10$^{46}$\,erg), accreted mass ($\sim$10$^{-7}$\,M$_\odot$ $vs$ $\sim$10$^{-3}$\,M$_\odot$), mass accretion rates ($\sim$10$^{-7}$\,M$_\odot$\,yr$^{-1}$ $vs$ $\sim$10$^{-3}$\,M$_\odot$\,yr$^{-1}$), and accretion luminosity~\citep[1-10\,L$_\odot$ $vs$ $\sim$10$^5$\,L$_\odot$; see][and references therein]{audard,fischer,caratti17}; thus, the NIRS\,3 burst is a scaled-up EXor event.

Nevertheless, a key difference likely  lies in the accretion mechanism. In low-mass EXors, mass is magnetically funneled onto the star, whereas MYSOs are thought to accrete through a boundary layer, due to their weak stellar magnetic fields, at least in Herbig stars~\citep[from tens to hundreds of G; see e.g.][and references therein]{brittain}.

This presents a paradox. S255\,NIRS\,3 shows the phenomenological traits of a scaled-up EXor-like burst, yet seems to lack the required physical driver (i.e. magnetospheric accretion). This may suggest that the EXor label describes a universal response to an accretion pulse, regardless of whether it is delivered via magnetic funnel or boundary layer. This challenges our current classification of accretion bursts in low-mass YSOs, where accretion is thought to shift from magnetospheric (EXor bursts) to boundary layer (FUor bursts) as accretion rate increases and the stellar magnetic field shrinks.

Alternatively, the idea that accretion in NIRS\,3 (and MYSOs) is magnetospheric seems an unrealistic scenario. Magnetospheric accretion could occur if fossil magnetic fields from the
protostellar cloud were retained~\citep[see e.g.][]{dudorov,pavlova}. 
The magnetospheric radius ($R_m$) is proportional to the relic field ($B_s$) and inversely proportional to the mass accretion rate~\citep[see Eq.\,3 in][]{pavlova}. For three MYSO, \cite{pavlova} infer $R_m$ values from 1 to 13 stellar radii and $B_s$ values from 750\,G to 1095\,G. 
Applying Equation~3 of \citet{pavlova} to the S255 NIRS\,3 burst, we infer values of $B_s\geq$20\,kG for $R_m$$\geq$R$_*$ (assuming $R_*$=10\,R$_\odot$) at the burst maximum ($\dot{M}_\mathrm{acc}\sim$5$\times$10$^{-3}$\,M$_\odot$\,yr$^{-1}$).

\section{Conclusions}
\label{conclusion:sec}
We present a multi-epoch, multi-wavelength NIR analysis of the first-ever detected accretion-outburst in a massive young stellar object, S255\,NIRS\,3. By comparing on-source (nearly edge-on disc; $i\sim$70$\degr$, $A_V\sim$45\,mag) $K$-band observations with $J$-, $H$-, and $K$-band spectra in scattered light from the redshifted outflow cavity (showing a nearly face-on geometry; $i\sim$20$\degr$, $A_V\sim$14\,mag), we provide a 3D view of the evolution and propagation of the burst through the circumstellar environment. Our main conclusions are summarized as follows.
\begin{itemize}
 
\item{The on-source (nearly edge-on disc) multi-epoch spectra exhibit a steeply rising continuum, characterised by \ion{H}{i} Br$\gamma$ and several H$_2$ lines in emission, as well as low-J of the CO $v=2-0$ band head in absorption. Additional emission features (\ion{He}{i} and \ion{Ne}{i}), only present in the March 2016 spectrum, are also tentatively identified.}

\item {The on-source Br$\gamma$ line and $K$-band continuum provide a near-instantaneous light curve of the central accretion engine, roughly following an exponential decay.} 
\item{ On-source H$_2$ lines trace the outflow response, and increase in intensity reaching a maximum between December 2016 and
March 2017; namely between 12 and 15 months after the accretion burst maximum. The H$_2$ column density towards the source increases by a factor of $\sim$7 between February 2007 (8.2$\pm$0.5$\times$10$^{18}$\,cm$^{-2}$) and December 2016 (5.5$\pm$0.2$\times$10$^{19}$\,cm$^{-2}$), indicating that the burst is exciting outflowing gas at larger radii along the disc. The H$_2$ gas temperature is 3100--3300\,K and, between the pre-burst and burst phase, no clear temporal change is detected.}

\item{The on-source CO absorption lines trace gas in the outer disc/envelope at temperature of 200--300\,K (with possibly a lower temperature component at 60--100\,K from December 2016 on) and column density of 3--5$\times$10$^{19}$\,cm$^{-2}$. As for the H$_2$ lines, CO column density values increase until October 2017, indicating that the heatwave reaches a larger area of the disc/envelope.}

\item {The multi-epoch spectra towards the redshifted outflow cavity are seen in scattered-light and provide a nearly face-on ($i \sim$20$\degr$) view of the disc and the outburst region. They are rich in atomic and molecular lines in emission (e.g. \ion{H}{i}, \ion{He}{i}, \ion{Na}{i}, [\ion{Fe}{ii}], CO band heads, H$_2$). The continua are less steep and slowly decline after the burst maximum, similarly to the on-source $K$-band one, but with different slopes.}

\item {The light curves of the different line tracers show a delayed environmental response. The Br$\gamma$ line and the \ion{Na}{i} doublet are the first features to reach the maximum, between 100–-200 days after the accretion burst maximum. The CO maximum is further delayed by 50--100 days.}

\item{After being observed at radio wavelengths, the ejection burst has also been confirmed in the NIR.
The [\ion{Fe}{ii}] lines, which trace the jet outburst, show a phase of decline from December 2016 to February 2017 (12 to 14 months after the accretion burst maximum), then their line fluxes show another local maximum before or around October 2017, and then they quickly decline.
The H$_2$ emission in the cavity is the last to respond, reaching maximum density and intensity between December 2016 and October 2017. This time delay suggests that the H$_2$ is tracing a molecular wind launched at increasing disc radii.} 

\item{From October 2017 on, an increase in visual extinction of $\sim$4\,mag is detected from both continua and line ratios. This indicates that the wind, at its maximum, is lifting large amounts of dust from the disc mid-plane into the outflow cavity.}

\item{The initial flux quenching of the CO band heads, which trace the inner gaseous disc in Keplerian rotation, is due to the high mass accretion rates, high-temperature, column density, and optical depth of the gas in the inner gaseous disc. Using a simple LTE model we compute size, temperature and column density of the gas for the various epochs. From March 2016 to December 2017, temperature and column density decrease from 3500\,K to 2000\,K and from 5$\times$10$^{21}$\,cm$^{-2}$ to 3$\times$10$^{21}$\,cm$^{-2}$, respectively. The inner radius
of the CO moves closer to the star, from 2\,au to 1\,au, whereas the
outer radius expands from 10\,au to 50\,au.}

\item{Overall the FWHM, FWZI, and profiles of the Br$\gamma$ and Pa$\beta$ lines (seen in scattered light) indicate that the \ion{H}{i} (roughly face-on disc geometry) is tracing multiple components, likely from accretion and ejection activity and it is optically thick ($\tau\sim$1.4 about one year after the maximum).}

\item{The analysis of the [\ion{Fe}{ii}] and [\ion{Fe}{iii}] lines indicates a relatively low ionisation fraction ($\chi_e\sim$0.15--0.35) of the outbursting jet, similar to that of the radio jet ($\chi_e\sim$0.2).}

\item{The observed burst
parameters (strength, duration, and exponential decay) are better reproduced by the physical destruction of a migrating massive Jupiter ($\sim$2.3\,M$_\mathrm{Jup}$), which released an energy of $\sim$10$^{46}$\,erg and is fragmenting due to tidal disruption.}

\item {The burst resembles EXor events in low-mass stars due to its short duration (2--3 years), similar NIR spectral tracers, and relative strength. However, the high mass-accretion rate ($\dot{M}_\mathrm{acc}\sim$5$\times$10$^{-3}$M$_\odot$\,yr$^{-1}$) implies boundary-layer accretion, as magnetospheric funneling would require unrealistic stellar magnetic fields ($B_s\geq$20\,kG).}
\end{itemize}

In summary, the S255 NIRS\,3 system provides a unique 3D view of an MYSO outburst. The various time lags observed between direct accretion, inner- and outer disc thermal excitation,
jet ionisation, and wind molecular emission provide a consistent physical picture of how the radiation of a massive accretion event is reprocessed and partitioned into mechanical energy as it expands through the circumstellar environment.

\section*{AI disclosure}

The authors acknowledge the use of AI (Gemini 3.1Pro) for generating the cartoon in Figure~\ref{cartoon:fig}.

\begin{acknowledgements}
We would like to thank the anonymous referee for reviewing the manuscript and their useful suggestions.
A.C.G. acknowledges support from INAF-MINI-GRANTS RSN2 (2023 - 1.05.23.04.02), from the Large Grant INAF-2024 “Spectral Key features of Young stellar objects: Wind-Accretion LinKs Explored in the infraRed (SKYWALKER)”, and from the project "Space Observations of Protoplanetary Accretion Disc Evolution (SPADE)” in the framework of the "PROgramma di RIcerca Spaziale di base (PRORIS)", financed by the Italian Ministry of University and Research (Ministero dell’Universit\`a e della Ricerca; MUR). R.F. acknowledges support from the grants PID2023-146295NB-I00, and from the Severo Ochoa grant CEX2021-001131-S funded by MCIN/AEI/ 10.13039/501100011033 and by ``European Union NextGenerationEU/PRTR'' and ERDF/EU.
\end{acknowledgements}

%
%
\bibliographystyle{aa}
\bibliography{references}


\begin{appendix}
\label{sec:appendix}
\nolinenumbers
\section{Log of observations}
\label{App_obs:Sec}
Table~\ref{tab:observations} lists our observations.

\begin{table*}
\caption{Summary of the observations carried out with VLT/SINFONI and Gemini/NIFS.}             
\label{tab:observations}      
\centering          
\begin{tabular}{c c c c c c c c c}     
\hline\hline       
\noalign{\smallskip}
\multicolumn{2}{c}{Date of Obs.} & Telescope/ & Wavelength & Int. Time & Resolution & Target\\ 
(dd.mm.yyyy) & MJD (days) &Instrument & ($\mu\mathrm{m}$) & (s) &  $\mathcal{R}$ &  \\
\noalign{\smallskip}
\hline              
\noalign{\smallskip}
12.07.2007 & 54143.95 & VLT/SINFONI & 1.45-2.45 & 720 & 1500 & NIRS\,3, Red- \& Blue-lobe \\
09.03.2016 & 57456.54 & VLT/SINFONI & 1.95-2.45 & 1440 & 4000 & NIRS\,3, Red- \& Blue-lobe \\
08.04.2016 & 57486.75 & Gemini North/NIFS & 1.99-2.40 & 2400 & 5300 &  Red-lobe \\
21.12.2016 & 57743.77 & VLT/SINFONI & 1.95-2.45 & 1800 & 4000 & Red-lobe \\
21.12.2016 & 57743.82 & VLT/SINFONI & 1.45-1.85 & 1800 & 3000 & Red-lobe \\
22.12.2016 & 57744.71 & VLT/SINFONI & 1.10-1.40 & 1800 & 2000 & Red-lobe \\
04.01.2017 & 57757.71 & VLT/SINFONI & 1.95-2.45 & 1400 & 4000 & NIRS\,3 \& Blue-lobe \\
14.01.2017 & 57767.67 & VLT/SINFONI & 1.95-2.45 & 1800 & 4000 & Red-lobe \\
14.01.2017 & 57767.72 & VLT/SINFONI & 1.45-1.85 & 1800 & 3000 & Red-lobe \\
14.01.2017 & 57767.77 & VLT/SINFONI & 1.10-1.40 & 1800 & 2000 & Red-lobe \\
23.01.2017 & 57776.58 & VLT/SINFONI & 1.95-2.45 & 1400 & 4000 & NIRS\,3 \& Blue-lobe \\
04.02.2017 & 57788.58 & VLT/SINFONI & 1.45-1.85 & 1800 & 3000 & Red-lobe \\
21.02.2017 & 57805.58 & VLT/SINFONI & 1.10-1.40 & 1800 & 2000 & Red-lobe \\
12.03.2017 & 57824.52 & VLT/SINFONI & 1.95-2.45 & 1800 & 4000 & Red-lobe \\
24.03.2017 & 57836.51 & VLT/SINFONI & 1.95-2.45 & 1400 & 4000 & NIRS\,3 \& Blue-lobe \\
30.10.2017 & 58056.76 & VLT/SINFONI & 1.95-2.45 & 1200 & 4000 & NIRS\,3 \& Blue-lobe \\
30.10.2017 & 58056.80 & VLT/SINFONI & 1.10-1.40 & 1800 & 2000 & Red-lobe \\
31.10.2017 & 58057.76 & VLT/SINFONI & 1.45-1.85 & 1800 & 3000 & Red-lobe \\
31.10.2017 & 58057.81 & VLT/SINFONI & 1.95-2.45 & 1800 & 4000 & Red-lobe \\  
28.11.2017 & 58085.80 & VLT/SINFONI & 1.10-1.40 & 1800 & 2000 & Red-lobe \\
28.11.2017 & 58085.85 & VLT/SINFONI & 1.45-1.85 & 1800 & 3000 & Red-lobe \\
28.11.2017 & 58085.90 & VLT/SINFONI & 1.95-2.45 & 1800 & 4000 & Red-lobe \\  
29.11.2017 & 58086.80 & VLT/SINFONI & 1.95-2.45 & 1200 & 4000 & NIRS\,3 \& Blue-lobe \\
23.12.2017 & 58110.70 & VLT/SINFONI & 1.10-1.40 & 1800 & 2000 & Red-lobe \\
23.12.2017 & 58110.75 & VLT/SINFONI & 1.45-1.85 & 1800 & 3000 & Red-lobe \\
25.12.2017 & 58112.64 & VLT/SINFONI & 1.95-2.45 & 1800 & 4000 & Red-lobe \\  
25.12.2017 & 58112.94 & VLT/SINFONI & 1.95-2.45 & 1200 & 4000 & NIRS\,3 \& Blue-lobe \\
   \noalign{\smallskip}
\hline                  
\end{tabular}
\end{table*}

\section{$A_\mathrm{V}$ map}
\label{Avmap:Sec}
For the $A_\mathrm{V}$ map shown in Figure~\ref{Av:fig} we employ the continuum-subtracted maps of 
the H$_2$ lines \mbox{1\,$-$\,0\,S(1)} (at 2.122\,$\mu$m) and \mbox{1\,$-$\,0\,Q(3)} (at 2.412\,$\mu$m).
As both lines originate from the same upper ro-vibrational level, their theoretical flux ratios do not depend on the gas physical conditions and $A_\mathrm{V}$ can be computed from their ratio assuming an extinction law. Here we follow \cite{rieke}, who provide the following equation,

\begin{equation}
\label{eq:av}
    A_\mathrm{V} = \log_{10} \left( \frac{F_{\lambda_\mathrm{1}}}{F_{\lambda_\mathrm{2}}} \frac{\lambda_2 \mathrm{A_1}}{\lambda_1 \mathrm{A_2}} \right) \left( -\frac{2.5}{0.42(\lambda_1^{-1.75} - \lambda_2^{-1.75})} \right),
\end{equation}
\noindent
where $F_{\lambda_\mathrm{1}}$ and $F_{\lambda_\mathrm{2}}$,  A$_1$ and A$_2$,
and $\lambda_\mathrm{1}$ and $\lambda_\mathrm{2}$ are
the integrated fluxes, Einstein coefficients, and wavelengths of the \mbox{1\,$-$\,0\,S(1)} and \mbox{1\,$-$\,0\,Q(3)} lines, respectively.

\section{NIRS\,3 multi-epoch spectroscopy and photometry}
\label{spec_NIRS3:Sec}

Table~\ref{spec_NIRS3:tab} reports the multi-epoch line fluxes of the different emission lines observed towards NIRS\,3. Table~\ref{spec_NIRS3_CO:tab} shows the CO $\mathrm{v}=2-0$ low-J components detected in absorption towards NIR\,3 along with their equivalent widths ($EW$). Table~\ref{NIRS3_phot:tab} lists NIRS\,3 $K$-band multi-epoch photometry extracted from the spectra.

\begin{table*}
\begin{small}
\caption{On-source NIRS\,3 multi-epoch spectroscopy: emission lines. \label{spec_NIRS3:tab}}
\begin{center}
\begin{tabular}{ccccccccccc}
\hline\\[-5pt]
Species & ID (Term) &  $\lambda$($\mu$m) & \multicolumn{8}{c}{$F\pm\Delta F$(10$^{-15}$erg\,cm$^{-2}$\,s$^{-1}$)}\\
\hline\\[-5pt]
         &      &   	         & Feb.2007	   & Mar.2016	       & Dec.2016      & Jan.2017	   & Mar.2017	      & Oct.2017	 & Nov.2017	    & Dec.2017\\
H$_2$ & 	1--0 S(7)  & 1.748   & 0.33$\pm$0.07     & $\cdots$	       & $\cdots$      & $\cdots$	   &   $\cdots$      & $\cdots$ 	 & $\cdots$	    & $\cdots$  	 \\
H$_2$ & 1--0 S(3)      & 1.958   & 3$\pm$1         & $\cdots$       & 7$\pm$2       & $\cdots$	   &   4$\pm$2$^*$    & 10$\pm$2	 & 7.8$\pm$0.2      & 4$\pm$2$^*$	   \\
H$_2$ & 1--0 S(2)      & 2.034   & 1.7$\pm$0.4       & 3.6$\pm$0.5       & 3.7$\pm$0.4   & 3.7$\pm$0.4	   &   3.8$\pm$0.2   & 2.6$\pm$0.5	 & 3.1$\pm$0.2      & 3.0$\pm$0.1	\\
H$_2$ & 3--2 S(5)      & 2.065   & $\cdots$        & 0.9$\pm$0.4$^*$   & $\cdots$      & $\cdots$	   &   $\cdots$      & 0.4$\pm$0.2$^*$   & 0.4$\pm$0.2$^*$  & 0.4$\pm$0.2$^*$	\\	  
H$_2$ & 2--1 S(3)      & 2.073   & 1.5$\pm$0.3     & 2.6$\pm$0.7       & 3.5$\pm$0.6   & 2.9$\pm$0.5	   &   3.2$\pm$0.7   & 1$\pm$0.5$^*$	 & 2.2$\pm$0.2      & 2.4$\pm$0.1	\\
H$_2$ & 1--0 S(1)      & 2.122   & 4.3$\pm$0.3     & 8.8$\pm$0.5       & 11.5$\pm$0.2    & 11.0$\pm$0.3	   &   11.8$\pm$0.3  & 10.5$\pm$0.2	 & 9.7$\pm$0.2      & 9.4$\pm$0.1	\\
H$_2$ & 3--2 S(4)      & 2.128   & $\cdots$	   & $\cdots$	       & $\cdots$      & $\cdots$	   &   $\cdots$      & 0.20$\pm$0.08$^*$ 	 & 0.3$\pm$0.2$^*$  & 0.2$\pm$0.1$^*$	\\
H$_2$ & 2--1 S(2)      & 2.154   & 0.5$\pm$0.1     & 1.3$\pm$0.4       & 1.4$\pm$0.2   & 1.3$\pm$0.4	   &   1.35$\pm$0.4   & 1$\pm$0.3	 & 0.9$\pm$0.2      & 1.0$\pm$0.1	    \\
{\ion{He}{i}}   &   $^3F_0-^3D$  & 2.163    & $\cdots$        & 2.7$\pm$0.6       & $\cdots$      & $\cdots$	   &   $\cdots$      & $\cdots$ 	 & $\cdots$	    & $\cdots$  	   \\
{\ion{H}{i}}    & Br$\gamma$    & 2.166    & $\cdots$        & 3.1$\pm$0.5       & 1.3$\pm$0.4  & 1.2$\pm$0.4   & 1.0$\pm$0.3 & 0.47$\pm$0.09   & 0.3$\pm$0.1      & 0.5$\pm$0.2	    \\
{\ion{Ne}{i}}?   &   ?           & 2.187    & $\cdots$        & 3.8$\pm$0.6       & $\cdots$      & $\cdots$	   &   $\cdots$      & $\cdots$ 	 & $\cdots$	    & $\cdots$  	   \\
H$_2$ & 3--2 S(3)     & 2.201    & 0.4$\pm$0.1	   & $\cdots$	       & 1.2$\pm$0.3   & 1.2$\pm$0.4	   &   1.2$\pm$0.4   & 0.8$\pm$0.2	 & 0.8$\pm$0.2      & 0.8$\pm$0.2	   \\
H$_2$ & 1--0 S(0)      & 2.223   & 1.4$\pm$0.3     & 3.5$\pm$0.5       & 4.0$\pm$0.5   & 3.5$\pm$0.4	   &   3.7$\pm$0.5   & 3.2$\pm$0.2	 & 3.5$\pm$0.2      & 3.0$\pm$0.4	\\
H$_2$ & 2--1 S(1)      & 2.248   & 1.2$\pm$0.3     & 3.1$\pm$0.6       & 3.7$\pm$0.8   & 3.9$\pm$0.5	   &   3.2$\pm$0.6   & 3.1$\pm$0.3	 & 2.6$\pm$0.2      & 2.8$\pm$0.2	 \\
H$_2$ & 3--2 S(2)      & 2.287   & $\cdots$        & 1.5$\pm$0.6$^*$   & $\cdots$      & $\cdots$	   &   $\cdots$      & 0.8$\pm$0.4$^*$   & 0.8$\pm$0.4$^*$  & 0.8$\pm$0.3$^*$	\\
H$_2$ & 3--2 S(1)      & 2.388   & $\cdots$	   & $\cdots$	       & $\cdots$      & $\cdots$	   &   2.6$\pm$0.9$^*$   & 1.1$\pm$0.3	 & 1$\pm$0.4$^*$    & $\cdots$         \\
H$_2$ & 1--0 Q(1)      & 2.407   & $\cdots$ 	   & 14$\pm$3	       & 18$\pm$3      & 17$\pm$4	   &   16$\pm$5      & 16$\pm$3 	 & 16$\pm$1	    & 11$\pm$1  	   \\
H$_2$ & 1--0 Q(2)      & 2.413   & $\cdots$ 	   & 6$\pm$2	       &  7$\pm$2      & 8$\pm$3$^*$	   &   7$\pm$2       & 7$\pm$2  	 & 6$\pm$1	    & 5$\pm$3$^*$		 \\
H$_2$ & 1--0 Q(3)      & 2.424   & $\cdots$ 	   & 16$\pm$4	       & 17$\pm$4      & $\cdots$	   &   17$\pm$5      & 14$\pm$3 	 & 15$\pm$2	    & 7$\pm$3$^*$	     \\
H$_2$ & 1--0 Q(4)      & 2.437   & $\cdots$ 	   & 8$\pm$3$^*$	       & $\cdots$      & $\cdots$	   &   $\cdots$      & 8$\pm$2 	 & 6$\pm$2	    & $\cdots$  	 \\
\hline\\[-5pt]
\hline
\end{tabular}
\tablefoot{$^*$ $S/N$ between 2 and 3.}
\end{center}
\end{small}
\end{table*}

\begin{table*}
\caption{On-source NIRS\,3 multi-epoch spectroscopy: CO $\mathrm{v}=2-0$ low-J lines in absorption. \label{spec_NIRS3_CO:tab}}
\begin{center}
\begin{tabular}{ccccccccc}
\hline\\[-5pt]
$J_{up}-J_{low}$ &  $\lambda$($\mu$m) & \multicolumn{7}{c}{$EW\pm\Delta\,EW$(10$^{-5}$\,$\mu$m)}\\
\hline\\[-5pt]
R branch   &        & Mar.2016     & Dec.2016	 & Jan.2017	& Mar.2017      &  Oct.2017	 &  Nov.2017	    & Dec.2017  \\
$1-0  $&  2.345  & 3.9$\pm$0.7  & 6$\pm$1     & $\cdots$     & 4$\pm$1     &  6$\pm$1	    &  4$\pm$1         & 4$\pm$2  \\
$2-1  $&  2.343  & 3.3$\pm$0.5  & 5.6$\pm$0.9 & 5.7$\pm$0.6  & 5.7$\pm$0.9   &  6$\pm$1      &  6$\pm$1 	& 6$\pm$2  \\
$3-2  $&  2.341  & 4.1$\pm$0.4  & 5.4$\pm$0.6 & $\cdots$     & 6$\pm$1   &  8$\pm$1      &  6$\pm$1 	& 7$\pm$2  \\
$4-3  $&  2.339  & 4.5$\pm$0.6  & 5.4$\pm$0.7 & 7.0$\pm$0.6  & 6$\pm$1     &  6$\pm$1	    &  6$\pm$1         & 7$\pm$2  \\
$5-4  $&  2.337  & 4.3$\pm$0.4  & 5.4$\pm$0.6 & 6.1$\pm$0.6  & 6$\pm$1     &  6$\pm$1	    &  5.5$\pm$0.8     & 5$\pm$1  \\
$6-5  $&  2.336  & 5.4$\pm$0.6  & 7.1$\pm$0.9 & 6.0$\pm$0.5  & 6$\pm$1     &  6.7$\pm$0.9   &  6$\pm$1         & 6$\pm$2  \\
$7-6  $&  2.334  & 3.3$\pm$0.6  & 5.2$\pm$0.7 & 6.3$\pm$0.6  & 5.1$\pm$0.8   &  6$\pm$1      &  6$\pm$1 	& 6$\pm$2  \\
$8-7  $&  2.332  & 4.7$\pm$0.5  & 5.2$\pm$0.8 & 6.2$\pm$0.6  & 7$\pm$1     &  4.8$\pm$0.7   &  5.3$\pm$0.8     & 6$\pm$2  \\
$9-8  $&  2.330  & 3.7$\pm$0.6  & 6.0$\pm$0.9 & 6.0$\pm$0.5  & 6$\pm$1     &  5$\pm$1	    &  6$\pm$1     & 4$\pm$2  \\
$10-9 $&  2.328  & 3.2$\pm$0.5  & 4.0$\pm$0.7 & 6.3$\pm$0.7  &  $\cdots$     &  4$\pm$1       &  4.2$\pm$0.6	& 6$\pm$2  \\
$11-10$&  2.327  & 3.5$\pm$0.7  & 4.7$\pm$0.9 & 4.5$\pm$0.8  & 5$\pm$1      &  6$\pm$1       &  4$\pm$1 	& 5$\pm$2  \\
$12-11$&  2.325  & 3.1$\pm$0.6  & 5$\pm$1     & 4.4$\pm$0.5  & 5$\pm$1   &  4$\pm$1   &  4.0$\pm$0.8	& $\cdots$  \\
$13-12$&  2.324  & $\cdots$	& 4$\pm$1     & $\cdots$     & $\cdots$      &  3$\pm$1       &  3.7$\pm$0.6	& $\cdots$  \\
$14-13$&  2.322  & 2.4$\pm$0.6  & 3.6$\pm$0.8 & $\cdots$     & $\cdots$      &  6$\pm$1       &  2.3$\pm$0.8	& $\cdots$  \\
$15-14$&  2.321  & 2.1$\pm$0.5  & 4$\pm$1     & $\cdots$     & $\cdots$      &  5$\pm$1       &  1.7$\pm$0.9	& $\cdots$  \\
$16-15$&  2.319  & 1.6$\pm$0.5  & 4$\pm$1     & $\cdots$     & $\cdots$      &  4$\pm$1       &  1.5$\pm$0.9	& $\cdots$  \\
\hline\\[-5pt]
P branch   &        & Mar.2016     & Dec.2016	& Jan.2017  & Mar.2017     & Oct.2017     & Nov.2017	 & Dec.2017    \\
$0-1 $ & 2.350 & 1.2$\pm$0.2 & 2.7$\pm$0.4 & $\cdots$   &   $\cdots$  &  5$\pm$1     & 3$\pm$1	   & 4$\pm$1	\\
$1-2 $ & 2.352 & 2.8$\pm$0.5 & 3.9$\pm$0.5 & $\cdots$   &   $\cdots$  &  3.9$\pm$0.9 & 4$\pm$1	   & 7$\pm$2	\\
$2-3 $ & 2.354 & 3.5$\pm$0.5 & 5.7$\pm$0.7 & $\cdots$   &   $\cdots$  &  7$\pm$1     & 3.2$\pm$0.7  & 6$\pm$1	\\
$3-4 $ & 2.356 & 4.0$\pm$0.4 & 4.9$\pm$0.5 & $\cdots$   &   $\cdots$  &  5.2$\pm$0.7 & 4$\pm$1	   & 8$\pm$1	\\
$4-5 $ & 2.358 &    $\cdots$ & 5.9$\pm$0.7 & $\cdots$	&  $\cdots$   & 4.8$\pm$0.7 & 5$\pm$1	   & 5$\pm$1	\\
$5-6 $ & 2.361 & 4.6$\pm$0.5 & 4.2$\pm$0.6 & $\cdots$	&  $\cdots$   & 6$\pm$1     & 5$\pm$1	   & 4$\pm$1	\\
$6-7 $ & 2.363 & 3.5$\pm$0.5 & 4.2$\pm$0.6 & $\cdots$  &    $\cdots$ &	7$\pm$1     & 4$\pm$1	   & 5$\pm$2	\\
$7-8 $ & 2.366 & 4.0$\pm$0.5 & 4.1$\pm$0.6 & $\cdots$  &    $\cdots$ &	5$\pm$1     & 4$\pm$1	   & $\cdots$	\\
$8-9 $ & 2.368 & 3.2$\pm$0.6 & 5.8$\pm$0.9 & $\cdots$   &   $\cdots$  &  6$\pm$1     & 3$\pm$1	   & $\cdots$	\\
$9-10$ & 2.371 &$\cdots$   &   4.8$\pm$0.7 & $\cdots$  &    $\cdots$ &	5.3$\pm$0.7 & 3$\pm$0.9    & $\cdots$	\\
$10-11$ & 2.373 &$\cdots$  &    3.7$\pm$0.8 & $\cdots$  &    $\cdots$ &   6$\pm$1     & 4$\pm$1      & $\cdots$   \\
$13-14$ & 2.381 &$\cdots$   &   3.5$\pm$0.8 & $\cdots$	&   $\cdots$  &  $\cdots$    & $\cdots$     & $\cdots$    \\	       
         
\hline\\[-5pt]
\hline  
\end{tabular}
\end{center}
\end{table*}

\begin{table}
\caption{NIRS\,3 $K$-band multi-epoch photometry derived from the data cubes. \label{NIRS3_phot:tab}}
\begin{center}
\begin{tabular}{cccc}
\hline\\[-5pt]
Date & Julian Date  & $K$  & $\Delta K$ \\
(dd.mm.yyyy) & (+2450000 days)  & (mag) & (mag)\\

\hline\\[-5pt]

12.07.2007 & 4143.95 &  12.56 & 0.03 \\
09.03.2016 & 7456.54 &   9.33 & 0.01 \\
04.01.2017 & 7757.71 &  10.12 & 0.01 \\
23.01.2017 & 7776.58 &  10.22 & 0.02 \\
24.03.2017 & 7836.51 &  10.38 & 0.03 \\
30.10.2017 & 8056.76 &  11.04 & 0.03 \\
28.11.2017 & 8085.80 &  11.08 & 0.02 \\
25.12.2017 & 8112.94 &  11.12 & 0.03 \\
\hline\\[-5pt]
\hline
\end{tabular}
\end{center}
\end{table}


\section{H$_2$ and CO ro-vibrational diagrams}
\label{rovib_NIRS3:Sec}

Each H$_2$ ro-vibrational diagram of Figure~\ref{RVdiagNIRS3:fig} and \ref{RVdiagcavity:fig} plots the natural logarithm of the column densities of each transition ($N_{\rm v,J}$) in the upper energy level ($N_{\rm v,J} = 4\pi I_{\rm v,J} / (A_{\rm v,J} h \nu_{\rm v,J})$), where $I_{\rm v,J}$, $A_{\rm v,J}$, and $\nu_{\rm v,J}$ are the line intensity, Einstein coefficient, and frequency, respectively) divided by its statistical weight ($g_{\rm v,J}$) against its energy level ($E_{\rm v,J}$). To minimise the uncertainties, only lines with $S/N\geq$3 are considered. For a gas close to the local thermal equilibrium (LTE), the H$_2$ population follows the Boltzmann distribution 
(i.e. $N_{\rm v,J}$/$g_{\rm v,J} \propto \exp(-E_{\rm j}/kT_{\rm ex})$) and the data points in the diagram are distributed on a straight line. The gas excitation temperature ($T_{\rm ex}$), the average gas column density ($N_\mathrm{H_2}$) and their uncertainties can be then derived through a linear fit of the data. An optimal value of $A_\mathrm{V}$ can be inferred by varying the visual extinction values and maximizing the goodness of each fit, which also provides the statistical uncertainty on $A_\mathrm{V}$.
Table~\ref{RV_NIRS3:tab} and \ref{RV_cavity:tab} provide derived temperature, column density, and visual extinction for each epoch towards NIRS\,3 and the redshifted outflow cavity, respectively. 

\begin{figure*}[h!]
 \centering
   \includegraphics [width= 6cm]{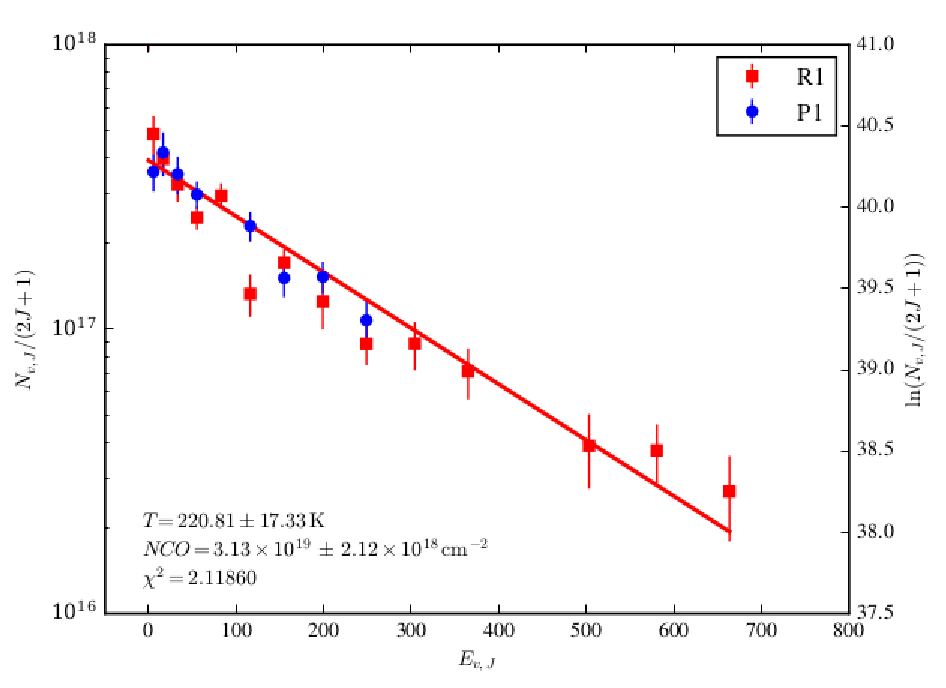}
    \includegraphics [width= 6cm]{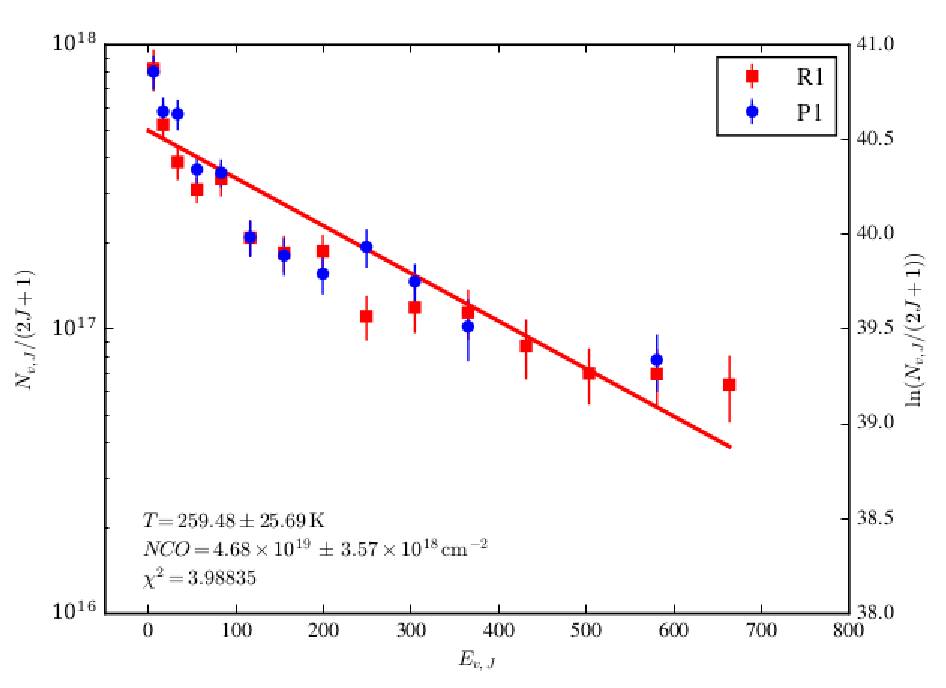}
    \includegraphics [width= 6cm]{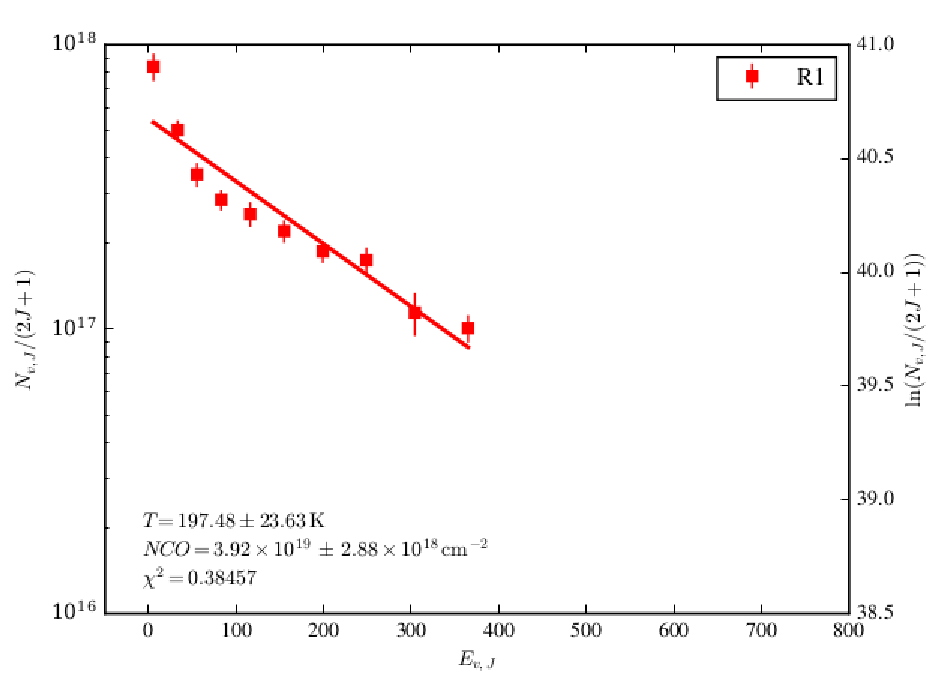}
    \includegraphics [width= 6cm]{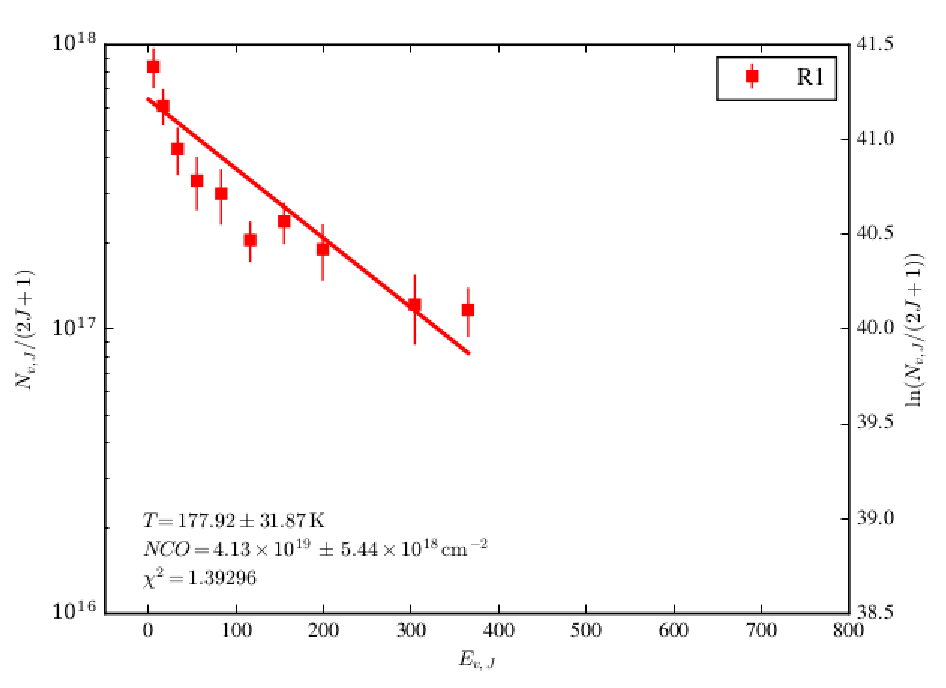}
    \includegraphics [width= 6cm]{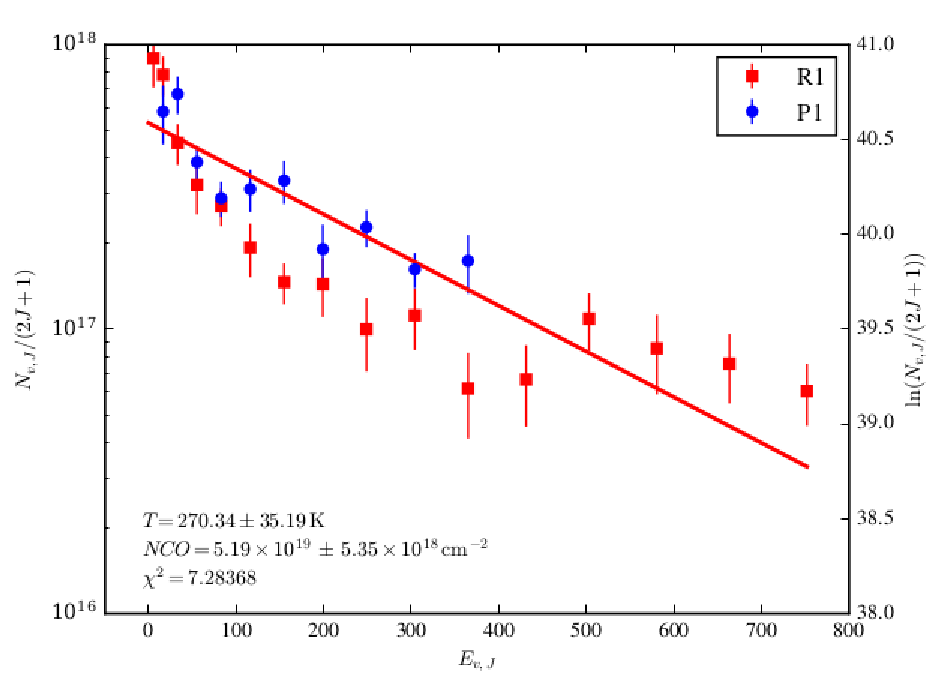}
    \includegraphics [width= 6cm]{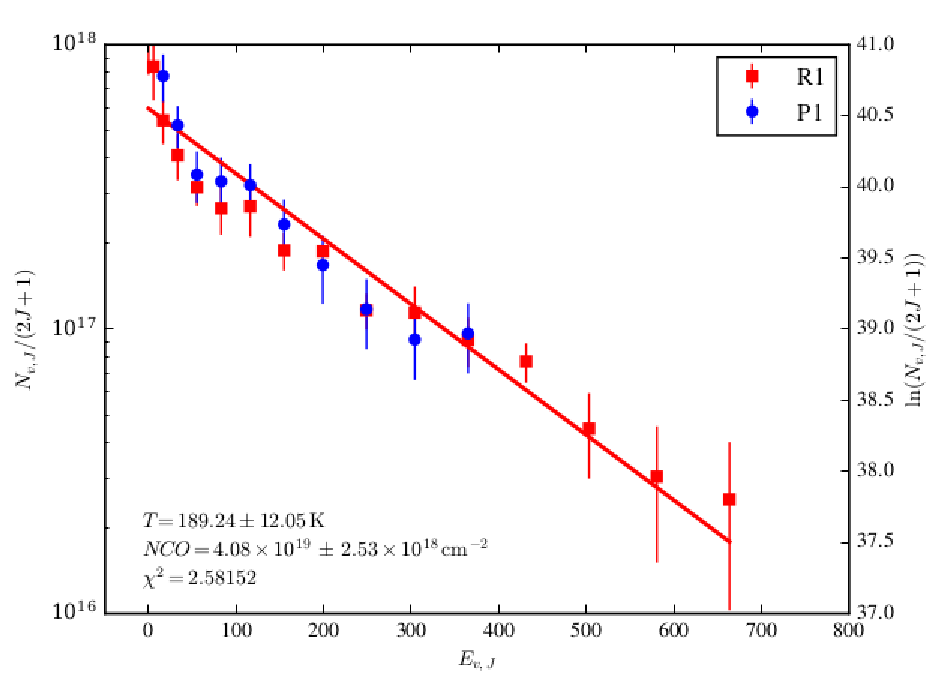}
    \includegraphics [width= 6cm]{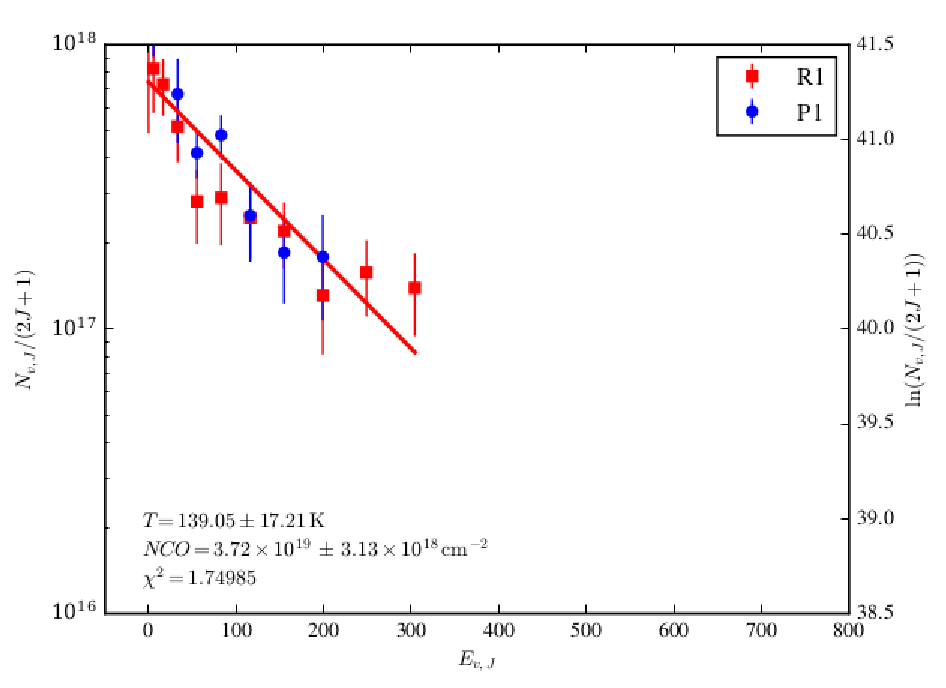}
    \caption{Boltzmann plots of the low-J CO (${\rm v}$=2-0) components for all epochs (top-left to top-right, top to bottom) in March and December 2016, and January, March, October, November, and December 2017. Lines from the R- and P-branch are in red and blue, respectively.
\label{CO_rvdiag_all:fig}}
\end{figure*}

\smallskip
\noindent
CO ro-vibrational diagrams are derived from the equivalent width ($EW_\lambda$) of each transition listed in Table~\ref{spec_NIRS3_CO:tab}.
For each epoch, the column density $N_J$ in the lower state of each
transition is inferred using the following equation in the optically thin limit,

\begin{equation}
N_J = \left( \frac{EW_\lambda}{\lambda^2} \right) \left( \frac{m_e c^2}{\pi e^2 f} \right),
\end{equation}

\noindent
where $\lambda$ is the wavelength of the transition, $m_e$ the mass of the electron, $c$ the speed of light, $e$ the charge of the electron and $f$ is the oscillator strength of the transition. Assuming that the gas is in LTE (at a certain excitation temperature $T_{ex}$), the Boltzmann equation is

\begin{equation}
 N_J = \frac{N_\mathrm{CO}}{Z(T_{ex})}\,(2J+1)\,e^{-\left( \frac{E_J}{kT_{ex}} \right)},
\end{equation}

\noindent
where $N_\mathrm{CO}$ is the CO column density, $Z(T)\approx kT/B_0$ is the partition function and $B_0$ is the rotational constant, and $E_J\approx B_0 J(J+1)$ is the excitation energy of the J level~\citep[see][]{goto}. By plotting $ln(N_J/(2J+1))$ against $E_J$, both $T_{ex}$ and $N_\mathrm{CO}$ can be inferred for each epoch.
The ro-vibrational diagrams are shown in Figure~\ref{CO_rvdiag_all:fig} and results in Table~\ref{CO_NIRS3:tab}.


\begin{table*}
\caption{H$_2$ physical parameters derived from the ro-vibrational diagrams on-source. \label{RV_NIRS3:tab}}
\begin{center}
\begin{tabular}{ccccccccc}
\hline\\[-5pt]
Physical Quantity  & \multicolumn{8}{c}{Date}\\
\hline\\[-5pt]
                                 &     Feb.2007	   & Mar.2016	       & Dec.2016      & Jan.2017	     & Mar.2017	        & Oct.2017	    & Nov.2017	        & Dec.2017\\
$T(\mathrm{H_2})$ (K)                      & 3200$\pm$200      & 3200$\pm$200  & 3400$\pm$100   & 3300$\pm$100     & 3300$\pm$200   & 3100$\pm$100	 &  3100$\pm$100      & 3300$\pm$100	\\
$N(\mathrm{H_2})$ (10$^{19}$\,cm$^{-2}$)  &   0.82$\pm$0.05    & 4.7$\pm$0.5     & 5.5$\pm$0.2   & 5.4$\pm$0.3      & 5.4$\pm$0.3     & 4.9$\pm$0.3   & 4.6$\pm$0.4      & 4.2$\pm$0.4 \\
$A_\mathrm{V}$ (mag)  &            40$\pm$5       & 45$\pm$5       & 45$\pm$5 & 45$\pm$5   & 45$\pm$5 & 45$\pm$5   & 45$\pm$5      & 45$\pm$5   \\

\hline\\[-5pt]
\hline
\end{tabular}
\end{center}
\end{table*}

\begin{table*}
\begin{small}
\caption{H$_2$ physical parameters derived from the ro-vibrational diagrams in the NIRS\,3 redshifted outflow-cavity. \label{RV_cavity:tab}}
\begin{center}
\begin{tabular}{cccccccccc}
\hline\\[-5pt]
Physical Quantity  & \multicolumn{8}{c}{Date}\\
\hline\\[-5pt]
                                 &     Feb.2007	   & Mar.2016	  & Apr.2016     & Dec.2016        & Jan.2017	  & Mar.2017	      & Oct.2017	    & Nov.2017	        & Dec.2017\\
$\overline{T}(H_2)$ (K)         & 2100$\pm$100    & 3000$\pm$200 & 3200$\pm$200 & 3000$\pm$100   & 3000$\pm$200   & 2900$\pm$100   & 2800$\pm$200	 &  2800$\pm$200   & 2800$\pm$200	\\
$\overline{N}(H_2)$ (10$^{17}$\,cm$^{-2}$)  &   7.5$\pm$0.8  & 12$\pm$3 & 9.5$\pm$1.5  & 19$\pm$2 & 14$\pm$3       & 17$\pm$1    & 25$\pm$3   & 24$\pm$3      & 20$\pm$2 \\
$A_\mathrm{V}$ (mag)  &            14$\pm$5       & 14$\pm$5      &  14$\pm$5    & 14$\pm$5        & 14$\pm$5       & 14$\pm$5       & 16$\pm$5   & 17$\pm$5      & 18$\pm$5   \\
\hline\\[-5pt]
\hline
\end{tabular}
\end{center}
\end{small}
\end{table*}

\begin{table*}
\caption{CO physical parameters from on-source NIRS\,3 ro-vibrational diagrams. \label{CO_NIRS3:tab}}
\begin{center}
\begin{tabular}{cccccccc}
\hline\\[-5pt]
Physical Quantity  & \multicolumn{7}{c}{Date}\\
\hline\\[-5pt]
               &   	      Mar.2016	       & Dec.2016      & Jan.2017	   & Mar.2017	      & Oct.2017	 & Nov.2017	    & Dec.2017\\
$T(\mathrm{CO})$ (K)                       &  220$\pm$20  & 260$\pm$30   & 200$\pm$25  & 180$\pm$30  & 270$\pm$35	&  190$\pm$10   & 140$\pm$20	\\
$N(\mathrm{CO})$ (10$^{19}$\,cm$^{-2}$)     & 3.1$\pm$0.2 & 4.7$\pm$0.4 & 3.9$\pm$0.3  & 4.1$\pm$0.5 & 5.2$\pm$0.5   & 4.1$\pm$0.3   & 3.7$\pm$0.3 \\
\hline\\[-5pt]
\hline
\end{tabular}
\end{center}
\end{table*}

\section{redshifted cavity multi-epoch spectroscopy and photometry}
\label{spec_NIRS3_cavity:Sec}
In Tables~\ref{spec_red_H2:tab} and \ref{spec_red_lines:tab} we report, the observed fluxes of H$_2$ and those of other identified lines in the spectra at each epoch, respectively. Table~\ref{cavity_phot:tab} shows the NIR multi-epoch continuum photometry extracted from the spectra.

\begin{figure}[h!]
\includegraphics [width=8.9 cm ]{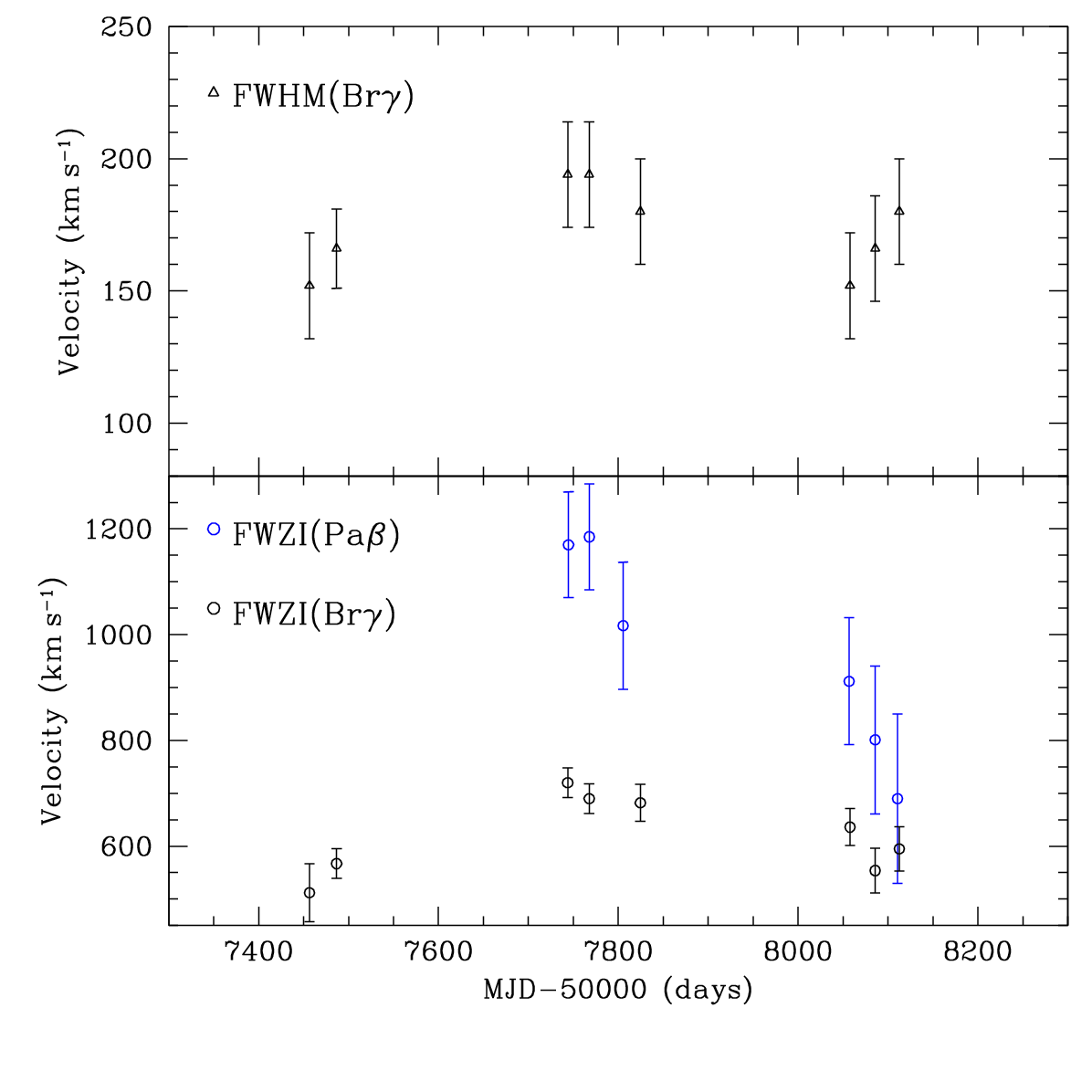}
\caption{Br$\gamma$ and Pa$\beta$ FWZI (bottom) and Br$\gamma$ FWHM (top) measured towards the redshifted cavity, as a function of time.}  
\label{FWZI:fig}
\end{figure}

Figure~\ref{FWZI:fig} shows the FWZI of the
Br$\gamma$ and Pa$\beta$ lines (bottom panel) and the Br$\gamma$ FWHM (top panel) measured towards the redshifted cavity, as a function of time.

\begin{figure*}[h!]
 \centering
   \includegraphics [width=6 cm ]{S255_multiepoch_Brackett_decrement2.eps}
   \includegraphics [width=6 cm ]{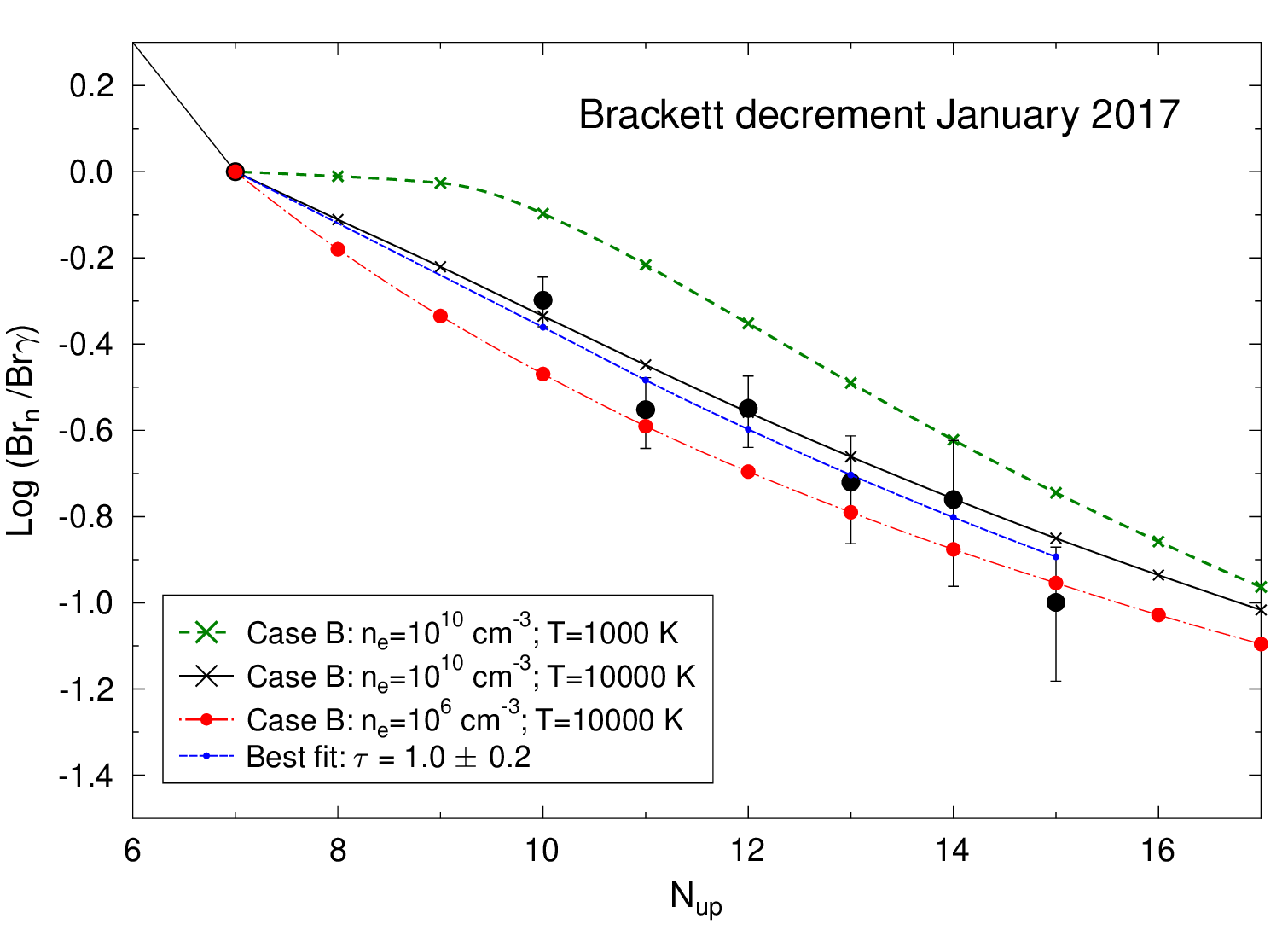}
   \includegraphics [width=6 cm ]{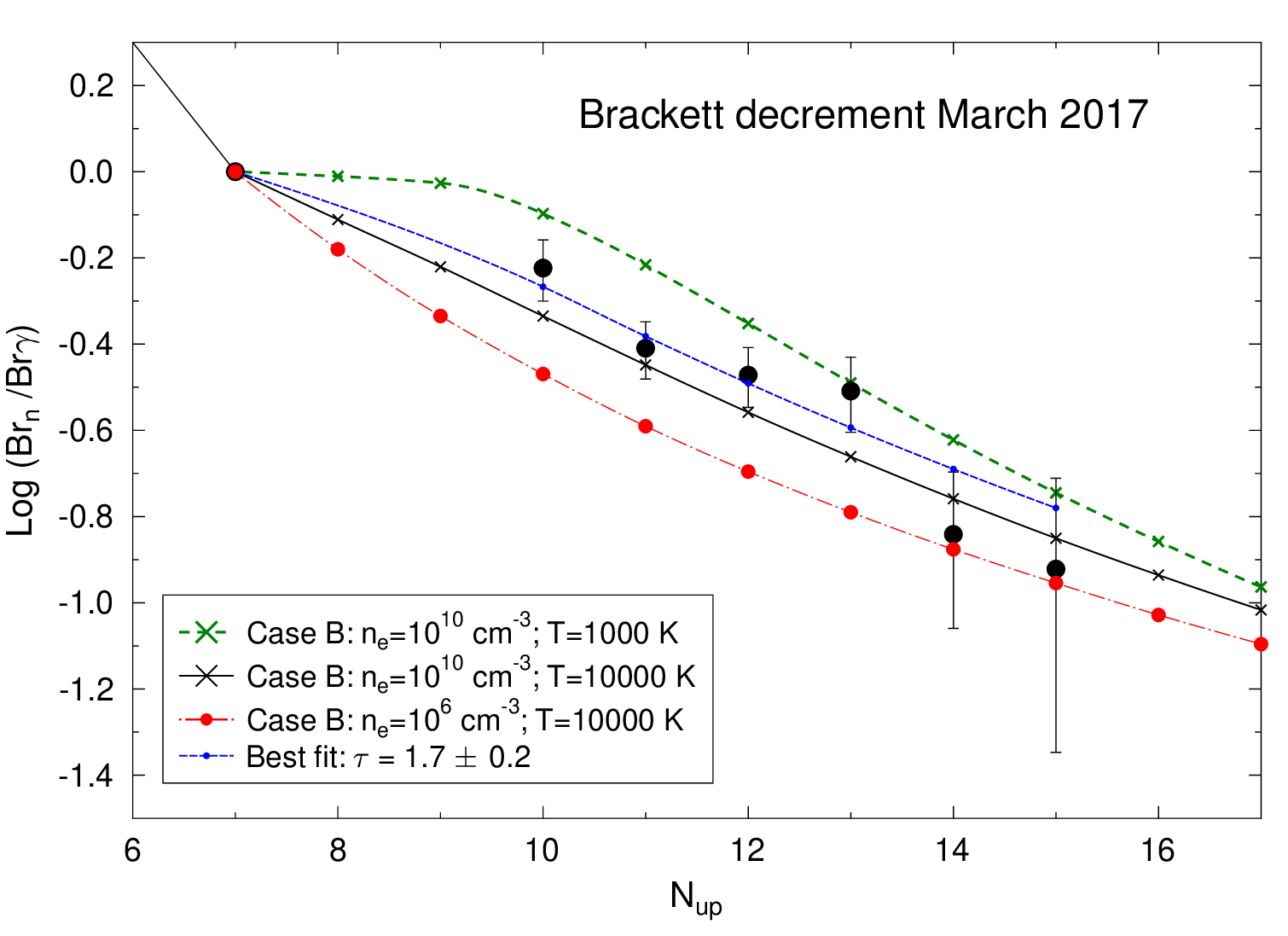}
   \includegraphics [width=6 cm ]{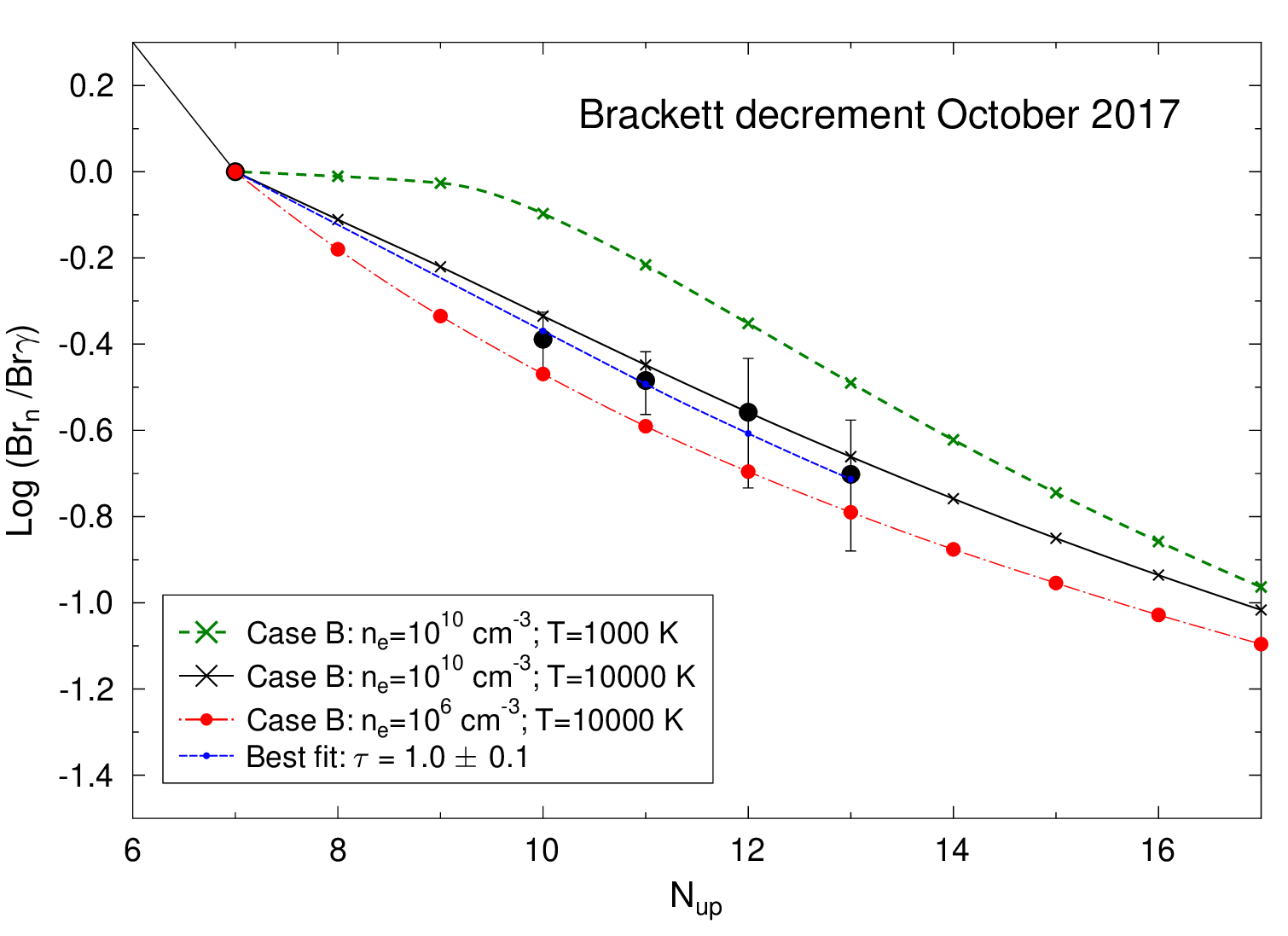}
   \includegraphics [width=6 cm ]{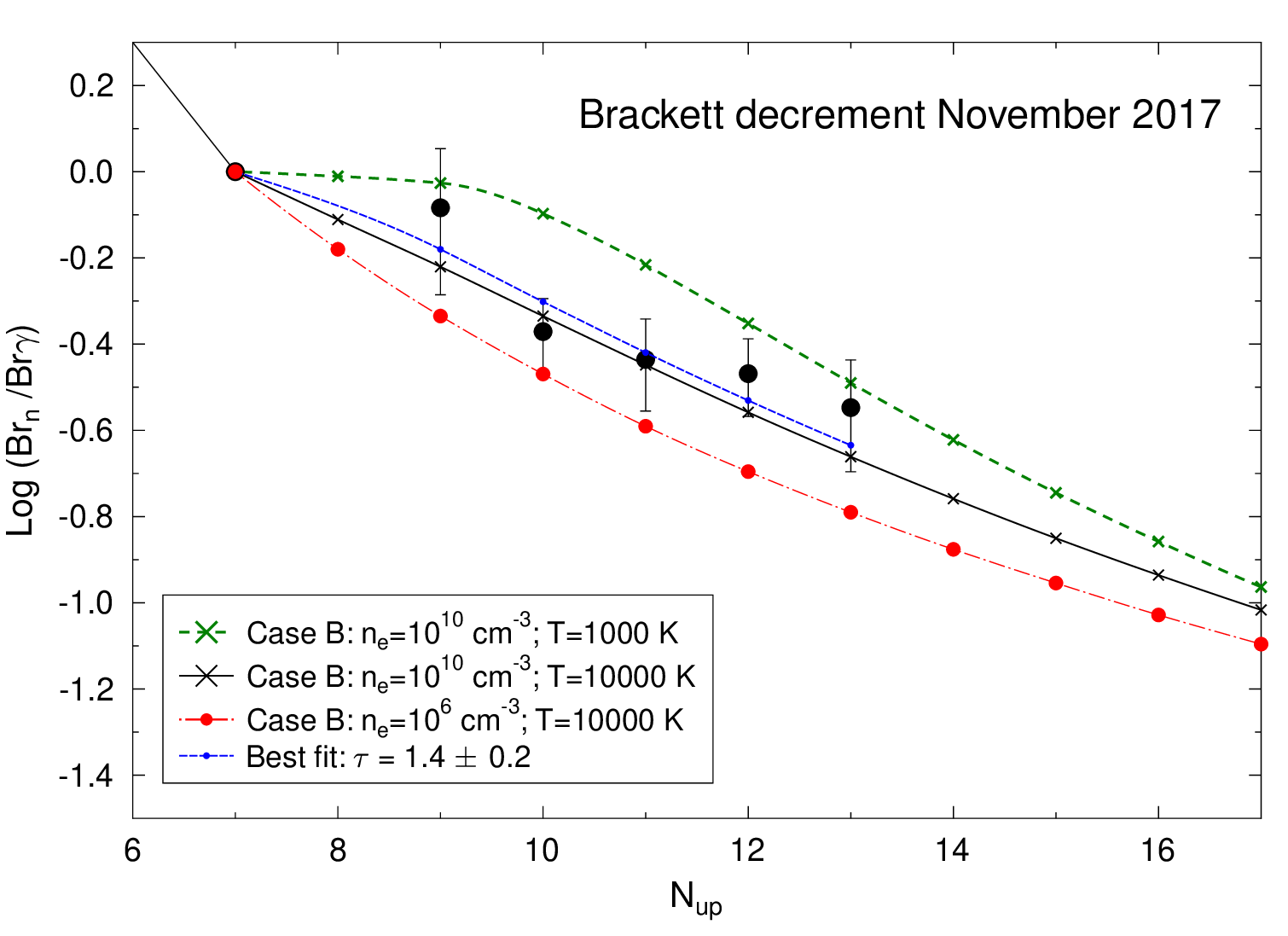}
   \includegraphics [width=6 cm ]{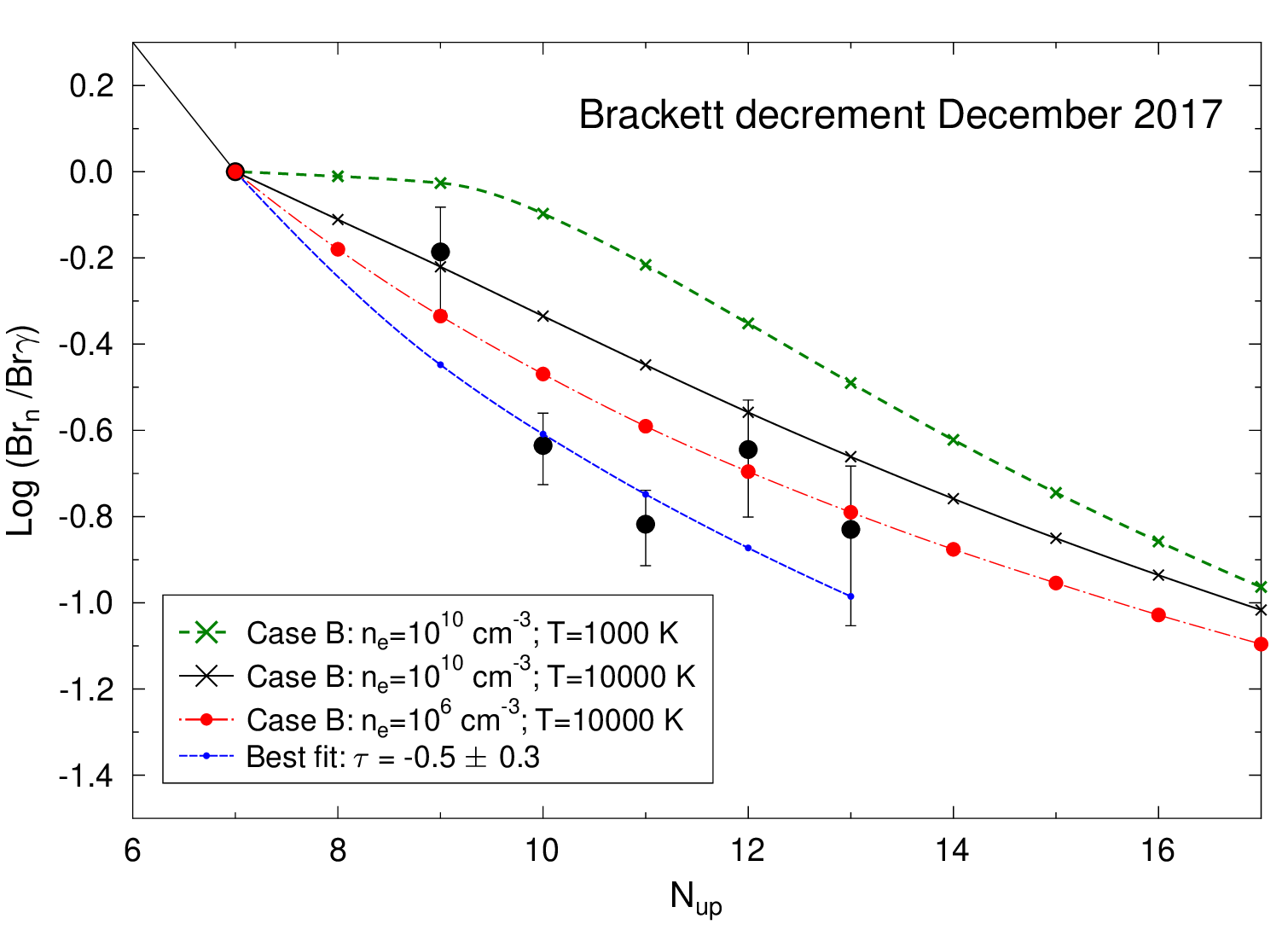}
   \caption{Brackett decrement for all available epochs (from December 2016 to December 2017). Data points are reported as black dots. Line fluxes have been corrected for extinction and scattering using \citet{draine2001} model. Case B values for different densities and temperatures are reported as green crosses ($n$=10$^{10}$\,cm$^{-3}$, $T$=1000\,K), black crosses ($n$=10$^{10}$\,cm$^{-3}$, $T$=10\,000\,K), and red dots ($n$=10$^{10}$\,cm$^{-3}$, $T$=6\,000\,K). The blue line shows the best fit for each set of data points. The inferred optical depth ($\tau$) along with the fit uncertainty is also reported. 
\label{DecrementAll:fig}}
\end{figure*}

Figure~\ref{DecrementAll:fig} shows the Brackett decrement plots for all the epochs.

\begin{sidewaystable*}
\begin{small}
\caption{Multi-epoch spectroscopy of NIRS\,3 redshifted outflow-cavity: H$_2$ lines. \label{spec_red_H2:tab}}
\begin{center}
\begin{tabular}{cccccccccccc}
\hline\\[-5pt]
Species & ID (Term)  &  $\lambda$($\mu$m) & \multicolumn{9}{c}{$F\pm\Delta F$(10$^{-15}$erg\,cm$^{-2}$\,s$^{-1}$)}\\
\hline\\[-5pt]

        &      &              & Feb.2007	     & Mar.2016 	& Apr.2016	   & Dec.2016		& Jan.2017	    & Feb./Mar.2017         & Oct.2017	  & Nov.2017	     & Dec.2017 	 \\
H$_2$   &  2--0 S(3) & 1.117    & $\cdots$	   & $\cdots$	      & $\cdots$      & 0.3$\pm$0.1         & 0.20$\pm$0.09$^*$	  &   $\cdots$    & $\cdots$	& $\cdots$	   & $\cdots$		\\
H$_2$   &  3--1 S(3) & 1.186    & $\cdots$	   & $\cdots$	      & $\cdots$      & 0.27$\pm$0.09       & 0.24$\pm$0.06	  &   $\cdots$    & $\cdots$	& $\cdots$	   & $\cdots$		\\
H$_2$   &  2--0 S(0) & 1.190    & $\cdots$	   & $\cdots$	      & $\cdots$      & $\cdots$         & 0.15$\pm$0.07$^*$	  &   $\cdots$    & $\cdots$	& $\cdots$	   & $\cdots$		\\
H$_2$   &  3--1 S(1) & 1.233    & $\cdots$	   & $\cdots$	      & $\cdots$      & 0.21$\pm$0.07       & $\cdots$	     & 0.18$\pm$0.08$^*$    & $\cdots$	& $\cdots$	   & $\cdots$		\\
H$_2$   &  2--0 Q(1) & 1.238    & $\cdots$	   & $\cdots$	      & $\cdots$      & 0.3$\pm$0.1         & 0.30$\pm$0.06	  &   0.26$\pm$0.09$^*$    & 0.07$\pm$0.02	& $\cdots$	   & $\cdots$		\\
H$_2$   &  2--0 Q(3) & 1.247    & $\cdots$	   & $\cdots$	      & $\cdots$      & $\cdots$         & 0.21$\pm$0.06	  &   $\cdots$    & $\cdots$	& $\cdots$	   & $\cdots$		\\
H$_2$   &  4--2 S(3)+3--1 S(0)+2--0Q(5) & 1.263    & $\cdots$	   & $\cdots$	      & $\cdots$      & 0.3$\pm$0.1         & 0.29$\pm$0.07	  &   $\cdots$    & $\cdots$	& $\cdots$	   & $\cdots$		\\
H$_2$   &  3--1 Q(3) & 1.324    & $\cdots$	   & $\cdots$	      & $\cdots$      & $\cdots$         & 0.18$\pm$0.06	  &   $\cdots$    & $\cdots$	& $\cdots$	   & $\cdots$		\\
H$_2$   &  2--0 O(3) & 1.335    & $\cdots$	   & $\cdots$	      & $\cdots$      & 0.27$\pm$0.08         & 0.23$\pm$0.08	  &   $\cdots$    & 0.1$\pm$0.03	& $\cdots$	   & $\cdots$		\\
H$_2$   &  1--0 S(11) & 1.650    & $\cdots$	   & $\cdots$	      & $\cdots$      & 0.2$\pm$0.1$^*$       & $\cdots$	  &   $\cdots$    & 0.14$\pm$0.05$^*$	& $\cdots$	   & $\cdots$		\\
H$_2$   &  1--0 S(10) & 1.667    & $\cdots$	   & $\cdots$	      & $\cdots$      & 0.2$\pm$0.1$^*$       & $\cdots$	  &   $\cdots$      & $\cdots$  	& $\cdots$	   & $\cdots$		   \\
H$_2$   & 	1--0 S(9)  & 1.688    & $\cdots$	   & $\cdots$	      & $\cdots$	 & 0.61$\pm$0.08      & 0.5$\pm$0.1	  &   0.6$\pm$0.2   & 0.36$\pm$0.07	& 0.39$\pm$0.09    & 0.26$\pm$0.04		\\
H$_2$   & 	1--0 S(8)  & 1.715    & $\cdots$	   & $\cdots$	      & $\cdots$	 & 0.44$\pm$0.05      & 0.31$\pm$0.09	  &   0.4$\pm$0.1   & 0.29$\pm$0.06	& 0.24$\pm$0.08    & 0.17$\pm$0.05		\\
H$_2$   & 	1--0 S(7)  & 1.748    & 0.6$\pm$0.2	   & $\cdots$	      & $\cdots$	 & 2.2$\pm$0.3        & 1.5$\pm$0.2	  &   1.9$\pm$0.5   & 1.44$\pm$0.06	& 1.2$\pm$0.1	   & 1.15$\pm$0.05		\\
H$_2$   & 	1--0 S(6)  & 1.788    & 0.6$\pm$0.3$^*$	   & $\cdots$	      & $\cdots$	 & $\cdots$	      & 0.8$\pm$0.3$^*$   &   $\cdots$      & 0.95$\pm$0.06	& 1.0$\pm$0.1	   & 0.64$\pm$0.08	\\
H$_2$ & 1--0 S(3)  & 1.958    & $\cdots$	   & 4$\pm$2$^*$      & $\cdots$	 & 15$\pm$2	      & 11$\pm$2	  &   12$\pm$3      & 25$\pm$3  	& 19$\pm$2	   & 10$\pm$3	  \\
H$_2$ & 1--0 S(2)  & 2.034    & 1.5$\pm$0.06	   & 3.9$\pm$0.3      & 3.0$\pm$0.6	 & 6.2$\pm$0.2        & 5$\pm$1 	  &   5.5$\pm$0.1   & 6.2$\pm$0.2	& 5.5$\pm$0.1	   & 4.35$\pm$0.08       \\
H$_2$ & 3--2 S(5)  & 2.065    & $\cdots$	   & $\cdots$	      & $\cdots$	 & $\cdots$	      & $\cdots$	    & 0.43$\pm$0.09     & 0.4$\pm$0.2$^*$  	& 0.4$\pm$0.1  & 0.4$\pm$0.09   \\	
H$_2$ & 2--1 S(3)  & 2.073    & 0.6$\pm$0.1	   & 2.2$\pm$0.4      & 2.0$\pm$1$^*$	 & 3.1$\pm$0.2        & 1.9$\pm$0.2	  &   2.3$\pm$0.1   & 1.9$\pm$0.2	& 1.92$\pm$0.09    & 1.75$\pm$0.07       \\
H$_2$ & 1--0 S(1)  & 2.122    & 5.3$\pm$0.1	   & 14.0$\pm$0.1     & 10.2$\pm$0.04	 & 18$\pm$0.07        & 16.1$\pm$0.2	  &   18.2$\pm$0.1  & 18.0$\pm$0.06	& 16$\pm$0.04	   & 13.5$\pm$0.04       \\
H$_2$ & 3--2 S(4)  & 2.128    & $\cdots$           & 0.2$\pm$0.1$^*$  & 0.18$\pm$0.04	 & 0.26$\pm$0.06      & $\cdots$	  &   0.21$\pm$0.07      & 0.19$\pm$0.05 & 0.19$\pm$0.05     & 0.18$\pm$0.04   \\
H$_2$ & 2--1 S(2)  & 2.154    & 0.5$\pm$0.2$^*$	   & 0.9$\pm$0.2      & 0.8$\pm$0.1	 & 1.0$\pm$0.1        & 0.9$\pm$0.3	  &   0.9$\pm$0.2   & 0.82$\pm$0.0.05	& 0.71$\pm$0.06    & 0.62$\pm$0.04	   \\
H$_2$ & 3--2 S(3)  & 2.201    & $\cdots$	   & 0.7$\pm$0.2      & 0.8$\pm$0.1	 & 0.9$\pm$0.1        & 0.8$\pm$0.1	  &   0.8$\pm$0.2   & 0.9$\pm$0.1	& 0.57$\pm$0.06     & 0.57$\pm$0.05	  \\
H$_2$ & 1--0 S(0)  & 2.223    & 1.6$\pm$0.2	   & 3.0$\pm$0.1      & 2.79$\pm$0.05	 & 4.6$\pm$0.1        & 3.8$\pm$0.1	  &   4.9$\pm$0.2   & 4.02$\pm$0.07	& 3.80$\pm$0.04    & 3.4$\pm$0.04       \\
H$_2$ & 2--1 S(1)  & 2.248    & 0.6$\pm$0.2	   & 2.0$\pm$0.1      & 1.87$\pm$0.08	 & 2.9$\pm$0.1        & 2.4$\pm$0.1	  &   2.7$\pm$0.2   & 2.57$\pm$0.09	& 2.36$\pm$0.05    & 1.72$\pm$0.04	\\
H$_2$ & 3--2 S(2)  & 2.287    & $\cdots$           & 0.3$\pm$0.2$^*$  & 0.25$\pm$0.08	 & 0.3$\pm$0.1     & 0.25$\pm$0.08   &   0.24$\pm$0.06 & 0.24$\pm$0.08	& 0.16$\pm$0.06    & 0.18$\pm$0.05   \\
H$_2$ & 3--2 S(1)  & 2.388    & $\cdots$	   & $\cdots$	      & $\cdots$	 & 1.0$\pm$0.4$^*$    & 0.9$\pm$0.2	  & 1.4$\pm$0.6$^*$ & 0.9$\pm$0.3	& 0.6$\pm$0.2    & $\cdots$       \\
H$_2$ & 1--0 Q(1)  & 2.407    & 3.2$\pm$0.7 	   & 7$\pm$1	      & 7.5$\pm$0.4	 & 19.1$\pm$0.6       & 13$\pm$1	  &   10$\pm$2      & 18.6$\pm$0.4	& 16.4$\pm$0.5     & 13.2$\pm$0.5		  \\
H$_2$ & 1--0 Q(2)  & 2.413    & 2.1$\pm$0.7 	   & 4$\pm$1	      & 4.1$\pm$0.4	 &  6$\pm$0.6	      & 5$\pm$1 	  &   6$\pm$1	    & 6$\pm$2	& 5$\pm$1	   & 5$\pm$1		\\
H$_2$ & 1--0 Q(3)  & 2.424    & 3$\pm$1 	   & 6$\pm$1	      & 7.0$\pm$0.7	 & 14.2$\pm$0.6       & 8$\pm$2 	  &   9$\pm$2	    & 14.8$\pm$0.4	& 13.4$\pm$0.6     & 11.6$\pm$0.5	    \\
H$_2$ & 1--0 Q(4)  & 2.437    & 2$\pm$1$^*$ 	   & 4$\pm$1	      & $\cdots$	 & 5$\pm$0.7	      & 5$\pm$1 	  &   5$\pm$1	    & 5$\pm$0.5 	& 4.2$\pm$0.7	   & 4$\pm$1		\\
H$_2$ & 1--0 Q(5)  & 2.455    & $\cdots$	   & 10$\pm$3	      & $\cdots$	 & 11$\pm$2	      & $\cdots$	  &   $\cdots$      & $\cdots$  	& $\cdots$	   & 8$\pm$2		\\

\hline\\[-5pt]
\hline
\end{tabular}
\tablefoot{$^*$ $S/N$ between 2 and 3. $^{**}$.}
\end{center}
\end{small}
\end{sidewaystable*}

\begin{sidewaystable*}
\centering
\begin{scriptsize}
\caption{Multi-epoch spectroscopy of NIRS\,3 redshifted outflow-cavity: forbidden, atomic and CO lines. \label{spec_red_lines:tab}}
\begin{tabular}{ccccccccccc}
\hline\hline
Species & ID (Term)  &  $\lambda$($\mu$m) & \multicolumn{8}{c}{$F\pm\Delta F$(10$^{-15}$\,erg\,cm$^{-2}$\,s$^{-1}$)}\\
\hline
        &      &                                        & Mar.2016  & Apr.2016    & Dec.2016      & Jan.2017      & Feb./Mar.2017  & Oct.2017     & Nov.2017      & Dec.2017    \\
\hline
{[\ion{Fe}{ii}]} & $a^4\!D_{7/2}-a^6\!D_{9/2}$ & 1.257  & $\cdots$  & $\cdots$     & 2.0$\pm$0.1   & 1.3$\pm$0.1   & 1.3$\pm$0.1   & 1.1$\pm$0.1 & 1.0$\pm$0.1  & 0.4$\pm$0.08 \\
{[\ion{Fe}{ii}]} & $a^4\!D_{7/2}-a^6\!D_{7/2}$ & 1.321  & $\cdots$  & $\cdots$     & 0.6$\pm$0.1   & 0.4$\pm$0.1   & 0.3$\pm$0.1 & $\cdots$       & 0.3$\pm$0.07  & $\cdots$ \\
{[\ion{Fe}{ii}]} & $a^4\!D_{5/2}-a^4\!F_{9/2}$ & 1.534  & $\cdots$  & $\cdots$     & 0.2$\pm$0.06  & $\cdots$      & $\cdots$    & 0.13$\pm$0.06$^*$ & $\cdots$      & 0.3$\pm$0.1 \\ 
{[\ion{Fe}{ii}]} & $a^4\!D_{3/2}-a^4\!F_{7/2}$ & 1.600  & $\cdots$  & $\cdots$     & 1.4$\pm$0.1   & 1.0$\pm$0.1   & $\cdots$    & 1.0$\pm$0.1    & 0.9$\pm$0.09  & 0.4$\pm$0.06 \\
{[\ion{Fe}{ii}]} & $a^4\!D_{7/2}-a^4\!F_{9/2}$ & 1.644  & $\cdots$  & $\cdots$     & 5.2$\pm$0.1   & 3.8$\pm$0.1   & 3.2$\pm$0.1 & 3.3$\pm$0.2   & 3.3$\pm$0.1  & 1.9$\pm$0.1 \\
{[\ion{Fe}{ii}]} & $a^4\!D_{1/2}-a^4\!F_{7/2}$ & 1.665  & $\cdots$  & $\cdots$     & 0.8$\pm$0.08  & 0.6$\pm$0.1   & 0.4$\pm$0.1  & 0.4$\pm$0.07  & 0.6$\pm$0.04  & 0.3$\pm$0.05 \\
{[\ion{Fe}{ii}]} & $a^4\!D_{5/2}-a^4\!F_{7/2}$ & 1.677  & $\cdots$  & $\cdots$     & 1.0$\pm$0.06  & 0.8$\pm$0.09  & 0.6$\pm$0.1  & 0.9$\pm$0.06  & 0.9$\pm$0.06  & 0.4$\pm$0.05 \\
{[\ion{Fe}{ii}]} & $a^4\!D_{3/2}-a^4\!F_{5/2}$ +{\ion{Mg}{i}} & 1.712  & $\cdots$ & $\cdots$ & 0.6$\pm$0.1 & $\cdots$ & $\cdots$ & 0.5$\pm$0.08  & 0.3$\pm$0.06  & 0.15$\pm$0.05 \\
{[\ion{Fe}{ii}]} & $a^4\!D_{1/2}-a^4\!F_{3/2}$ & 1.745  & $\cdots$  & $\cdots$     & 0.7$\pm$0.2   & $\cdots$      & $\cdots$      & $\cdots$     & 0.3$\pm$0.07  & $\cdots$ \\
{[\ion{Fe}{ii}]} & $a^4\!D_{3/2}-a^4\!F_{3/2}$ & 1.798  & $\cdots$  & $\cdots$     & $\cdots$      & $\cdots$      & $\cdots$      & 1.0$\pm$0.1  & 0.8$\pm$0.08  & 0.4$\pm$0.1 \\
{[\ion{Fe}{ii}]} & $b^2\!G_{9/2}-a^4\!G_{11/2}$ & 2.016  & $\cdots$ & 0.45$\pm$0.07     & $\cdots$   & $\cdots$      & $\cdots$   & $\cdots$  & $\cdots$   & $\cdots$ \\
{[\ion{Fe}{ii}]} & $a^2\!P_{3/2}-a^4\!P_{5/2}$ & 2.047  & 1.5$\pm$0.4  & 0.44$\pm$0.04     & 1.0$\pm$0.3   & 0.9$\pm$0.3      & 1$\pm$0.4$^*$   & 0.6$\pm$0.2  & 0.6$\pm$0.1   & 0.4$\pm$0.1 \\
{[\ion{Fe}{ii}]} & $a^2\!P_{3/2}-a^4\!P_{3/2}$ & 2.133  & $\cdots$  &  0.27$\pm$0.03   & 0.6$\pm$0.1    & 0.7$\pm$0.2$^*$  & 0.7$\pm$0.2    & 0.5$\pm$0.1  & 0.47$\pm$0.07 & 0.3$\pm$0.1 \\
{[\ion{Fe}{ii}]} & $a^2\!H_{11/2}-a^4\!G_{9/2}$ & 2.224  & 1.4$\pm$0.4  & 0.7$\pm$0.03  & 1.1$\pm$0.1   & 1.4$\pm$0.2  & 0.9$\pm$0.2    & 1.3$\pm$0.1  & 1.32$\pm$0.08 & 1$\pm$0.1 \\
{[\ion{Fe}{ii}]} & $a^2\!P_{3/2}-a^4\!P_{3/2}$ & 2.244  & $\cdots$  & 0.15$\pm$0.02     & $\cdots$   & $\cdots$      & $\cdots$   & $\cdots$  & $\cdots$   & $\cdots$ \\
{[\ion{Fe}{ii}]} & $a^2\!H_{9/2}-a^4\!G_{7/2}$ & 2.254  & $\cdots$  & 0.20$\pm$0.03     & $\cdots$   & $\cdots$      & $\cdots$   & $\cdots$  & $\cdots$   & $\cdots$ \\
\hline
{[\ion{Fe}{iii}]} & $^3\!G_{3}$-$^3\!H_{5}$ & 2.065  & $\cdots$  & 0.07$\pm$0.03$^*$     & $\cdots$   & $\cdots$      & $\cdots$   & $\cdots$  & $\cdots$   & $\cdots$ \\
{[\ion{Fe}{iii}]} & $^3\!G_{3}$-$^3\!H_{4}$ & 2.146  & $\cdots$  & 0.09$\pm$0.02     & $\cdots$   & $\cdots$      & $\cdots$   & $\cdots$  & $\cdots$   & $\cdots$ \\
{[\ion{Fe}{iii}]} & $^3\!G_{4}$-$^3\!H_{5}$ & 2.154  & $\cdots$  & 0.0185$\pm$0.006     & $\cdots$   & $\cdots$      & $\cdots$   & $\cdots$  & $\cdots$   & $\cdots$ \\
{[\ion{Fe}{iii}]} & $^3\!G_{4}$-$^3\!H_{4}$ & 2.242  & $\cdots$  & 0.08$\pm$0.02     & $\cdots$   & $\cdots$      & $\cdots$   & $\cdots$  & $\cdots$   & $\cdots$ \\
{[\ion{Fe}{iii}]} & $^3\!G_{5}$-$^3\!H_{5}$ & 2.349  & $\cdots$  & 0.12$\pm$0.04     & $\cdots$   & $\cdots$      & $\cdots$   & $\cdots$  & $\cdots$   & $\cdots$ \\
\hline
{[\ion{P}{ii}]}? & $^1\!D_{2}$-$^3\!P_{2}$ & 1.189                & $\cdots$  & $\cdots$	 & 0.32$\pm$0.09  & 0.45$\pm$0.11	 & $\cdots$	 & 0.4$\pm$0.1	 & $\cdots$	 & $\cdots$ \\
\hline
{\ion{H}{i}} & Pa$\beta$& 1.282  			      & $\cdots$  & $\cdots$ & 6.3$\pm$0.6$^{**}$ & 5.7$\pm$0.4$^{**}$ & 5.0$\pm$0.4$^{**}$ & 3.1$\pm$0.3$^{**}$ & 1.8$\pm$0.2 & 1.0$\pm$0.2$^{**}$ \\
{\ion{H}{i}} & Br16     & 1.556  			      & $\cdots$  & $\cdots$	    & 0.25$\pm$0.07 & $\cdots$      & $\cdots$       & $\cdots$      & $\cdots$      & $\cdots$ \\    
{\ion{H}{i}} & Br15     & 1.570  			      & $\cdots$  & $\cdots$       & 0.32$\pm$0.08 & 0.18$\pm$0.07$^*$ & 0.3$\pm$0.2$^*$          & $\cdots$      & $\cdots$      & $\cdots$ \\    
{\ion{H}{i}} & Br14     & 1.588  			      & $\cdots$  & $\cdots$	    & 0.4$\pm$0.1   & 0.4$\pm$0.1   & 0.3$\pm$0.1    & $\cdots$      & $\cdots$      & $\cdots$ \\    
{\ion{H}{i}} & Br13     & 1.611  			      & $\cdots$  & $\cdots$	    & 0.5$\pm$0.1   & 0.5$\pm$0.1   & 0.7$\pm$0.1  & 0.2$\pm$0.07$^*$ & 0.25$\pm$0.07         & 0.12$\pm$0.05 \\ 
{\ion{H}{i}} & Br12     & 1.641  			      & $\cdots$  & $\cdots$	    & 1$\pm$0.2     & 0.7$\pm$0.1  & 0.8$\pm$0.1   & 0.3$\pm$0.1   & 0.30$\pm$0.07  & 0.20$\pm$0.06 \\    
{\ion{H}{i}} & Br11     & 1.681  			      & $\cdots$  & $\cdots$	    & 1.2$\pm$0.2   & 0.8$\pm$0.1    & 1$\pm$0.2     & 0.39$\pm$0.06 & 0.36$\pm$0.06  & 0.13$\pm$0.02 \\    
{\ion{H}{i}} & Br10     & 1.737  			      & $\cdots$  & $\cdots$	    & 1.9$\pm$0.4   & 1.6$\pm$0.2    & 1.7$\pm$0.3   & 0.55$\pm$0.08 & 0.48$\pm$0.09 & 0.22$\pm$0.04 \\    
{\ion{H}{i}} & Br9      & 1.818  			      & $\cdots$  & $\cdots$	    & 4$\pm$2$^*$   & $\cdots$      & $\cdots$      & $\cdots$       & 1.1$\pm$0.3 & 0.7$\pm$0.2 \\
{\ion{H}{i}} & Br$\gamma^{***}$ & 2.166  			  & 4.7$\pm$0.2 & 5.3$\pm$0.1   & 5.7$\pm$0.1   & 5.5$\pm$0.3   & 4.9$\pm$0.3  & 3.3$\pm$0.2   & 2.6$\pm$0.2   & 1.9$\pm$0.2 \\
\hline
{\ion{He}{i}} & $^1P^0_1$-$^1S_0$ & 2.059	    & 0.9$\pm$0.3 & 0.9$\pm$0.3	    & $\cdots$      & $\cdots$      & $\cdots$      & $\cdots$      & $\cdots$      & $\cdots$ \\
{\ion{He}{i}} & $^1S_0$-$^1P^0_1$ & 2.114	    & 1.3$\pm$0.2 & 3$\pm$0.2	    & $\cdots$      & $\cdots$      & $\cdots$      & $\cdots$      & $\cdots$      & $\cdots$ \\
{\ion{He}{i}} & $^1F^0_3$-$^1D_2$  & 2.163    & 1$\pm$0.2   & 2$\pm$0.3	    & $\cdots$      & $\cdots$      & $\cdots$      & $\cdots$      & $\cdots$      & $\cdots$ \\
{\ion{He}{i}} & $^3F^0$-$^1D$  & 2.172    & 0.8$\pm$0.2 & 0.9$\pm$0.1	    & $\cdots$      & $\cdots$      & $\cdots$      & $\cdots$      & $\cdots$      & $\cdots$ \\
{\ion{He}{i}} & $^1P^0_1$-$^1S_0$  & 2.187    & 0.9$\pm$0.1 & 0.6$\pm$0.1	    & $\cdots$      & $\cdots$      & $\cdots$      & $\cdots$      & $\cdots$      & $\cdots$ \\
{\ion{He}{i}} & $^3D$-$^3P^0$  & 2.259    & 0.7$\pm$0.2$^*$ & 0.4$\pm$0.1	    & $\cdots$      & $\cdots$      & $\cdots$      & $\cdots$      & $\cdots$      & $\cdots$ \\
\hline
{\ion{Na}{i}} & $^2P_{3/2}$-$^2S_{1/2}$   & 2.206  	  & 1.0$\pm$0.3  & 1.2$\pm$0.1     & 1.3$\pm$0.2      & 1.0$\pm$0.2      & 0.8$\pm$0.2    & 0.7$\pm$0.1      & 0.4$\pm$0.1   & 0.2$\pm$0.07 \\
{\ion{Na}{i}} & $^2P_{1/2}-^2S_{1/2}$   & 2.209  	  & 0.8$\pm$0.3$^*$  & 0.8$\pm$0.1 & 1.0$\pm$0.2      & 1.0$\pm$0.2      & 0.8$\pm$0.2    & 0.6$\pm$0.1      & 0.27$\pm$0.07 & 0.17$\pm$0.07 \\
\hline
{\ion{Mg}{i}} & $^3D$-$^3P_0$   & 1.576  			      & $\cdots$  & $\cdots$	    & 0.2$\pm$0.1$^*$ & 0.4$\pm$0.1    & $\cdots$      & $\cdots$      & $\cdots$      & $\cdots$ \\
{\ion{Mg}{i}} & $^3D$-$^3P_0$   & 1.577  			      & $\cdots$  & $\cdots$	    & 0.8$\pm$0.3$^*$ & 0.5$\pm$0.1    & $\cdots$      & 0.5$\pm$0.1      & $\cdots$      & $\cdots$ \\
{\ion{Mg}{i}} & $^3P_0$-$^3D$   & 1.589  			      & $\cdots$  & $\cdots$	    & 0.2$\pm$0.1$^*$ & 0.3$\pm$0.1   & $\cdots$      & $\cdots$  & $\cdots$      & $\cdots$ \\
{\ion{Mg}{i}}+{[\ion{Fe}{ii}]} & $^1P_0$-$^1S$   & 1.711 & $\cdots$  & $\cdots$	    & 0.8$\pm$0.1      & 0.37$\pm$0.08 & $\cdots$      & 0.5$\pm$0.2$^*$      & $\cdots$      & $\cdots$ \\
\hline
CO?  & $\mathrm{v}=3-0$  & 1.558                                         & $\cdots$  & $\cdots$	    & 0.4$\pm$0.1   & 0.40$\pm$0.09  & $\cdots$      & 0.3$\pm$0.1   & $\cdots$      & $\cdots$ \\
CO?  & $\mathrm{v}=6-3$  & 1.620                                         & $\cdots$  & $\cdots$	    & 0.6$\pm$0.2   & 0.6$\pm$0.2 & $\cdots$      & 0.5$\pm$0.1   & $\cdots$      & $\cdots$ \\
CO   & $\mathrm{v}=2-0$  & 2.295                                         & 26$\pm$2  & 29$\pm$2	    & 40$\pm$2      & 34$\pm$2      & 35$\pm$2      & 23$\pm$2      & 19$\pm$2      & 11$\pm$3 \\
CO   & $\mathrm{v}=3-1$  & 2.324                                         & 28$\pm$2  & 30$\pm$2	    & 39$\pm$2      & 33$\pm$2      & 31$\pm$2      & 25$\pm$2      & 20$\pm$2      & 12$\pm$4 \\
CO   & $\mathrm{v}=4-2$  & 2.356                                         & 19$\pm$2  & 15$\pm$2	    & 14$\pm$2      & 5$\pm$2      & 4$\pm$2      & 3$\pm$1      & 2$\pm$1      & 1$\pm$0.5 \\
CO   & $\mathrm{v}=5-3$  & 2.384                                         & 10$\pm$2  & 10$\pm$2	    & 5$\pm$2      & 2$\pm$1      & 1$\pm$0.5      & 1$\pm$0.5      & 0.9$\pm$0.5      & 0.5$\pm$0.5 \\
\hline\hline
\end{tabular}
\tablefoot{$^*$ $S/N$ between 2 and 3. $^{**}$ two velocity components. $^{***}$ also detected in Feb. 2007 pre-outburst data: $F \pm \Delta F$=(1.3$\pm$0.3)$\times$10$^{-15}$\,erg\,s\,cm$^2$.}
\end{scriptsize}
\end{sidewaystable*}

\begin{table}
\caption{$J$-, $H$- and $K$-band multi-epoch photometry of the NIRS\,3 redshifted outflow-cavity. \label{cavity_phot:tab}}
\begin{center}
\begin{tabular}{cccc}
\hline\\[-5pt]
Date & $J \pm \Delta J$ & $H \pm \Delta H$  & $K \pm \Delta K$ \\
(dd.mm.yyyy) &  (mag) &  (mag) & (mag)\\

\hline\\[-5pt]
12.07.2007 &  $\cdots$        & 15.4$\pm$0.1   & 12.94$\pm$0.08 \\
09.03.2016 &  $\cdots$        & $\cdots$       & 10.73$\pm$0.03 \\
08.04.2016 &  $\cdots$        & $\cdots$       & 10.78$\pm$0.03 \\
21.12.2016 &  $\cdots$        & 13.73$\pm$0.04 & 11.11$\pm$0.03 \\
22.12.2016 &  15.35$\pm$0.07  &  $\cdots$      &     $\cdots$ \\
14.01.2017 &  15.54$\pm$0.05  & 13.93$\pm$0.06 & 11.19$\pm$0.03 \\
04.02.2017 &  $\cdots$        & 14.00$\pm$0.09 &    $\cdots$ \\
21.02.2017 &  15.62$\pm$0.06  &  $\cdots$      &     $\cdots$ \\
12.03.2017 &  $\cdots$        & $\cdots$       & 11.28$\pm$0.02 \\
30.10.2017 &  15.83$\pm$0.07  &  $\cdots$      &     $\cdots$ \\
31.10.2017 &  $\cdots$        & 14.15$\pm$0.06 & 11.66$\pm$0.02 \\
28.11.2017 &  16.38$\pm$0.08  & 14.57$\pm$0.06 & 11.99$\pm$0.01 \\
23.12.2017 &  16.94$\pm$0.09  & 14.96$\pm$0.04 &   $\cdots$ \\
25.12.2017 &  $\cdots$        & $\cdots$       & 12.31$\pm$0.02 \\
\hline\\[-5pt]
\hline
\end{tabular}
\end{center}
\end{table}



\section{LTE modelling of CO band heads}
\label{CO_mod.sec}
\begin{figure}[h!]
\includegraphics [width=9 cm ]{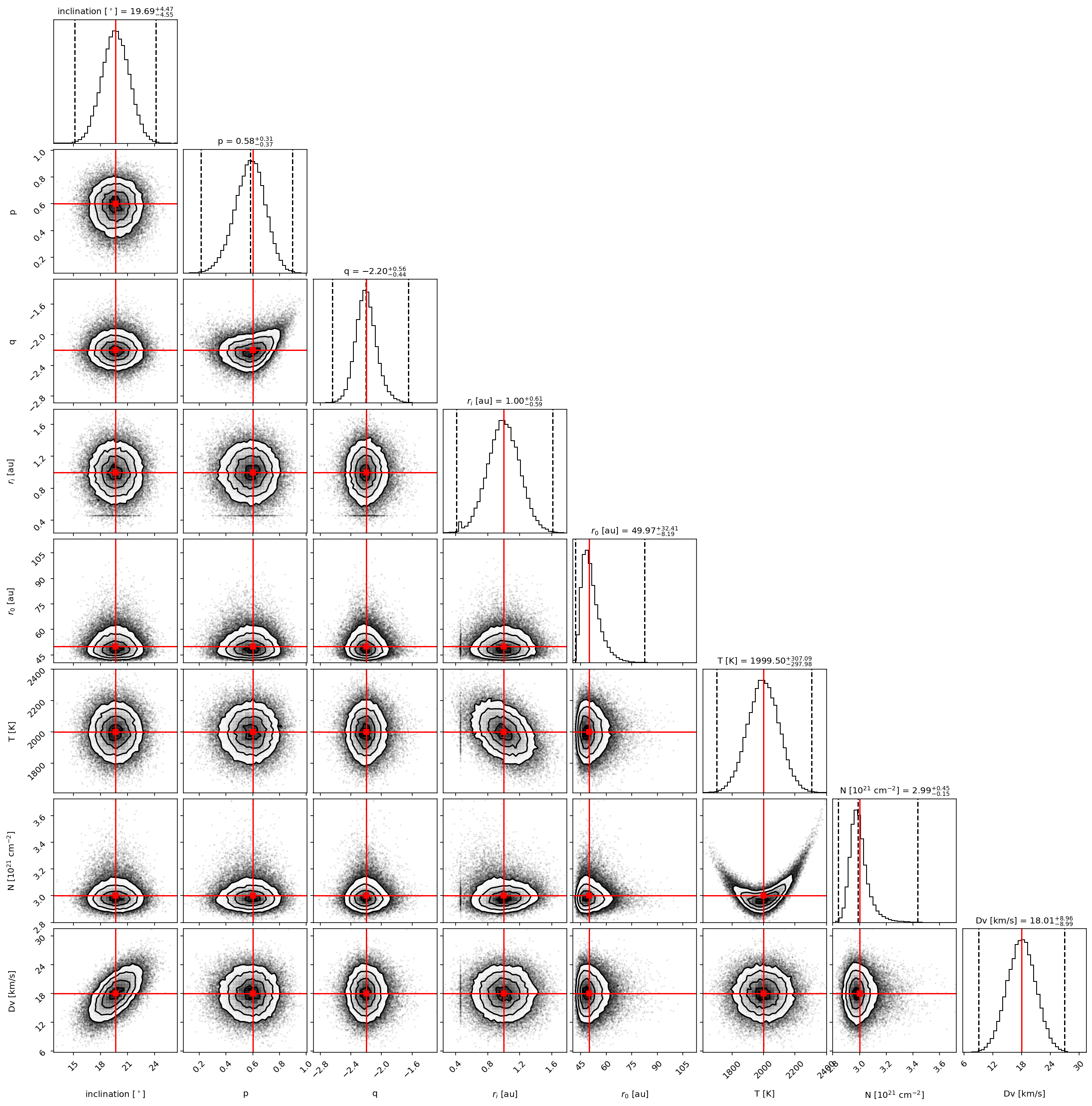}
\caption{Results of the MCMC fit for the December 2017 CO band-head data. Red lines mark the least-squares best fit, dashed black lines mark
the percentiles corresponding to a 3\,$\sigma$ confidence.}  
\label{mcmc:fig}
\end{figure}

For our LTE model~\citep[see details in][]{koutoulaki19,Koutulaki21,fedriani19,porta2023},
we compute a grid of synthetic spectra and intensity maps of the CO band-head emission as a function of wavelength. The CO emitting region is modelled as a disc of gas in LTE  with power laws for $T_\mathrm{CO}$ and $N_\mathrm{CO}$ (see Eq.~\ref{CO:eq}), in Keplerian rotation around the central star. In each vibrational band, we consider 100 rotational transitions; each $\mathrm{J}$ component has a Gaussian profile of width $\Delta \mathrm{v}$. Each synthetic spectrum has a very high spectral resolution ($\mathrm{R}$ = 100\,000), so that each individual $\mathrm{J}$ transition profile is well sampled. We first compute the total optical depth at each wavelength; then the intensity is given by $I(\mathrm{\nu,J})=B_\nu(T)(1-e^{-\tau_{\mathrm{\nu,J}}})$, where $\tau$ is the optical depth.
The resulting spectrum is then convolved over the Keplerian velocity pattern, reduced to the instrumental spectral resolution ($\mathrm{R}$ = 4000 and 5300, for SINFONI and NIFS data, respectively), and normalised to the peak of the first band head. The band-head profile depends on eight free parameters: $T_\mathrm{CO}$, $N_\mathrm{CO}$, $p$, $q$, $R_i$, $R_{out}$, $\Delta \mathrm{v}$, and $i$. A detailed discussion on the dependence of the observed spectrum on the eight parameters and how they affect the shape of the band heads can be found in \citet{fedriani20}, \citet{Koutulaki21}, and \citet{porta2023}.
By varying each free parameter over a wide range of values, the best fit is reached by performing a least squares fit to the data. 
Parameter uncertainties are derived from Bayesian inference using a Markov chain Monte Carlo (MCMC) implemented in emcee~\citep{emcmc}, with 200 walkers and 1000 steps per dataset. Fig.~\ref{mcmc:fig} provides an example of our results for December 2017.

\begin{table}[h!]
\caption{Inferred $L_\mathrm{acc}$ and $\dot{M}_\mathrm{acc}$ values of NIRS\,3. \label{NIRS3_Lacc:tab}}
\begin{center}
\begin{tabular}{cccc}
\hline\\[-5pt]
Date & Julian Date  & $L_\mathrm{acc}\pm\Delta L_\mathrm{acc}$  & $\dot{M}_\mathrm{acc}\pm\Delta \dot{M}_\mathrm{acc}$ \\
(dd.mm.yyyy) & (+2450000 days)  & (10$^4$\,L$_\odot$) & (10$^{-4}$\,M$_\odot$)\\

\hline\\[-5pt]

12.07.2007 & 4143.95 &    $<$0.7       &   $<$2	    \\
12.12.2015 & 7368.59 & 16$\pm$4    &   50$\pm$10	    \\
08.04.2016 & 7456.54 & 6.3$\pm$0.9  &  20$\pm$3  \\
04.01.2017 & 7757.71 & 2.8$\pm$0.8  &   9$\pm$2  \\
23.01.2017 & 7776.58 & 2.6$\pm$0.8  &   8.5$\pm$2.6  \\
24.03.2017 & 7836.51 & 2.2$\pm$0.6  &   7.2$\pm$1.9  \\
30.10.2017 & 8056.76 & 1.1$\pm$0.2  &   3.6$\pm$0.6  \\
28.11.2017 & 8085.80 & 0.8$\pm$0.4  &   2.7$\pm$1.3  \\
25.12.2017 & 8112.94 & 1.2$\pm$0.4  &   3.8$\pm$1.4  \\
\hline\\[-5pt]
\hline
\end{tabular}
\end{center}

\end{table}

\end{appendix}

\end{document}